\pdfoutput=1
\documentclass[11pt, oneside]{article}
\usepackage[paper=a4paper, total={16cm,23cm}]{geometry}
\usepackage[T1]{fontenc}
\usepackage{setspace} 
\usepackage[hang]{footmisc} 
\usepackage{titling} 
\usepackage{tocloft} 
\usepackage{parskip} 
\usepackage{comment}

\usepackage{amsfonts}
\usepackage{amsmath}
\usepackage{amssymb}
\usepackage{mathrsfs, dsfont, amsthm}
\usepackage{physics}
\usepackage{mathtools}
\usepackage{upgreek}
\numberwithin{equation}{section} 

\usepackage{xcolor}
\usepackage{colortbl}
\definecolor{dark-red}{rgb}{0.50,0.12,0.12} 
\definecolor{mblue}{rgb}{0.30, 0.45, 0.70}
\definecolor{mred}{rgb}{0.70, 0.20, 0.20}
\definecolor{mgray}{rgb}{0.63, 0.63, 0.63}

\usepackage{hyperref} 
\hypersetup{colorlinks=true, allcolors=dark-red, linktoc=all}

\usepackage{cite}

\usepackage{tikz}
\usepackage{tikzlings}
\usetikzlibrary{calc, patterns, decorations, decorations.markings, shapes, positioning, intersections, quotes, angles}
\usepackage[subrefformat=parens]{subcaption}
\usepackage{pgfplots}
\pgfplotsset{compat=newest}
\newcommand{\mathdefault}[1][]{}

\usepackage{graphicx}
\usepackage{array}
\usepackage{placeins}
\usetikzlibrary{arrows.meta, decorations.pathmorphing}

\newcommand{\beq}{\begin{equation}}
\newcommand{\eeq}{\end{equation}}
\newcommand{\del}{\partial}
\newcommand{\lc}{\left(}
\newcommand{\rc}{\right)}
\newcommand{\ls}{\left[}
\newcommand{\rs}{\right]}
\newcommand{\ic}{\mathrm{i}}
\newcommand{\diff}{\mathrm{d}}

\newcommand{\fw}{\mathfrak{w}}
\newcommand{\W}{\mathcal{W}}
\newcommand{\cK}{\mathcal{K}}

\newif\ifcomments
\commentsfalse 
\def\JC#1{\ifcomments[{\bf JC: }{\color{blue}#1}]\else\expandafter\ignorespaces\fi}
\def\SS#1{\ifcomments[{\bf SS: }{\color{magenta}#1}]\else\expandafter\ignorespaces\fi}

\begin{document}

\begin{titlingpage}
    \vspace*{3em}
    \onehalfspacing
    \begin{center}

   {\LARGE Leading stringy corrections to bouncing singularities}

    \end{center}
    \singlespacing
    \vspace*{2em}
      \begin{center}
        \textbf{
       Joydeep Chakravarty$^{1}$ and Shivam K. Sharma$^{2}$
        }
    \end{center}
    \vspace*{1em}
    \begin{center}
        \textsl{
        $^{1}$Department of Physics, Harvard University, Cambridge, MA, USA \\
        [\baselineskip]
        $^{2}$The Institute of Mathematical Sciences,\\
IV Cross Road, C.I.T. Campus, Taramani, Chennai, India \\[\baselineskip]
        }
   \href{mailto:joydeepchakravarty@fas.harvard.edu}{\small joydeepchakravarty@fas.harvard.edu},
   \href{mailto:shivams@imsc.res.in}{\small shivams@imsc.res.in}
    \end{center}
    \vspace*{3em}
    \begin{abstract}
In holography, the black hole singularity leaves an imprint on thermal correlators through geodesics that bounce off it, and the same bounce controls the high quasinormal modes. For light probes, waves of higher frequency bounce closer to the singularity, where string corrections are larger. We compute the leading string correction to the bounce for the stress tensor of planar $\mathcal N=4$ SYM, and extend the results to ABJM theory and the six-dimensional $(2,0)$ theory. At large real frequency the correction weakens the imprint, and it bends the tower of high quasinormal modes counter-clockwise. At fixed temperature, the singularity in complex time stays at the same point and only acquires more singular terms. Whether it survives is decided at frequencies where all orders in $\alpha'$ contribute.

    \end{abstract}
\end{titlingpage}
\tableofcontents

\section{Introduction}\label{sec:intro}

The singularity of a black hole is hidden behind its horizon, and an outside observer cannot receive any signal from it. In AdS/CFT \cite{Maldacena:1997re,Gubser:1998bc,Witten:1998qj}, however, the black hole is dual to a thermal state of the boundary theory \cite{Witten:1998zw}, and therefore one expects the boundary theory to know about the singularity as well. In the context of the eternal black hole \cite{Maldacena:2001kr}, it has been understood for some time that the singularity leaves an imprint on boundary correlators \cite{Fidkowski:2003nf,Festuccia:2005pi} (see also \cite{Kraus:2002iv, Festuccia:2008zx}). 

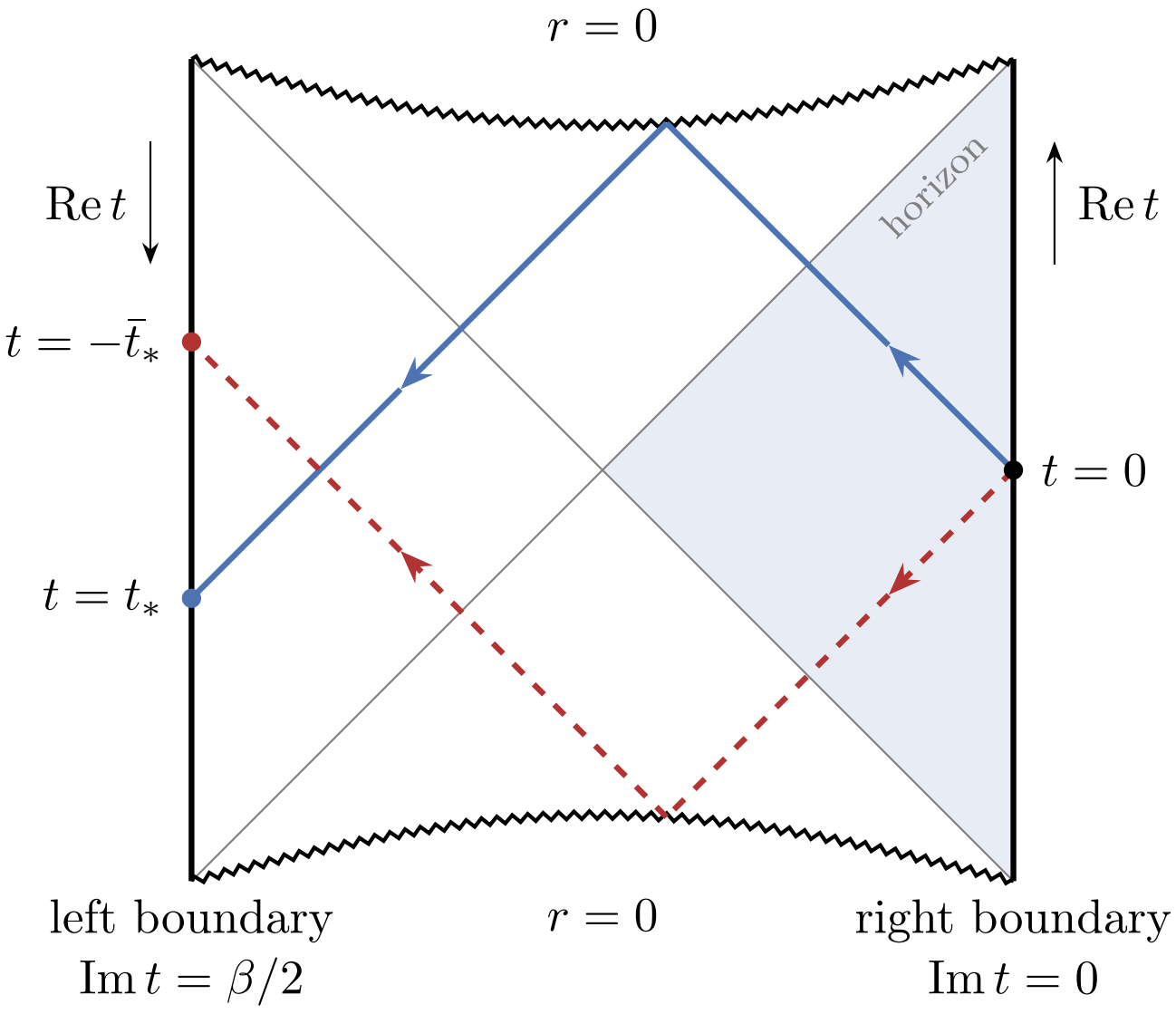
\begin{figure}[t!]
\centering
\begin{tikzpicture}[scale=1.0]
    \def\hw{3.0}
    \def\bow{0.6}
    \pgfmathsetmacro{\uk}{atan(\bow)}
    \pgfmathsetmacro{\xb}{\hw*(45-\uk)/90}   
    \pgfmathsetmacro{\yb}{\hw*(45+\uk)/90}
    \pgfmathsetmacro{\yl}{\hw*(2*\uk-90)/90} 
    \fill[mblue!13] (0,0) -- (\hw,\hw) -- (\hw,-\hw) -- cycle;
    \draw[gray] (-\hw,-\hw) -- (\hw,\hw);
    \draw[gray] (-\hw,\hw) -- (\hw,-\hw);
    \node[gray,rotate=45,below] at (2.25,2.25) {\scriptsize horizon};
    \draw[thick,decorate,decoration={zigzag,amplitude=0.8pt,segment length=3.2pt}]
        plot[domain=-90:90,samples=91] ({\hw*\x/90},{\hw*asin(sqrt((\bow+(1-\bow)*sin(\x/2)^2)/(1+\bow)))/45});
    \draw[thick,decorate,decoration={zigzag,amplitude=0.8pt,segment length=3.2pt}]
        plot[domain=-90:90,samples=91] ({\hw*\x/90},{-\hw*asin(sqrt((\bow+(1-\bow)*sin(\x/2)^2)/(1+\bow)))/45});
    \node[above] at (0,\hw) {\small $r=0$};
    \node[below] at (0,-\hw) {\small $r=0$};
    \draw[very thick] (-\hw,-\hw) -- (-\hw,\hw);
    \draw[very thick] (\hw,-\hw) -- (\hw,\hw);
    \node[below,align=center] at (\hw,-\hw) {\small right boundary\\[-1pt] \small $\Im t=0$};
    \node[below,align=center] at (-\hw,-\hw) {\small left boundary\\[-1pt] \small $\Im t=\beta/2$};
    \draw[-{Stealth[length=1.6mm]}] (\hw+0.3,1.5) -- (\hw+0.3,2.4) node[midway,right=1pt] {\small $\Re t$};
    \draw[-{Stealth[length=1.6mm]}] (-\hw-0.3,2.4) -- (-\hw-0.3,1.5) node[midway,left=1pt] {\small $\Re t$};
    \draw[very thick,color=mblue,-{Stealth[length=2.4mm]}] (\hw,0) -- ($(\hw,0)!0.36!(\xb,\yb)$);
    \draw[very thick,color=mblue] ($(\hw,0)!0.36!(\xb,\yb)$) -- (\xb,\yb);
    \draw[very thick,color=mblue,-{Stealth[length=2.4mm]}] (\xb,\yb) -- ($(\xb,\yb)!0.56!(-\hw,\yl)$);
    \draw[very thick,color=mblue] ($(\xb,\yb)!0.56!(-\hw,\yl)$) -- (-\hw,\yl);
    \draw[very thick,color=mred,dashed,-{Stealth[length=2.4mm]}] (\hw,0) -- ($(\hw,0)!0.36!(\xb,-\yb)$);
    \draw[very thick,color=mred,dashed] ($(\hw,0)!0.36!(\xb,-\yb)$) -- (\xb,-\yb);
    \draw[very thick,color=mred,dashed,-{Stealth[length=2.4mm]}] (\xb,-\yb) -- ($(\xb,-\yb)!0.56!(-\hw,-\yl)$);
    \draw[very thick,color=mred,dashed] ($(\xb,-\yb)!0.56!(-\hw,-\yl)$) -- (-\hw,-\yl);
    \fill (\hw,0) circle (2pt);
    \fill[mblue] (-\hw,\yl) circle (2pt);
    \fill[mred] (-\hw,-\yl) circle (2pt);
    \node[right=2pt] at (\hw,0) {\small $t=0$};
    \node[left=2pt] at (-\hw,\yl) {\small $t=t_\ast$};
    \node[left=2pt] at (-\hw,-\yl) {\small $t=-\bar t_\ast$};
\end{tikzpicture}
\caption{Null geodesics that bounce off the singularities of the eternal AdS black brane. The solid one leaves the right boundary at $t=0$ and reaches the left boundary at the complex time $t_\ast$ of \eqref{eq:tstar-int}, and the dashed one is its time reverse. We compute the retarded correlator in the right exterior (shaded). Arrows show the direction of increasing $\Re t$.}
\label{fig:penrose}
\end{figure}

In the eternal black hole, one can follow a radial null geodesic from one boundary to the singularity, continue it analytically around $r=0$, and bring it out to the other boundary, as sketched by the solid curve in figure~\ref{fig:penrose}. Since a real null geodesic terminates at the singularity, this bouncing geodesic should instead be understood as a saddle point of the analytically continued two-point function. It produces a singularity of the correlator on a secondary sheet, at a complex time $t_\ast$ whose imaginary part is $\beta/2$, where $\beta$ is the inverse temperature \cite{Amado:2008hw}. We give $t_\ast$ in \eqref{eq:tstar-int}. Our calculation involves a single boundary: we compute the retarded correlator at real frequency from waves in the right exterior, which is shaded in figure~\ref{fig:penrose}. After a Fourier transform and a continuation to complex time, it is singular at $t_\ast$. Since $\Im t_\ast=\beta/2$, this point lies on the left boundary, where the bouncing geodesic arrives. The same singularity appears in the thermal operator product expansion (OPE), where its relation to bouncing geodesics was studied in \cite{Ceplak:2024bja,Ceplak:2025dds}.
\begin{table}[t]
\centering
\small
\renewcommand{\arraystretch}{2.1}
\setlength{\tabcolsep}{5pt}
\begin{tabular}{|>{\raggedright\arraybackslash}m{2.55cm}|c|c|c|}
\hline
operator & classical $\mathcal R$ & leading stringy correction $\delta\mathcal R/\mathcal R$ & \shortstack{numerical\\check}\\
\hline
planar $\mathcal N=4$ SYM, $T_{xy}$ & $-2$ & $-\dfrac{485\,\pi^2\zeta(3)}{108}\,\dfrac{\fw^4}{\lambda^{3/2}}$ & $2\times10^{-4}$\\
\hline
planar $\mathcal N=4$ SYM, $S^5$ deformation & $-2$ & $-\dfrac{185\,\pi^2\zeta(3)}{108}\,\dfrac{\fw^4}{\lambda^{3/2}}$ & $4\times10^{-7}$\\
\hline
ABJM theory, $T_{xy}$ & $-2$ & $-\dfrac{407\cdot3^{5/2}\,\pi^{3/2}\,\Gamma(\frac74)}{4096\,\Gamma(\frac94)^3}\,\dfrac{(\ic\fw)^{9/2}}{kN}$ & $3\times10^{-8}$\\
\hline
$(2,0)$ theory, $T_{xy}$ & $-2$ & $-\dfrac{11521\,\pi^{3/2}\,\Gamma(\frac{13}{10})}{4608\,\Gamma(\frac95)^3}\Big(\dfrac35\Big)^{18/5}\dfrac{(\ic\fw)^{18/5}}{N^2}$ & $1\times10^{-6}$\\
\hline
\end{tabular}
\caption{The reflection coefficient $\mathcal R$ of the bounce at zero momentum in classical gravity \cite{Afkhami-Jeddi:2025wra}, and its leading stringy correction $\delta\mathcal R/\mathcal R$, with $\fw=\beta\omega/2\pi$. The first row is \eqref{eq:main}, and in the last two rows the correction comes from M-theory. The last column is the relative accuracy of the numerical check, from the full equation at real frequency in the first row (\S~\ref{sec:beyond} and from the equation near the singularity in the others (appendix~\ref{app:keyhole}). Table~\ref{tab:qnmsummary} gives the tests from the full equations of the other theories.}
\label{tab:summary}
\end{table}

The imprint of the singularity from bouncing geodesics can also be probed through a quantity defined at real frequencies: the \emph{spectral density} $\rho(\omega)$ of a light operator of dimension $\Delta$ \cite{Afkhami-Jeddi:2025wra,Jia:2025jbi,Giombi:2026kdz,Jia:2026ryl,Chakravarty:2026fdm,Jia:2026qvp,Oh:2026qcm,Grassi:2026ekz, Ratcliffe:2026fux}. At large frequencies, the spectral density approaches its vacuum value, together with power-law corrections determined by the thermal OPE. In addition, it contains a term that is exponentially small in $\beta\omega$ and that oscillates (see also \cite{Caron-Huot:2009ypo} for the asymptotics of thermal spectral functions),
\beq\label{eq:intro-osc}
\rho(\omega)\supset\omega^{2\Delta-d}\,e^{-\beta\omega/2}\times\big(\text{oscillation in }\beta\omega\big).
\eeq
This term comes from waves that are reflected near the singularity, and its amplitude is controlled by a number $\mathcal R$ that we call the \textit{reflection coefficient} off the black hole singularity \cite{Afkhami-Jeddi:2025wra}. The spectral density receives two such contributions, one from the geodesic that bounces off the future singularity and one from its time reverse, which bounces off the past singularity (dashed curve in figure~\ref{fig:penrose}), and the oscillation is their interference. To find $\mathcal R$ one follows the bulk wave equation into the complexified interior of the black hole, where $\mathcal R$ appears as a connection coefficient of this equation, that is, a number that relates two of its solutions. Near the singularity the equation reduces to Bessel's equation, which fixes $\mathcal R=-2$ for every light scalar field. The same coefficient also fixes the quasinormal frequencies at large overtone number, which come from the waves that repeatedly bounce off the singularity (see also \cite{Natario:2004jd, Dodelson:2023vrw, Hartnoll:2026vhu}).

These results rely on Einstein gravity in the region near the singularity, precisely where we expect the classical description to break down first. A wave of frequency $\omega$ is reflected at a radius $r_{\rm refl}\sim r_h\,(\beta\omega)^{-1/(d-1)}$, where $r_h$ is the horizon radius, so that higher frequencies probe regions with larger curvature. This is the opposite of the usual expectation in holography, where high energies in the boundary theory are associated with the region near the boundary of AdS. For planar $\mathcal N=4$ super-Yang-Mills (SYM) theory, which has $d=4$, the curvature at $r_{\rm refl}$ reaches the string scale when $\beta\omega\sim\lambda^{3/8}$, where $\lambda$ is the 't~Hooft coupling. Below this frequency the wave is reflected outside the region where the curvature reaches the string scale, and corrections to $\mathcal R$ can be computed in the $\alpha'$ expansion, with $\alpha'=\lambda^{-1/2}$ in units of the AdS radius. The gravitational backreaction of the probe is estimated to become important only at $\beta\omega\sim N$ \cite{Batra:2026gbq,Liu:2026luf}, although at finite $N$ the singularity at $t_\ast$ cannot survive at all \cite{Komargodski:2026oob,Simon_unpub, Almheiri:2026krv}.\footnote{Throughout this paper, we take the planar limit first, so that the $1/N$ effects listed in table~\ref{tab:scales} are parametrically later.} For a high-frequency probe in the planar theory, the first correction beyond classical gravity therefore comes from the higher-derivative corrections of string theory (\S~\ref{sec:scales}).

In this paper we ask how the reflection coefficient, and with it the bounce and the quasinormal modes, changes at large but finite 't~Hooft coupling. We find the leading $\alpha'$ correction to $\mathcal R$ at zero spatial momentum for the stress tensor of planar $\mathcal N=4$ SYM. It is a step toward a harder question: \emph{whether the singularity at $t_\ast$ survives at finite coupling}. That question becomes relevant at $\beta\omega\sim\lambda^{3/8}$, where all orders in $\alpha'$ contribute together.

In type IIB string theory on AdS$_5\times S^5$, the leading correction to the supergravity action is a term quartic in the Weyl tensor, with coefficient $\gamma=\frac18\zeta(3)\lambda^{-3/2}$ in units of the AdS radius \cite{Gross:1986iv,Gubser:1998nz}. We give the action in \eqref{eq:action}. In the planar limit, this term determines the leading stringy correction to $\mathcal R$ at large frequencies. We write down the wave equation for the graviton dual to $T_{xy}$ including this correction and solve it using the same complex WKB analysis that determines $\mathcal R$ in classical gravity. The correction to $\mathcal R$ comes from the region where the wave is reflected, and it is given by integrals of Hankel functions that can be evaluated in closed form. In the regime $1\ll\beta\omega\ll\lambda^{3/8}$, we find that the corrected reflection coefficient $\mathcal R_\gamma$ is related to the classical one by (first row of table~\ref{tab:summary})
\beq\label{eq:main}
\frac{\mathcal R_\gamma(\omega)}{\mathcal R(\omega)}=1-\frac{485}{216\pi^2}\,\gamma\,(\beta\omega)^4+\dotsb=1-\frac{485\,\zeta(3)}{1728\,\pi^2}\,\frac{(\beta\omega)^4}{\lambda^{3/2}}+\dotsb \ .
\eeq
We write $\delta\mathcal R/\mathcal R\equiv\mathcal R_\gamma/\mathcal R-1$ for the relative change. On the real axis, the correction lowers the oscillating part of the spectral density. At fixed temperature, it does not shift the singularity in complex time. Since a factor $\omega^4$ acts as four derivatives with respect to time, it instead adds more singular terms at the same point $t_\ast$, within the range of validity of our approximation, as shown in \eqref{eq:time-domain}. In \S~\ref{sec:higher}, we give conditions under which this remains true at every finite order in \(\alpha'\). We have checked \eqref{eq:main} against numerical solutions of the corrected wave equation.

The same factor determines the shift of the high quasinormal modes at finite coupling. With \(t_\ast=\frac\beta2(1+\ic)\) for \(d=4\), these modes lie close to the ray \(\arg\omega=-\pi/4\), along which \(\omega t_\ast\) is real and \(\omega^4\) is negative, so the correction increases \(|\mathcal R|\). Since the modes sit where \(|\mathcal R\,e^{\ic\omega t_\ast}|\simeq1\) (\S~\ref{sec:qnm}), a larger \(|\mathcal R|\) moves them to where \(|e^{\ic\omega t_\ast}|\) is smaller, that is, toward the real axis. In terms of \(\fw=\beta\omega/2\pi\), we find, for overtone numbers in the range \(1\ll n\ll\lambda^{3/8}\),
\beq\label{eq:intro-qnm}
\delta\fw_n\simeq\frac{1940\pi}{27}\,\gamma\,n^4(1+\ic)=\frac{485\pi}{54}\,\frac{\zeta(3)}{\lambda^{3/2}}\,n^4(1+\ic) \ ,
\eeq
which rotates the tower of overtones toward the real axis, with a rotation that grows with \(n\) (see figure~\ref{fig:bending}). To the best of our knowledge, a bending of this kind was first found numerically in \cite{Stricker:2013lma} (see also \cite{Waeber:2015oka,Grozdanov:2016vgg}). Our analysis shows that the \(n^4\) growth follows from the behavior of the Weyl$^4$ term near the singularity. Since the overtone number is related to the proper time to the singularity \cite{Hartnoll:2026vhu} (see also~\cite{Grinberg:2020fdj}), the high overtones probe the string scale once \(n\sim\lambda^{3/8}\), and \eqref{eq:intro-qnm} is the first stringy correction before that point.

The same method applies to other operators and to other theories. In classical gravity every light scalar has $\mathcal R=-2$, while a conserved current has $\mathcal R=-2\cos\frac{\pi}{d-1}$. At first order in $\gamma$, the leading correction lowers $|\mathcal R|$ on the real axis, both for $T_{xy}$ and for the transverse traceless deformations of $S^5$. For ABJM theory at Chern-Simons level $k$ \cite{Aharony:2008ug} and the six-dimensional $(2,0)$ theory \cite{Witten:1995zh,Strominger:1995ac} at large $N$, the leading large-frequency correction follows from the $R^4$ term of eleven-dimensional supergravity. We test this result against the quasinormal modes of a model that retains only the Weyl$^4$ term in the lower-dimensional action. Since AdS$_4\times S^7$ and AdS$_7\times S^4$ are not conformally flat, this model differs from M-theory away from the singularity, but we show in \S~\ref{sec:m} that it has the same leading coefficient and the same $t_\ast$. Tables~\ref{tab:summary} and~\ref{tab:qnmsummary} collect these results. The last column of each table gives the accuracy of a numerical check. In table~\ref{tab:summary}, it comes from the oscillation at real frequency for $T_{xy}$ in $\mathcal N=4$ SYM (\S~\ref{sec:beyond}), and for the other rows from the equation near the singularity (appendix~\ref{app:keyhole}); in table~\ref{tab:qnmsummary}, it comes from the first-order shifts of the quasinormal modes (\S~\ref{sec:qnm} and \S~\ref{sec:m-qnm}), which test the full equations.

Our work is connected to several recent works which study stringy effects on the singularities of thermal correlators. It was shown in \cite{Dodelson:2020lal} that the bulk-cone singularities, which come from null geodesics that circle the photon sphere, are smoothed out by the tidal excitation of the string, computed in the Penrose limit. In \cite{Dodelson:2025jff} it was proposed that stringy effects move the bouncing singularity away from its position in classical gravity, and this proposal was tested in the SYK model. A two-dimensional black hole with an exact worldsheet description was studied in \cite{Buric:2026sit}. There the bouncing singularity disappears at finite string length, but it is present at every finite order of the expansion in the inverse level. At zero momentum we find an analogous perturbative structure: the singularity remains at its classical position. This statement holds at \emph{fixed temperature}. At fixed horizon radius the temperature itself changes at order $\gamma$, and $t_\ast$ moves with it (\S~\ref{sec:wkb-gamma}). We show this at leading order in $\alpha'$ only, while the two-dimensional result holds at every finite order of its expansion. Bouncing singularities also appear in correlators on line defects, which are computed from the worldsheet of the dual string \cite{Giombi:2026kdz}. For further recent work on thermal correlators, quasinormal modes and the black hole interior, see \cite{Grozdanov:2026lnc,Arnaudo:2026axe,Barrat:2026jfg,Barrat:2025twb,Buric:2025fye,Buric:2026qsp,Dodelson:2026gak,Hartnoll:2026vhu,Grozdanov:2026cut,Valach:2026xjk,AliAhmad:2026wem,Bhattacharya:2026fqs,Abbasi:2026rcc,Parnachev:2026mai,Chakravarty:2026xvr,Chakravarty:2025ncy,Lyu:2026xec,Singhi:2026xbc,Singhi:2024sdr,Huang:2026uif,Chen:2026efa,Chen:2025ywj,Chen:2025jbf,Almheiri:2026cpv,Almheiri:2026krv,Oh:2026dky,Dodelson:2026hjm,Batra:2026otu,Shi:2026cfq,Coviello:2026hdc,Gao:2026ieh,Ceplak:2026ard,Xiao:2026pir,Liu:2026nid,Alkalaev:2026sha,Huang:2026jbv,Arnaudo:2026der,Araya:2026shz}.

\paragraph{Outline:} The rest of the paper is organized as follows. \S~\ref{sec:realfreq} reviews the complex WKB argument that fixes $\mathcal R$ in classical gravity. \S~\ref{sec:n4} contains the calculation of the reflection coefficient of planar $\mathcal N=4$ SYM at order $\alpha'^3$, and \S~\ref{sec:tests} its consequences for the spectral density and the quasinormal modes, with the numerical tests. \S~\ref{sec:gen} applies the same method to ABJM theory and the $(2,0)$ theory, and extends it to Kasner singularities. \S~\ref{sec:discussion} contains the open problems. The appendices contain the integrals near the singularity, further checks and formulas, our numerical methods, and smeared correlators at complex time.

\textbf{Note added:} While this work was being completed, \cite{Grozdanov:2026gaq} appeared, where for a hyperbolic black hole the first $\alpha'^3$ correction also raises the order of the bouncing singularity without moving it.

\section{The bounce in classical gravity}\label{sec:realfreq}

In this section we review how the black hole singularity shows up in the spectral density at real frequency, following \cite{Afkhami-Jeddi:2025wra}. We present the complex WKB argument that fixes the reflection coefficient for $d=4$, because the string corrections of \S~\ref{sec:n4} enter through the same steps, and then estimate where classical gravity stops being reliable.

\subsection{Thermal correlators and the black brane}\label{sec:setup}

We consider a holographic CFT in $d\ge3$ dimensions at temperature $T=1/\beta$, and a scalar primary operator $\mathcal O$ of dimension $\Delta$. Its retarded two-point function is
\beq\label{eq:GR}
G_R(\omega,\mathbf k) = \ic\int_0^\infty \diff t\int \diff^{d-1}x\; e^{\ic\omega t-\ic\mathbf k\cdot\mathbf x}\,\big\langle[\mathcal O(t,\mathbf x),\mathcal O(0,0)]\big\rangle_\beta ,
\eeq
and the spectral density is $\rho(\omega,\mathbf k)=2\Im G_R(\omega,\mathbf k)$. We work at zero spatial momentum, unless stated otherwise, and simply write $\rho(\omega)$. We normalize $\mathcal O$ such that the spectral density in the vacuum is $\rho_{\rm vac}(\omega)=\omega^{2\nu}$, where $\nu=\Delta-\frac d2$.

The thermal state is dual to the planar AdS$_{d+1}$ black brane,
\beq\label{eq:metric}
\diff s^2=-f(r)\,\diff t^2+\frac{\diff r^2}{f(r)}+r^2\diff\mathbf x^2,\qquad f(r)=r^2-\frac{1}{r^{d-2}},
\eeq
with the horizon at $r=1$ and inverse temperature $\beta=4\pi/d$. A scalar field of mass $m^2=\Delta(\Delta-d)$, with dependence $e^{-\ic\omega t}\phi(r)$, obeys
\beq\label{eq:wave}
\frac{1}{r^{d-1}}\big(r^{d-1}f\,\phi'\big)'+\lc\frac{\omega^2}{f}-m^2\rc\phi=0 ,
\eeq
and $G_R$ is obtained from the solution that is ingoing at the horizon \cite{Son:2002sd,Policastro:2002se}. Near the boundary every solution is the sum of a part that is not normalizable, with a coefficient $\mathcal A$, and a normalizable part, with a coefficient $\mathcal B$. The first is the source of $\mathcal O$ and the second is its response, and $G_R$ is the ratio $\mathcal B/\mathcal A$ for the ingoing solution, up to normalization. The transverse graviton component $h^x{}_y$, which is dual to $T_{xy}$, obeys the same equation with $m=0$, so everything we say about scalars applies to the stress tensor as well \cite{Afkhami-Jeddi:2025wra,Teaney:2006nc,Myers:2007we}.

At large $\omega$, the thermal OPE gives an expansion of $\rho(\omega)/\omega^{2\nu}$ in powers of $(\beta\omega)^{-d}$ \cite{Afkhami-Jeddi:2025wra,Jia:2025jbi}. Its terms come from the thermal expectation values of the operators that appear in the product of $\mathcal O$ with itself, such as powers of the stress tensor. In $d=4$ and for integer $\Delta$, these power-law terms are absent from the spectral density computed from \eqref{eq:wave}, which is then given by the vacuum answer plus terms that are exponentially small in $\beta\omega$ \cite{Afkhami-Jeddi:2025wra,Jia:2025jbi,Jia:2026ryl,Grassi:2026ekz}. The leading exponentially small term is the subject of this paper.

In \eqref{eq:metric} we have set the AdS radius to one, and we have used the scaling symmetry of the planar black brane to set the horizon radius to one as well. From here on $r$ therefore stands for $r/r_h$, and $\omega$ in the bulk equations stands for $\frac{d}{4\pi}\beta\omega$. When we compare scales we restore $r_h$ and write the frequency as $\beta\omega$ or as $\fw=\beta\omega/2\pi$. For $\mathcal N=4$ SYM we have $\alpha'=\ell_s^2=\lambda^{-1/2}$ in AdS units.

\subsection{The WKB solution in the complex \texorpdfstring{$r$}{r} plane}\label{sec:wkb}

We write $\psi=r^{(d-1)/2}\phi$ and introduce the tortoise coordinate $r_\ast=\int_\infty^r \diff r'/f$, which vanishes at the boundary. A radial light ray moves at unit speed in this coordinate. Then \eqref{eq:wave} becomes a Schr\"odinger equation,
\beq\label{eq:schr}
-\del_{r_\ast}^2\psi+V\psi=\omega^2\psi,\qquad V=f\lc m^2+\frac{(d-1)f'}{2r}+\frac{(d-1)(d-3)f}{4r^2}\rc .
\eeq
At large $\omega$ the potential is a small perturbation almost everywhere, and the solutions are close to the plane waves $e^{\pm\ic\omega r_\ast}$ \cite{Caron-Huot:2025hmk,Caron-Huot:2025she}. With the time dependence $e^{-\ic\omega t}$, the wave $e^{-\ic\omega r_\ast}$ moves toward the horizon and is called ingoing, and the wave $e^{\ic\omega r_\ast}$ moves toward the boundary and is called outgoing. The term we are interested in is the amplitude for the wave to turn around. On the real axis this amplitude is invisible to any order in $1/\omega$, in the same way as the reflection of a fast particle that passes over a smooth potential barrier. Amplitudes of this type are found by continuing the WKB solutions into the complex plane of the coordinate, up to the points where the potential is singular \cite{Pokrovskii1961,Landau:1991wop}. The same continuation is used to compute asymptotic quasinormal frequencies of black holes \cite{Motl:2003cd,Natario:2004jd}. We follow the version of this argument given in \cite{Afkhami-Jeddi:2025wra}, which was extended to charged black branes in \cite{Chakravarty:2026fdm} (see also \cite{AliAhmad:2026wem}). The result of this subsection is the relation \eqref{eq:psi-ext} between three solutions of the wave equation. It says that the solution that is ingoing at the horizon reaches the boundary together with a small outgoing wave, which has been reflected near the singularity and has the amplitude $\ic\mathcal R\,e^{\ic\omega t_\ast}$.

It is convenient to measure the tortoise coordinate from the singularity,
\beq\label{eq:zeta}
\zeta(r)=\int_0^r\frac{\diff r'}{f(r')}=r_\ast-r_\ast(0),
\eeq
so that the WKB solutions are $\psi\simeq e^{\pm\ic\omega\zeta}$. We now take $d=4$, so that $\beta=\pi$. Formulas that we write with a general $d$, such as \eqref{eq:x} below, hold in every dimension. Then
\beq\label{eq:rstar}
\zeta(r)=\frac14\ln\frac{1-r}{1+r}+\frac12\arctan r .
\eeq
Near the singularity $f\simeq-r^{-2}$ and $\zeta\simeq-r^3/3$. Along the real axis $\zeta$ is real for $0<r<1$. Passing below the pole of $1/f$ at the horizon $r=1$, the logarithm in \eqref{eq:rstar} picks up $\ic\pi$, and at large $r$
\beq\label{eq:S}
\zeta(r)\simeq\frac\beta4\,(1+\ic)-\frac1r=\frac{t_\ast}{2}+r_\ast ,\qquad r_\ast(0)=-\frac{t_\ast}{2}.
\eeq
The constant term defines the complex time of the bounce, $t_\ast=\frac\beta2(1+\ic)$ in $d=4$ \cite{Amado:2008hw}, and \eqref{eq:tstar-int} below gives it for general $d$. Its real part is the coordinate time along the bouncing geodesic of figure~\ref{fig:penrose}, from the right boundary to the singularity and on to the left boundary. Its imaginary part comes from the half-circle below the horizon. It is equal to $\beta/2$, and a shift of the time by $\ic\beta/2$ takes a point on the right boundary to the left boundary.

\begin{figure}[t]
\centering
\includegraphics[width=\textwidth]{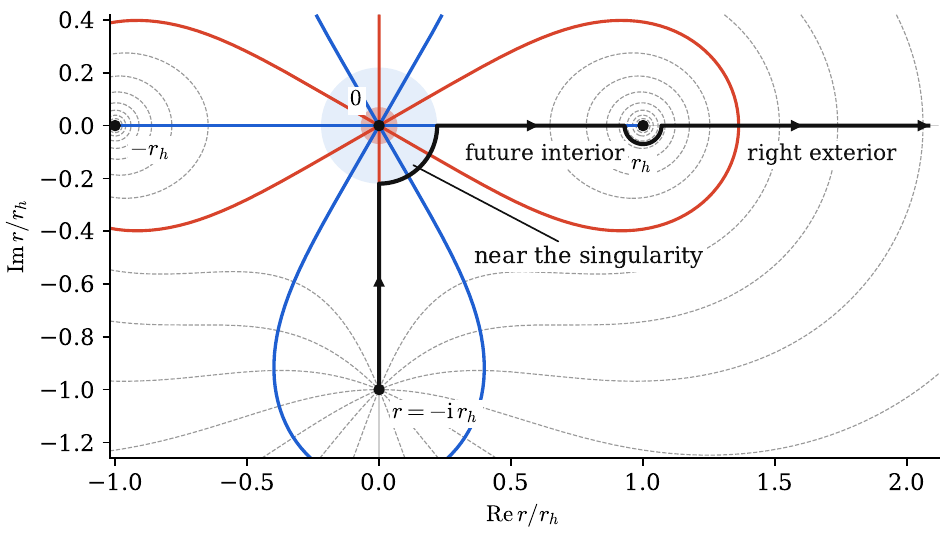}
\caption{The complex $r$ plane for $d=4$, with the Stokes lines $\Im\zeta=0$ (blue) and $\Re\zeta=0$ (red) of the WKB phase $\zeta(r)$, and other lines of constant $\Re\zeta$ (gray). We follow the solution that is regular at $r=-\ic$ along the black path. The shaded disk is the region near the singularity, and the inner disk is where the curvature reaches the string scale.}
\label{fig:tortoise}
\end{figure}

Figure~\ref{fig:tortoise} shows the complex $r$ plane, drawn as in \cite{Afkhami-Jeddi:2025wra,Chakravarty:2026fdm}. Two families of lines through $r=0$ organize the WKB analysis, and we call both of them Stokes lines: the lines $\Im\zeta=0$ (blue) and the lines $\Re\zeta=0$ (red). On the blue lines the two WKB solutions oscillate with the same modulus, and across them they exchange dominance. On the red lines one solution is maximally dominant, and it is across these lines that the coefficient of the subdominant solution can change. Near the origin $\zeta\simeq-r^3/3$, so six lines of each kind leave $r=0$, the blue ones at the angles $n\pi/3$ and the red ones halfway between them. The other curves in the figure are lines of constant $\Re\zeta$, along which one of the two solutions decays as fast as possible. Apart from $r=0$ and the boundary, the singular points of the equation are the zeros of $f$, at $r=\pm1$ and $r=\pm\ic$.

The retarded correlator is computed from the solution $\phi_{\rm in}$ that is ingoing at the horizon $r=1$. Following \cite{Afkhami-Jeddi:2025wra}, we compare it with the solution $\phi_{\rm steep}$ that is regular at the zero $r=-\ic$ of $f$ in the lower half plane. Starting from large real $r$, the lines of constant $\Re\zeta$ run along a large arc through the fourth quadrant and end at $r=-\ic$. Along them $\Im\zeta$ decreases to $-\infty$, so the wave $e^{-\ic\omega\zeta}$ decays toward $r=-\ic$ while $e^{\ic\omega\zeta}$ grows. Regularity at $r=-\ic$ therefore removes the second wave from $\phi_{\rm steep}$, in the same way as the ingoing condition removes it from $\phi_{\rm in}$ at the horizon. The two solutions then have the same expansion in powers of $1/\omega$, and they can differ only by a term that is smaller than every power of $1/\omega$ \cite{Afkhami-Jeddi:2025wra},
\beq\label{eq:steep}
\phi_{\rm in}=\phi_{\rm steep}+\big(\text{exponentially decaying in }\omega\big).
\eeq
This exponentially small term carries the bounce. To find it, we follow $\phi_{\rm steep}$ from $r=-\ic$ to the boundary along the black path in figure~\ref{fig:tortoise}. The path starts on the negative imaginary axis, which is a red line, and there the WKB solutions are real exponentials. It ends on the positive real axis, which inside the horizon is a blue line, and there they oscillate. The WKB approximation cannot connect the two directly, because two Stokes lines lie between them. Across the blue line at $\arg r=-\pi/3$ the wave $e^{-\ic\omega\zeta}$ becomes the dominant one. On the red line at $\arg r=-\pi/6$ it is maximally dominant, and across this line the subdominant wave $e^{\ic\omega\zeta}$ is switched on. Relative to $e^{-\ic\omega\zeta}$ this wave is of order $e^{-2\omega|\zeta|}$ there, which is beyond all orders of the WKB expansion, so its coefficient can only be found by solving the equation exactly near $r=0$. \SS{On the negative imaginary axis the WKB solutions are real exponentials, while on the positive real axis they oscillate, and the WKB approximation cannot connect the two directly. Between them lie two lines of figure~\ref{fig:tortoise}: the blue line $\arg r=-\pi/3$, across which $e^{-i\omega\zeta}$ becomes the dominant wave, and the red line $\arg r=-\pi/6$, on which it is maximally dominant and across which the subdominant wave $e^{i\omega\zeta}$ is switched on. Relative to $e^{-i\omega\zeta}$, this wave is of order $e^{-2\omega|\zeta|}$ there, beyond all orders of the WKB expansion, so its coefficient can only be fixed by solving the equation exactly near $r=0$.} The path therefore goes up the imaginary axis, around the singularity through the region near $r=0$, where the equation can be solved exactly, and then along the real axis, through the future interior and the right exterior. It stays in the closed fourth quadrant, whose interior contains no singular point of the equation, so that $\phi_{\rm steep}$ is single-valued there. Reaching the real axis from this side means passing below the horizon at $r=1$, which is the choice made in \eqref{eq:S}. A path above the horizon would encircle the singular point $r=1$ and give a different solution.

For $\beta\omega\gg1$, we solve the equation using three regions along this path, as in \cite{Afkhami-Jeddi:2025wra}.\footnote{This simplification via separation of regions is a general technique as done in \cite{Caron-Huot:2025hmk, Caron-Huot:2025she} (see also \cite{Festuccia:2008zx, Faulkner:2009wj, Chakravarty:2025ncy, Batra:2026otu, Chakravarty:2026xvr}).}
\begin{itemize}
\item Near the boundary in the right exterior region, where the path ends. The potential takes the form $(\nu^2-\frac14)/r_\ast^2$ with $r_\ast\simeq-1/r$ and $\nu^2=m^2+4$. In terms of $s=-\omega r_\ast$, the solutions are $\sqrt{s}\,H^{(1)}_\nu(s)$ and $\sqrt{s}\,H^{(2)}_\nu(s)$.
\item Away from the boundary and from $r=0$, on the two straight parts of the path. The potential is small compared to $\omega^2$, and $\psi$ is a combination of $e^{-\ic\omega\zeta}$ and $e^{\ic\omega\zeta}$, up to corrections of order $1/\omega$. We call this the WKB region.
\item Near the singularity, for $|\zeta|\lesssim1/\omega$, in the future interior. This is the shaded region of figure~\ref{fig:tortoise}, with $|r|/r_h\lesssim(\beta\omega)^{-1/3}$, which the path crosses on the arc between the two axes. The potential is again important. Near the boundary it is repulsive for $\nu>\frac12$, while here it is attractive, $V\simeq-1/4\zeta^2$. In the variable
\beq\label{eq:x}
x=\frac{\omega\,r^{d-1}}{d-1}\simeq-\omega\zeta,
\eeq
the equation for $\phi$ becomes Bessel's equation of order zero,
\beq\label{eq:bessel}
\del_x^2\phi+\frac1x\,\del_x\phi+\phi=0 ,
\eeq
up to relative corrections of order $r^4$ and $m^2r^4$. The mass term is negligible for light operators, in the sense of \eqref{eq:light} below.
\end{itemize}
The WKB region overlaps with the region near the boundary where $1\ll r/r_h\ll\beta\omega$, and with the region near the singularity where $(\beta\omega)^{-1/3}\ll|r|/r_h\ll1$. In both overlaps the Bessel functions take their form at large argument, and they match onto the plane waves of the WKB region.

On the negative imaginary axis $x$ is positive imaginary, and the solution of \eqref{eq:bessel} that decays there is $K_0(-\ic x)$. Continuing $r$ through the fourth quadrant to the positive real axis, as along the path in figure~\ref{fig:tortoise}, one finds \cite{Afkhami-Jeddi:2025wra}
\beq\label{eq:monodromy}
K_0(-\ic x)\;\propto\;H^{(1)}_0(x)+2H^{(2)}_0(x),
\eeq
where on the right-hand side $x$ is real and positive. Indeed, the continuation increases the phase of $x$ by $3\pi/2$, so that the argument $-\ic x$ of $K_0$ ends at $e^{2\pi\ic}$ times $-\ic x$ with $x>0$. The relation $K_0(ze^{2\pi\ic})=K_0(z)-2\pi\ic\,I_0(z)$, together with $K_0(-\ic x)=\frac{\ic\pi}{2}H^{(1)}_0(x)$ and $I_0(-\ic x)=\frac12\big[H^{(1)}_0(x)+H^{(2)}_0(x)\big]$, then gives \eqref{eq:monodromy}. On the real axis $H^{(1)}_0(x)\simeq\sqrt{2/\pi x}\,e^{\ic(x-\pi/4)}$ is proportional to $e^{-\ic\omega\zeta}$, which continues to the ingoing wave at the horizon, and $H^{(2)}_0(x)$ is proportional to the outgoing wave $e^{\ic\omega\zeta}$. We define the reflection coefficient $\mathcal R$ by writing the solution near the singularity as
\beq\label{eq:psi-future}
\phi_{\rm steep}\;\propto\;H^{(1)}_0(x)-\mathcal R\,H^{(2)}_0(x),
\eeq
and \eqref{eq:monodromy} gives $\mathcal R=-2$. A number of this kind, which relates solutions that are defined by their behavior in different regions, is called a connection coefficient.

It remains to follow the solution along the real axis. Between the singularity and the horizon $\zeta$ is real, and in the WKB region $x\simeq-\omega\zeta$ is large. There the Hankel functions take the form $H^{(1,2)}_0(x)\simeq\sqrt{2/\pi x}\;e^{\pm\ic(x-\pi/4)}$, and \eqref{eq:psi-future} becomes
\beq\label{eq:psi-wkb}
\phi_{\rm steep}\;\propto\;\sqrt{\frac{2}{\pi x}}\;e^{-\ic\pi/4}\ls e^{-\ic\omega\zeta}-\ic\mathcal R\,e^{\ic\omega\zeta}\rs .
\eeq
The factor $-\ic$ in front of $\mathcal R$ comes from the constant phases $e^{-\ic\pi/4}$ and $e^{\ic\pi/4}$ of $H^{(1)}_0$ and $H^{(2)}_0$, whose ratio is $e^{\ic\pi/2}=\ic$. Since $x\propto r^3$, the two terms are the waves $r^{-3/2}e^{\mp\ic\omega\zeta}$ of the WKB region, with the same modulus. Passing below the horizon, the first continues to the solution $\phi_{\rm in}$ that is ingoing at the horizon, and the second to the solution $\phi_{\rm out}$ that is outgoing there. Outside the horizon $\zeta=\frac{t_\ast}{2}+r_\ast$ by \eqref{eq:S}, so that $e^{\mp\ic\omega\zeta}=e^{\mp\ic\omega t_\ast/2}e^{\mp\ic\omega r_\ast}$. We normalize $\phi_{\rm in}$ and $\phi_{\rm out}$ to $r^{-3/2}e^{\mp\ic\omega r_\ast}$ in the WKB region outside the horizon, and drop the common factor $e^{-\ic\pi/4}e^{-\ic\omega t_\ast/2}$. This gives
\beq\label{eq:psi-ext}
\phi_{\rm steep}\simeq\phi_{\rm in}-\ic\mathcal R\,e^{\ic\omega t_\ast}\,\phi_{\rm out}.
\eeq
This is the exponentially small term in \eqref{eq:steep}. It is a multiple of the outgoing solution. The factor $e^{\ic\omega t_\ast}$ is the ratio of the phases $e^{\pm\ic\omega t_\ast/2}$ of the two waves, and for real $\omega$ its modulus is $e^{-\omega\Im t_\ast}=e^{-\beta\omega/2}$.

\subsection{The spectral density}\label{sec:rho}

The retarded correlator is computed from $\phi_{\rm in}$, which by \eqref{eq:psi-ext} is
\beq\label{eq:phi-in}
\phi_{\rm in}\simeq\phi_{\rm steep}+\ic\mathcal R\,e^{\ic\omega t_\ast}\,\phi_{\rm out}.
\eeq
Near the boundary each solution becomes a combination of $\sqrt s\,J_\nu(s)$, which is normalizable, and $\sqrt s\,Y_\nu(s)$, which is not, and $G_R$ is given by the ratio of their coefficients. We denote by $G_R^{\rm pert}$ the correlator that $\phi_{\rm steep}$ alone would give. Since $\phi_{\rm steep}$ contains only the ingoing wave, $G_R^{\rm pert}$ has no oscillating term, and it is the Borel sum of the expansion of $G_R$ in powers of $1/\omega$, that is, the function that this divergent expansion defines when it is resummed \cite{Afkhami-Jeddi:2025wra}. Its imaginary part is the vacuum spectral density together with the power-law terms of the thermal OPE. In $d=4$ and for integer $\Delta$ these terms appear only in the real part of $G_R^{\rm pert}$, so that $\Im G_R^{\rm pert}=\frac12\omega^{2\nu}$, which we check in appendix~\ref{app:numerics}. The oscillating term therefore comes entirely from the second term in \eqref{eq:phi-in}, which adds the outgoing wave $e^{\ic\omega r_\ast}$ with amplitude $\ic\mathcal R\,e^{\ic\omega t_\ast}$ to the ingoing one. Working out the ratio of the coefficients to first order in this amplitude, we obtain
\beq\label{eq:GR-trans}
G_R(\omega)=G_R^{\rm pert}(\omega)+\ic\,\omega^{2\nu}e^{-\ic\pi\nu}\,\mathcal R\,e^{\ic\omega t_\ast}\ls1+O(\omega^{-4})\rs+O\big(e^{-\beta\omega}\big),
\eeq
where the phase $e^{-\ic\pi\nu}$ comes from the asymptotic form of the Hankel functions of order $\nu$ near the boundary, and the terms of order $e^{-\beta\omega}$ come from waves that bounce twice. Here $\mathcal R$ stands for the full connection coefficient $\mathcal R(\omega)$ of the region near the singularity. It approaches $-2$ at large $\omega$, with corrections of relative order $\omega^{-4/3}$ that come from the next terms of $f$ near $r=0$ (appendix~\ref{app:d3}), and the factor $1+O(\omega^{-4})$ collects the remaining corrections. Taking the imaginary part, we find
\beq\label{eq:rho}
\rho(\omega)=\omega^{2\nu}\ls1+2\Re\!\big(e^{-\ic\pi\nu}\mathcal R\,e^{\ic\omega t_\ast}\big)+O\big(e^{-\beta\omega}\big)\rs,
\eeq
in $d=4$ and for integer $\Delta$, where the power-law terms are absent. With $\mathcal R=-2$ this agrees with \cite{Afkhami-Jeddi:2025wra}. The two terms in the real part come from the geodesic that bounces off the future singularity and from its time reverse (figure~\ref{fig:penrose}). We define the oscillating part of the spectral density as
\beq\label{eq:delta}
\rho_{\rm osc}(\omega)\equiv\frac{\rho(\omega)}{\omega^{2\nu}}-1\simeq2\Re\!\big(e^{-\ic\pi\nu}\mathcal R\,e^{\ic\omega t_\ast}\big).
\eeq
For $T_{xy}$ we have $\nu=2$ and $t_\ast=\frac\beta2(1+\ic)$, which gives
\beq\label{eq:delta-T}
\rho_{\rm osc}(\omega)\simeq-4\,e^{-\beta\omega/2}\cos\frac{\beta\omega}{2}.
\eeq
This agrees with numerical solutions of \eqref{eq:wave} \cite{Afkhami-Jeddi:2025wra}, up to the corrections of relative order $\fw^{-4/3}$ to $\mathcal R$, which amount to $0.8\%$ at $\fw=16$ (appendix~\ref{app:d3}). In the time domain, the same term corresponds to a singularity of the retarded function, continued to complex time, at $t=t_\ast$, which behaves as $(t-t_\ast)^{-2\nu-1}$.

In this argument the phase $e^{\ic\omega t_\ast}$ is fixed by the tortoise integral \eqref{eq:S} from $r=0$ to the boundary, and the modulus $|\mathcal R|=2$ by the equation near the singularity. Note that we never imposed a boundary condition at $r=0$. The path stays at $|x|\sim1$, that is, at $|r|/r_h\sim(\beta\omega)^{-1/3}$, so the solution at smaller $r$ does not enter, which will be important when we include string corrections.

\subsubsection{General dimensions and other fields}\label{sec:otherfields}

The same argument applies in general $d$. The singular point is at $r_\ast(0)=-t_\ast/2$ with
\beq\label{eq:tstar-int}
t_\ast=2\int_0^\infty\frac{\diff r}{f(r)}=\frac\beta2\lc\cot\frac\pi d+\ic\rc,
\eeq
where the pole at the horizon is passed below. The integral is easiest along the ray $r=e^{-\ic\pi/d}\tilde r$ with $\tilde r>0$, which lies between the horizon and the next zero of $f$ in the lower half plane, $r_c=e^{-2\ic\pi/d}$, and meets neither. On this ray $r^d=-\tilde r^d$, so that $t_\ast=2e^{\ic\pi/d}\int_0^\infty\tilde r^{d-2}\diff\tilde r/(\tilde r^d+1)=2\pi e^{\ic\pi/d}/(d\sin\frac\pi d)$, which is \eqref{eq:tstar-int} with $\beta=4\pi/d$. In particular $\arg t_\ast=\pi/d$. Near the singularity $\zeta\simeq-r^{d-1}/(d-1)$, and up to the mass term \eqref{eq:wave} takes the form
\beq\label{eq:area}
\del_\zeta\big(r^{d-1}\del_\zeta\phi\big)+\omega^2r^{d-1}\phi=0 .
\eeq
The factor $r^{d-1}$ is the area of a patch of the transverse directions, and it vanishes linearly in $\zeta$. Equation \eqref{eq:area} is therefore Bessel's equation of order zero in every $d$, and $\mathcal R=-2$ for every field whose kinetic term near the singularity is that of a minimally coupled scalar. This includes scalars of any fixed mass, the graviton $h^x{}_y$, and deformations of the internal space (\S~\ref{sec:fields}). For $d=3$ and $d=6$ we check this value against the quasinormal frequencies in appendix~\ref{app:d3}.

The mass term can be neglected near the singularity when
\beq\label{eq:light}
\Delta\ll(\beta\omega)^{\frac{d}{2(d-1)}} ,
\eeq
and we call operators that satisfy this condition light. Every operator of fixed dimension is light at large frequency. The leading corrections to $\mathcal R$ are powers of $\omega^{-d/(d-1)}$, which come from the next term in $f$ near $r=0$ and from the mass. In planar $\mathcal N=4$ SYM the value $\mathcal R=-2$ covers the chiral primaries ${\rm Tr}\,X^\ell$ and the other scalar operators dual to supergravity fields, which after diagonalization have standard kinetic terms in five dimensions. Their dimensions grow linearly with $\ell$, the angular momentum on $S^5$, so for them \eqref{eq:light} reads $\ell\ll(\beta\omega)^{2/3}$. The spatial momentum is restricted in the same way. It adds the term $-\mathbf k^2/r^2$ to the bracket in \eqref{eq:wave}, and near the singularity this term can be neglected when $\beta|\mathbf k|\ll(\beta\omega)^{(d-2)/(2d-2)}$, which is $(\beta\omega)^{1/3}$ in $d=4$ (appendix~\ref{app:smearing}). The value $\mathcal R=-2$ thus requires that the mass and all momenta of the wave are small compared with these powers of the frequency, and in particular compared with the frequency itself. Different operators differ through $\nu$, which enters \eqref{eq:rho} as the phase $e^{-\ic\pi\nu}$, and through these corrections.

A gauge field behaves differently, because its kinetic term weighs the transverse directions differently. At zero momentum, the transverse component $A_x=e^{-\ic\omega t}a(r)$ obeys $(r^{d-3}f\,a')'+\omega^2r^{d-3}a/f=0$, which near the singularity becomes $\del_\zeta(r^{d-3}\del_\zeta a)+\omega^2r^{d-3}a=0$. The factor $r^{d-3}$ now vanishes as $\zeta^{(d-3)/(d-1)}$, and the solutions are $\zeta^{1/(d-1)}$ times Bessel functions of order $\nu_s=1/(d-1)$. The decomposition \eqref{eq:monodromy} generalizes to $H^{(1)}_{\nu_s}(x)+2\cos(\pi\nu_s)\,e^{-\ic\pi\nu_s}H^{(2)}_{\nu_s}(x)$. At large $x$ the Hankel functions of order $\nu_s$ differ from those of order zero by the phases $e^{\mp\ic\pi\nu_s/2}$, so in the basis of the WKB waves the factor $e^{-\ic\pi\nu_s}$ cancels, and we obtain
\beq\label{eq:Rcurrent}
\mathcal R_{\rm current}=-2\cos\frac{\pi}{d-1}.
\eeq
In $d=4$ this gives $\mathcal R=-1$. Near the boundary the gauge field behaves like a scalar with $\nu=1$, so the condition $e^{-\ic\pi\nu}\mathcal R\,e^{\ic\omega_nt_\ast}=1$ for the high overtones (\S~\ref{sec:qnm}) gives $\fw_n=n(1-\ic)$, which is the exact spectrum of the R-current correlator of $\mathcal N=4$ SYM at zero momentum \cite{Afkhami-Jeddi:2025wra}. In $d=3$ the Maxwell field is conformally invariant in the bulk, its equation in terms of $r_\ast$ has no potential, and the reflection coefficient vanishes.

\subsection{Breakdown of classical gravity}\label{sec:scales}

The reflection coefficient is fixed near the singularity, where $|x|\sim1$. Near $r=0$ the Kretschmann scalar of the black brane grows like $R_{\mu\nu\rho\sigma}R^{\mu\nu\rho\sigma}\propto(r_h/r)^{2d}$, so the curvature there is of order $(r_h/r)^d$ in AdS units. With \eqref{eq:x}, the radius $r_{\rm refl}$ at which the wave is reflected and the curvature length there are
\beq\label{eq:rrefl}
\frac{r_{\rm refl}}{r_h}\sim(\beta\omega)^{-\frac{1}{d-1}} ,\qquad \ell_{\rm curv}(r_{\rm refl})\sim(\beta\omega)^{-\frac{d}{2(d-1)}} .
\eeq
The phase of the oscillating term is accumulated along the whole path of the wave, but its amplitude is set where the curvature is highest. The first effects beyond classical gravity that the oscillation feels are therefore those that grow with the curvature.

Classical gravity fails when $\ell_{\rm curv}$ becomes comparable to the string length $\ell_s$, measured in AdS units. There the tidal forces on an infalling string are of the order of the string scale, and a massless probe that reaches this region turns into an excited string \cite{Zigdon:2024ljl}. \SS{There the tidal forces on an infalling string become string-sized, and a massless probe that reaches this region is stretched into excited string states~\cite{Zigdon:2024ljl}.} This happens at the radius $r_s\sim r_h\,\ell_s^{2/d}$, and the reflection region reaches it at the frequency
\beq\label{eq:omegas}
\beta\omega_{\rm s}\sim\ell_s^{-\frac{2(d-1)}{d}} ,
\eeq
with $\ell_s$ replaced by the Planck length $\ell_P$ in M-theory. In planar $\mathcal N=4$ SYM the string length is $\ell_s=\lambda^{-1/4}$, which gives $r_s\sim r_h\lambda^{-1/8}$ and $\beta\omega_{\rm s}\sim\lambda^{3/8}$.

One might expect string effects to appear earlier, at $\beta\omega\sim\lambda^{1/4}$, where the frequency in AdS units reaches the mass of the first excited string states. However, the energy of a massless particle depends on the frame, and a large energy alone does not take the particle out of the low-energy effective action. What matters at zero momentum is the curvature that the wave meets (see \cite{Zigdon:2024ljl} for this scale in other black holes)\SS{(See the discussion of \cite{Zigdon:2024ljl} for multiple examples)}.  In the reflection region, the energy of the wave measured by observers at fixed $t$ and $\mathbf x$ is $\omega/\sqrt{|f|}\sim1/\ell_{\rm curv}(r_{\rm refl})$, which at $\beta\omega\sim\lambda^{1/4}$ is still smaller than the string mass by a factor $\lambda^{-1/12}$, and reaches it only at $\omega_{\rm s}$. Accordingly, the correction that we find in \S~\ref{sec:n4} is of order $0.03\,\lambda^{-1/2}$ at $\beta\omega\sim\lambda^{1/4}$, and nothing special happens there. At nonzero momentum the string can also be excited at lower curvature, by tidal forces \cite{Dodelson:2020lal, Zigdon:2024ljl}, which we do not consider in this paper.

Gravitational backreaction is a separate effect, which we do not compute. We take its scale from \cite{Batra:2026gbq,Liu:2026luf}, where the backreaction of the probe on the geometry appears in the bounce term as a phase of order $G_N\omega^2$, which becomes of order one at $\beta\omega\sim c_T^{1/2}$. Here $c_T\sim1/G_N$ is the coefficient of the two-point function of the stress tensor, which unlike the Weyl anomaly is defined in every dimension.

Table~\ref{tab:scales} lists the two scales for the three standard examples of holography, up to factors of order one. Here $\lambda=g_{\rm YM}^2N=4\pi g_sN$ is the 't~Hooft coupling of $\mathcal N=4$ SYM, $k$ is the Chern-Simons level of ABJM theory, and $k\ll N^{1/5}$ is the regime described by M-theory. In each case the string or Planck scale is reached first, by a large power of $N$. In the range $1\ll\beta\omega\ll\beta\omega_{\rm s}$ the classical reflection coefficient is thus reliable, and its first correction comes from the leading higher-derivative term of string theory or M-theory. For heavy operators, which violate \eqref{eq:light}, the wave turns around before it reaches $r_{\rm refl}$, and the relevant scale is set by spacelike geodesics instead \cite{Komargodski:2026oob}. For such operators the thermal one-point functions measure the proper time to the singularity~\cite{Grinberg:2020fdj}.

\begin{table}[t]
\centering
\renewcommand{\arraystretch}{1.5}
\begin{tabular}{|l|c|c|c|c|}
\hline
theory & $d$ & $\gamma$ & $\beta\omega_{\rm s}$ & $\beta\omega_{\rm back}$\\
\hline
planar $\mathcal N=4$ SYM & 4 & $\tfrac18\zeta(3)\lambda^{-3/2}$ & $\lambda^{3/8}$ & $N$\\
\hline
ABJM theory, $k\ll N^{1/5}$ & 3 & $1/12kN$ & $(kN)^{2/9}$ & $k^{1/4}N^{3/4}$\\
\hline
$(2,0)$ theory & 6 & $1/1536N^2$ & $N^{5/9}$ & $N^{3/2}$\\
\hline
\end{tabular}
\caption{The coupling $\gamma$ of the Weyl$^4$ term (\S~\ref{sec:valid} and \S~\ref{sec:m}), the frequency $\omega_{\rm s}$ at which the reflection region reaches the string or Planck scale, and the frequency $\omega_{\rm back}\sim c_T^{1/2}/\beta$ at which backreaction is estimated to set in \cite{Batra:2026gbq,Liu:2026luf}. For the two scales we show only the powers.}
\label{tab:scales}
\end{table}

\section{The reflection coefficient of \texorpdfstring{$\mathcal N=4$}{N=4} SYM at finite coupling}\label{sec:n4}

In this section we set $d=4$ and compute the leading correction to the reflection coefficient of $T_{xy}$ at large frequency, which comes from the $\alpha'^3$ term of type IIB string theory. This term also changes the temperature of the black brane, and we always compare with classical gravity at fixed temperature, i.e., at fixed $\fw=\beta\omega/2\pi$. With $\gamma$ the coefficient of the correction in \eqref{eq:action}, the first-order change of a quantity $Q$ is $\delta Q=\gamma\,\del_\gamma Q|_{\gamma=0}$ at fixed $\fw$, so that $\delta\mathcal R/\mathcal R$ is the relative change of the reflection coefficient.

\subsection{The effective action at order \texorpdfstring{$\alpha'^3$}{alpha'3}}\label{sec:valid}

In this subsection we explain why the action \eqref{eq:action} is all that we need for $T_{xy}$ at this order. The calculation itself starts in \S~\ref{sec:corrected}.

Planar $\mathcal N=4$ SYM at 't~Hooft coupling $\lambda$ is dual to classical type IIB string theory on AdS$_5\times S^5$, with $\alpha'=\lambda^{-1/2}$ in units of the AdS radius. In type II string theory the supergravity action receives no corrections at order $\alpha'$ or $\alpha'^2$, which maximal supersymmetry does not allow, unlike in the bosonic and heterotic strings, where terms quadratic in the curvature appear already at order $\alpha'$. The first correction appears at order $\alpha'^3$. It is quartic in the curvature, and its coefficient is proportional to $\zeta(3)$ \cite{Gross:1986iv,Grisaru:1986vi}. Terms that involve the Ricci tensor can be removed by a field redefinition \cite{Tseytlin:1986zz}, which does not change $G_R$ at this order, so the gravitational part of the correction can be written in terms of the Weyl tensor $C$. In five dimensions the action reads \cite{Gubser:1998nz}
\beq\label{eq:action}
I=\frac{1}{16\pi G_N}\int \diff^{5}x\,\sqrt{-g}\,\Big[R+12+\gamma\,\W\Big],\qquad \gamma=\frac{\zeta(3)}{8}\,\lambda^{-3/2},
\eeq
with $\W$ given by
\beq\label{eq:W}
\W=C^{hmnk}C_{pmnq}C_h{}^{rsp}C^q{}_{rsk}+\frac12\,C^{hkmn}C_{pqmn}C_h{}^{rsp}C^q{}_{rsk}.
\eeq
Unitarity and causality of the ten-dimensional amplitude require $\gamma>0$ \cite{Guerrieri:2021ivu}, and since our results are linear in $\gamma$, their sign is fixed.

In ten dimensions the quartic term is the contraction $t_8t_8R^4$ plus a term with two $\epsilon$ tensors. Here $t_8$ is a tensor with eight indices, fixed by $t_8M^4=24\,{\rm tr}M^4-6\,({\rm tr}M^2)^2$ for an antisymmetric matrix $M$. In $t_8t_8R^4$ one $t_8$ is contracted with the first pair of indices of each of the four Riemann tensors, and the other with the second pair. For any Weyl tensor
\beq\label{eq:t8}
768\,\W=t_8t_8C^4-\frac14\,\delta^{a_1\cdots a_8}_{b_1\cdots b_8}\,C^{b_1b_2}{}_{a_1a_2}C^{b_3b_4}{}_{a_3a_4}C^{b_5b_6}{}_{a_5a_6}C^{b_7b_8}{}_{a_7a_8},
\eeq
and the last term, which comes from the two $\epsilon$ tensors, vanishes when the Weyl tensor is nonzero in fewer than eight directions. Since the two radii of AdS$_5\times S^5$ are equal, the ten-dimensional Weyl tensor of the black brane times $S^5$ is the five-dimensional Weyl tensor of the black brane, and only $t_8t_8C^4=768\,\W$ contributes \cite{Gubser:1998nz}. For the perturbed metric the two Weyl tensors differ by terms proportional to $R_{\mu\nu}+4g_{\mu\nu}$. This combination vanishes by the leading equations of motion, so these terms can again be removed by a field redefinition (appendix~\ref{app:general} contains an explicit check).

In the planar limit, the equation for $h^x{}_y$ that follows from \eqref{eq:action} is complete at order $\lambda^{-3/2}$. The term $\gamma\W$ shifts the dilaton and the radius of the $S^5$ at order $\gamma$. In five-dimensional Einstein frame these scalars enter the equations of the metric quadratically, so their shifts act back on the metric only at order $\gamma^2$. At zero momentum $h^x{}_y$ has spin two under rotations in the $xy$ plane, so it cannot mix with scalar fluctuations \cite{Gubser:1998nz,Pawelczyk:1998pb}.

The action at order $\alpha'^3$ also contains terms built from the five-form field strength $F_5$ and its covariant derivative \cite{Paulos:2008tn}, which do not change the background, the entropy density or the shear viscosity at this order \cite{Myers:2008yi,Buchel:2008ae}. Since $h^x{}_y$ cannot mix with fluctuations of the four-form potential either, we may take $F_5=4\,({\rm vol}_{M_5}+{\rm vol}_{S^5})$, with ${\rm vol}_{M_5}$ the volume form of the perturbed five-dimensional metric \cite{Freund:1980xh}. This five-form is covariantly constant, since each of the two volume forms is, so the terms with $\nabla F_5$ vanish. The remaining ones reduce to five-dimensional invariants with fewer than four Weyl tensors, that is, to $C^3$, $C^2$, $R$ and a constant. The coefficients of $C^3$ and $C^2$ must vanish, since such terms would change the three-point function of the stress tensor (see \cite{Paulos:2008tn, Myers:2008yi, Buchel:2008ae} for details), which in $\mathcal N=4$ SYM is fixed by supersymmetry and does not depend on $\lambda$ \cite{Lee:1998bxa,Hofman:2008ar}. The other two only renormalize Newton's constant and the AdS radius. The resulting equation is the one used in \cite{Stricker:2013lma,Waeber:2015oka,Grozdanov:2016vgg}. Our results for $T_{xy}$ at first order in $\gamma$, including the subleading terms in the frequency, are therefore predictions of type IIB string theory. In the M-theory examples of \S~\ref{sec:m} only the leading term is a prediction, because the action is not known completely there. \SS{Unlike M-theory (there, subleading terms are not predictions) as stated in section 5.1.}

The effects that we neglect are small for $1\ll\beta\omega\ll\lambda^{3/8}$. In the reflection region $\alpha'$ times the curvature is of order $\lambda^{-1/2}(\beta\omega)^{4/3}$. Since $\gamma\W$ is quartic in the curvature, its size relative to the Einstein-Hilbert term is of order $\gamma C^3\sim\lambda^{-3/2}(\beta\omega)^4$. The next terms of the tree-level action are $D^4R^4$ at order $\alpha'^5$, with a coefficient proportional to $\zeta(5)$, and terms at order $\alpha'^6$ proportional to $\zeta(3)^2$, while there are no terms at order $\alpha'^4$ \cite{Stieberger:2013wea}. Covariant derivatives count like the square root of the curvature, so relative to the first correction these terms are suppressed by $\lambda^{-1}(\beta\omega)^{8/3}$ and $\lambda^{-3/2}(\beta\omega)^4$. Effects suppressed by $1/N$ vanish in the planar limit. Among them is the one-loop contribution to the $R^4$ term \cite{Green:1997tv}, which replaces $\gamma$ by $\gamma_{\rm eff}=\frac18\zeta(3)\lambda^{-3/2}+\frac{1}{384}\lambda^{1/2}N^{-2}$ and also gives the correction of order $1/N^2$ to $\eta/s$ \cite{Myers:2008yi}. Loops of gravitons in the reflection region are suppressed by $(\ell_P/\ell_{\rm curv})^8\sim(\beta\omega)^{16/3}/N^2$. Finally, the $\alpha'$ expansion breaks down at $r\lesssim r_s$, where the curvature reaches the string scale, but $\mathcal R$ is fixed along a path at a distance of order $r_{\rm refl}\gg r_s$ from $r=0$ (\S~\ref{sec:rho}), and its first-order change does not depend on the radius of the arc around $r=0$ (appendix~\ref{app:keyhole}). Our result therefore requires only that the corrected wave equation hold in the region that the path crosses, and no assumption about what replaces the singularity in string theory enters at this order.

\subsection{The corrected background and wave equation}\label{sec:corrected}

To first order in $\gamma$, the black brane becomes \cite{Gubser:1998nz,Pawelczyk:1998pb}
\beq\label{eq:bg}
\diff s^2=-f_t\,\diff t^2+\frac{\diff r^2}{f_r}+r^2\diff\mathbf x^2,\qquad
\begin{aligned}
f_t&=f\big[1-15\gamma\big(5r^{-4}+5r^{-8}-3r^{-12}\big)\big],\\
f_r&=f\big[1-15\gamma\big(5r^{-4}+5r^{-8}-19r^{-12}\big)\big],
\end{aligned}
\eeq
with $f=r^2-r^{-2}$. The horizon stays at $r=1$, and the temperature becomes $T=(1+15\gamma)/\pi$.

We write the graviton as $h^x{}_y=e^{-\ic\omega t}\phi(r)$. The second variation of \eqref{eq:action} around the background \eqref{eq:bg} gives, after integration by parts, a radial action $\int \diff r\,\mathcal L$ with \cite{Buchel:2004di,Buchel:2008sh,Myers:2008yi}
\beq\label{eq:lag}
\begin{aligned}
2\mathcal L&=P_0\,\phi^2+P_1\,\phi'^2+P_2\,\phi''^2,\\
P_2&=8\gamma\,r^{-5}f^2,\\
P_1&=-r^3\sqrt{f_tf_r}+\gamma\big[4r^{-5}f\,(16-13r^{-4})-16r^{-5}\omega^2\big],\\
P_0&=\frac{r^3\omega^2}{\sqrt{f_tf_r}}+\frac{\gamma}{f^2}\Big[\big(-168r^{-3}+836r^{-7}-540r^{-11}\big)\omega^2+8r^{-5}\omega^4\Big].
\end{aligned}
\eeq
The terms without an explicit factor of $\gamma$ are the action of a massless scalar on the corrected background, and the others come from $\W$. The Euler-Lagrange equation, $(P_2\,\phi'')''-(P_1\,\phi')'+P_0\,\phi=0$, is of fourth order. Its two additional solutions are artifacts of truncating the action: they vary on a scale of order $\gamma^{1/2}$ and have no expansion in powers of $\gamma$. The physical solution does have such an expansion, and for it we can use the zeroth-order equation to remove $\phi''$ and its derivatives from the terms of order $\gamma$, which is exact at this order. This step is known as order reduction. In the variable $u=1/r^2$, for which $f=r^2(1-u^2)$, the result is the second-order equation
\beq\label{eq:SL}
\del_u\ls\frac{1-u^2}{u}\,\big(1+\gamma q_1\big)\,\del_u\phi\rs+\frac{\fw^2}{u^2(1-u^2)}\,\big(1+\gamma q_0\big)\,\phi=0,
\eeq
with
\beq\label{eq:q}
q_0=30+75u^2-573u^4+663u^6,\qquad q_1=-75u^2+141u^4+129u^6 .
\eeq
This agrees with the equation for the tensor channel at zero momentum found in \cite{Grozdanov:2016vgg}.

The constant $q_0(0)=30$ in \eqref{eq:SL} accounts for the change of temperature, since $\omega^2=4\fw^2(1+30\gamma)$ in units $r_h=1$. At the horizon $q_0(1)=q_1(1)=195$. This equality is required by regularity at fixed temperature, since the exponent of the ingoing solution at $u=1$ is $-\frac{\ic\fw}{2}\big[1+\frac\gamma2\big(q_0(1)-q_1(1)\big)\big]$, and it must remain $-\ic\fw/2$. Near the singularity, where $u\to\infty$, the leading terms are $q_0\simeq663u^6$ and $q_1\simeq129u^6$, which grow like $r^{-12}$.

We can check \eqref{eq:lag} in two limits. At low frequency, its conserved flux gives $\eta/s=\frac{1}{4\pi}(1+120\gamma)$, which is the known result \cite{Buchel:2008sh,Myers:2008yi}. At high frequency, the terms of order $\gamma\omega^4$ in \eqref{eq:lag} cancel in the WKB dispersion relation, and for this reason $q_0$ and $q_1$ do not depend on $\fw$.

\subsection{The reflection coefficient at first order}\label{sec:wkb-gamma}

We now solve \eqref{eq:SL} in the three regions of \S~\ref{sec:wkb}. Two of them give no correction: the region near the boundary is unchanged, and in the WKB region the phase, and with it $t_\ast$, stays the same.\footnote{The WKB amplitude factor, however, receives $O(\gamma)$ corrections, but identically for ingoing and outgoing waves, so the ratio $\mathcal R$ remains unaffected.} The correction to $\mathcal R$ comes from the region near the singularity.

Near the boundary $u\sim\omega^{-2}$, and $q_0$ and $q_1$ reduce to the constant shift of the temperature, up to negligible terms of order $\gamma u^2$. At fixed $\fw$, the solutions there are the same as at $\gamma=0$.

We write \eqref{eq:SL} as $\del_u(\mathcal P\,\del_u\phi)+\mathcal Q\,\phi=0$. In the WKB region its solutions are $(\mathcal P\mathcal Q)^{-1/4}\exp\big(\pm\ic\int\sqrt{\mathcal Q/\mathcal P}\,\diff u\big)$. Since $\sqrt{\mathcal Q/\mathcal P}$ is its value at $\gamma=0$ times $1+\frac\gamma2(q_0-q_1)$, the phase accumulated between the boundary and a radius $r_m$ in the overlap with the region near the singularity changes by $\frac\gamma2\,\omega\int_\infty^{r_m}(q_0-q_1)\,\diff r/f$. Each term in $q_0-q_1$ is a power $r^{-4k}$ with $k\le3$. For $f=r^2-r^{-2}$ we have $r^{-4k}/f=1/f-\sum_{j=1}^kr^{2-4j}$, and therefore
\beq\label{eq:mellin}
\int_\infty^{r_m}\frac{\diff r}{f}\;r^{-4k}=r_\ast(0)+\sum_{j=1}^k\frac{r_m^{3-4j}}{4j-3}+O\big(r_m^3\big)\qquad(k=0,1,2,3) \ ,
\eeq
along the path of \S~\ref{sec:wkb}. The inverse powers of $r_m$ grow like $\gamma\omega r_m^{-9}$ as $r_m$ decreases. They are the tail at large $x$ of the correction near the singularity, to which we turn below, and they do not belong to the phase at the boundary. The constant term is the same for every $k$, so the phase changes by $\frac\gamma2\,\omega\,r_\ast(0)\,\big[q_0(1)-q_1(1)\big]$, which vanishes. Thus, at fixed temperature the position of the singular point, and with it $t_\ast$, does not change at order $\gamma$.

This conclusion does not depend on the particular polynomials in \eqref{eq:q}. At first order it holds for any correction to the action that is local and covariant, which will be important in \S~\ref{sec:m}, and the reason is a symmetry of the brane. For general $d$ we write the WKB phase of the corrected equation as $\frac d2\,\fw\int H\,\diff r/f$, with $H=1+\frac\gamma2(q_0-q_1)$, and we use the variable $\tilde u=(r_h/r)^d$, which is $r^{-d}$ in our units and $u^2$ for $d=4$. Two properties of $H$ matter. First, $H$ is a polynomial in $\tilde u$. Indeed, by the scaling symmetry the black brane depends on $r$ and on its energy density only through $\tilde u$, apart from overall powers of $r$. The dependence on the energy density is analytic, with one power of $\tilde u$ for each Weyl tensor. The coefficients of the corrected equation are therefore rational functions of $\tilde u$ whose poles can only be at the zero of $f$, $\tilde u=1$. In fact $H$ has no pole there, since the horizon of the corrected brane is regular. Second, the solutions behave at the horizon as $(r-1)^{\mp\frac{\ic\fw}{2}H(1)}$, and regularity at fixed temperature requires the exponents $\mp\ic\fw/2$, so that $H(1)=1$.

Now $f(e^{-2\ic\pi/d}r)=e^{-4\ic\pi/d}f(r)$, so $H\,\diff r/f$ is multiplied by $e^{2\ic\pi/d}$ under the rotation $r\to e^{-2\ic\pi/d}r$, which maps the real axis to the ray through the zero $r_c=e^{-2\ic\pi/d}$ of $f$. Between the two rays the integrand is analytic. The integrals from $r=0$ to infinity along the two rays, with each pole passed on the inside, are therefore equal. Here we drop powers of the cutoff at $r=0$, which belong to the region near the singularity as in \eqref{eq:mellin}. Near $r=0$ the integrand is a sum of powers $r^{jd-2}$ with integer $j$ and has no term in $1/r$, so the small arc that joins the two rays at the cutoff also gives only powers of the cutoff. By the rotation, the integral along the second ray is $e^{2\ic\pi/d}$ times the integral along the real axis with the pole passed above instead of below. The two ways of passing the pole differ by $2\pi\ic$ times the residue $H(1)/d$. Solving for the integral along the path of \S~\ref{sec:wkb}, which passes below the pole, we find for the phase of the bounce
\beq\label{eq:tstar-sym}
\omega\,t_\ast=d\,\fw\int_0^\infty\frac{H\,\diff r}{f}=\frac{2\pi\ic\,\fw\,H(1)}{1-e^{-2\ic\pi/d}}=\frac{\ic\,\beta\omega}{1-e^{-2\ic\pi/d}}=\frac{\beta\omega}{2}\lc\cot\frac\pi d+\ic\rc .
\eeq
This is \eqref{eq:tstar-int}, now for any $H$. In units of $\beta$, the complex time of the bounce is thus fixed by the symmetry of the planar brane under $r\to e^{2\ic\pi/d}r$, and a correction can change $t_\ast$ only through the temperature. That $H$ is a polynomial is essential. A function such as $\tilde u(1-\tilde u)/(1+\tilde u)^2$ also vanishes at the horizon, but it has a pole between the two rays, and it would shift $t_\ast$. We have assumed that $H$ does not depend on $\fw$, as for $\gamma\W$ (\S~\ref{sec:corrected}). Terms with more derivatives, such as $D^4R^4$, can add to $H$ powers of $\fw/r$, whose coefficients are polynomials in $\tilde u$ that vanish at $\tilde u=1$, by the same two properties.\footnote{Here we use that $\fw$ enters $H$ only through non-negative powers. This is the case at any finite order in derivatives, where the equation is a polynomial in $\omega$. A sum over all orders need not have this form (\S~\ref{sec:higher}). \SS{It is assumed that $\fw$ enters only as non-negative powers with polynomial coefficients.}} The factor $1-\tilde u=f/r^2$ then cancels $1/f$, and these terms contribute to $H\,\diff r/f$ only powers of $r$. Their integral gives powers of the cutoff alone, so they do not change $t_\ast$ either.

Near the singularity, \eqref{eq:SL} becomes
\beq\label{eq:near}
\del_x\ls x\lc1+\frac{c_1\epsilon}{x^4}\rc\del_x\phi\rs+x\lc1+\frac{c_0\epsilon}{x^4}\rc\phi=0,\qquad \epsilon=\gamma\lc\frac{\omega}{3}\rc^4,
\eeq
with $c_0=663$ and $c_1=129$, up to relative corrections of order $\omega^{-4/3}$. Inside the term of order $\gamma$ we may set $\omega=2\fw$, which is the relation in units $r_h=1$ at $\gamma=0$. The correction is of relative order $\epsilon/x^4$. It is negligible at large $x$, where the region near the singularity overlaps with the WKB region, and it acts where the wave is reflected, at $x\sim1$. We follow the solution that decays along the negative imaginary axis through the region near the singularity to the real axis, as in \S~\ref{sec:wkb}, and compute how the ratio of the two coefficients in \eqref{eq:psi-future}, which defines $\mathcal R$, changes at first order. To do so, we write \eqref{eq:near} as $M_0\phi+\gamma M_1\phi=0$, where $M_0\phi=\del_x(x\,\del_x\phi)+x\,\phi$ gives Bessel's equation and $\gamma M_1$ collects the terms with $\epsilon$. In appendix~\ref{app:keyhole} we show that
\beq\label{eq:dR-action}
\frac{\delta\mathcal R}{\mathcal R}=-\frac{\ic\pi}{8}\,\gamma\int_C\phi_0\,M_1\phi_0\,\diff x  \ ,
\eeq
where $\phi_0=H^{(1)}_0(x)+2H^{(2)}_0(x)$ is the zeroth-order solution \eqref{eq:monodromy}, and the path $C$ comes in along $\arg x=-3\pi/2$, which is the image of the negative imaginary $r$ axis, goes around $x=0$, and leaves along the positive real axis. Thus $\delta\mathcal R/\mathcal R$ is the first-order part of the action, evaluated on the zeroth-order solution. The integrals that appear are Mellin transforms of products of Hankel functions, and we find
\beq\label{eq:rule}
\frac{\delta\mathcal R}{\mathcal R}=-\frac{\pi^{3/2}}{2}\,\frac{\Gamma\big(\frac{\mu-1}{2}\big)}{\Gamma\big(\frac\mu2\big)^3}\ls c_0+\lc1-\frac2\mu\rc c_1\rs\,\gamma\lc\frac{\ic\omega}{d-1}\rc^{\mu},\qquad \mu=\frac{3d}{d-1}.
\eeq
We have written this formula for general $d$, since we use it again in \S~\ref{sec:gen}. For $d=4$ we have $\mu=4$, and the bracket equals $1455/2$, so that
\beq\label{eq:dlnR}
\frac{\delta\mathcal R}{\mathcal R}=\cK_4\,\gamma\,\omega^4,\qquad \cK_4=-\frac{485}{216}\,\pi^2\simeq-22.16 .
\eeq

Putting the three regions together, the only change is that the region near the singularity multiplies the outgoing wave by $1+\delta\mathcal R/\mathcal R$. Restoring $\beta$, which amounts to replacing $\pi\omega$ by $\beta\omega$, we find
\beq\label{eq:main-result}
\frac{\mathcal R_\gamma(\omega)}{\mathcal R(\omega)}=1-\frac{485}{216\pi^2}\,\gamma\,(\beta\omega)^4\ls1+O\big((\beta\omega)^{-4/3}\big)\rs
\eeq
for $1\ll\beta\omega\ll\lambda^{3/8}$. With $\gamma=\frac18\zeta(3)\lambda^{-3/2}$ this is \eqref{eq:main}. For real $\omega$ the factor is real and smaller than one, so the oscillating part $\rho_{\rm osc}$ of the spectral density is lowered by this factor. Along the line $\arg\omega=-\pi/4$, on which the high quasinormal frequencies lie, $\omega^4$ is negative, and the same correction increases $|\mathcal R|$. We use this in \S~\ref{sec:qnm}.

In the time domain, the bounce term of $G_R(\omega)$ is $\omega^{2\nu}\mathcal R(\omega)e^{\ic\omega t_\ast}$, and the correction multiplies it by $1+\cK_4\gamma\,\omega^4$ in units $r_h=1$. Each power of $\omega$ turns into a derivative with respect to time, so that near $t_\ast$ the retarded function, continued to complex time, takes the form
\beq\label{eq:time-domain}
G_R(t)\simeq\frac{A}{\big[\ic(t-t_\ast)\big]^{2\nu+1}}\ls1+\cK_4\gamma\,\frac{\Gamma(2\nu+5)}{\Gamma(2\nu+1)}\,\frac{1}{\big[\ic(t-t_\ast)\big]^{4}}+\dotsb\rs,
\eeq
with a constant $A$. This expansion holds for $|t-t_\ast|\gg\beta\lambda^{-3/8}$. In this range the correction looks like a stronger singularity at the same point, and neither the real nor the imaginary part of $t_\ast$ changes. At fixed horizon radius, on the other hand, the temperature changes to $T=(1+15\gamma)/\pi$ and $t_\ast$ changes by $\delta t_\ast=-\frac{15\pi}{2}\gamma(1+\ic)$, which should be kept in mind when comparing with the perturbative shift of the singularity at finite $\lambda$ mentioned in \cite{Dodelson:2025jff,Buric:2026sit}.

The same singularity controls the large-order behavior of the momentum-space thermal OPE at $\mathbf k=0$, which expands $G_R(\omega)$ in powers of $\omega^{-4}$ \cite{Grassi:2026ekz}. In time, the term $\omega^{2\nu-m}$ with $m=4n$ becomes a power $t^{m-2\nu-1}$, whose coefficient behaves at large $m$ like $m^{2\nu}|t_\ast|^{-m}$ in classical gravity, up to a constant and a sign. By \eqref{eq:time-domain}, and since $t_\ast^4=-\pi^4/4$ in units $r_h=1$, the correction multiplies it by $1+\cK_4\gamma\,m^4/t_\ast^4=1+\frac{485\,\zeta(3)}{432\,\pi^2}\,m^4\lambda^{-3/2}$, so that the coefficients of high order grow faster, as long as $m\ll\lambda^{3/8}$. The thermal OPE in position space \cite{Ceplak:2024bja} also needs the correction at nonzero momentum, since at coincident spatial points the integral over the momentum is dominated by $|\mathbf k|\sim\omega^{1/3}$ (see appendix~\ref{app:smearing}).

\subsubsection{Other fields}\label{sec:fields}

The same analysis applies to other fields. Once the corrected equation of a field has the form \eqref{eq:SL}, only the coefficients $c_0$ and $c_1$ of $u^6$ in $q_0$ and $q_1$ enter \eqref{eq:rule}, through the combination $c_0+(1-\frac2\mu)c_1$. Separately they depend on the choice of variables, since a change of the radial variable near the singularity, $x\to x+\alpha\epsilon\,x^{1-\mu}$, shifts them by $\alpha(2-\mu)$ and $\alpha\mu$. Table~\ref{tab:fields} lists the combination for three cases in $d=4$. Besides $h^x{}_y$, it contains a deformation of the internal space that stretches one direction and shrinks another, locally $\delta(\diff s^2_{S^5})\propto\diff y_1^2-\diff y_2^2$. Globally this is a transverse traceless tensor harmonic on $S^5$, in the representation $[2,\ell-2,2]$ of $SU(4)$ with $\ell\ge2$, dual to a scalar operator of dimension $\ell+4$ \cite{Kim:1985ez}. At linear order it does not mix with other fields, and since its mass and the curvature of the sphere do not matter near the singularity, all these harmonics behave in the same way there, as long as $\ell\ll(\beta\omega)^{2/3}$ (appendix~\ref{app:general}). For comparison, we include a massless scalar with a standard kinetic term in \eqref{eq:bg}, which feels $\W$ only through the background and does not describe an operator of $\mathcal N=4$ SYM. Its equation is \eqref{eq:SL} with $q_0=30+75u^2+75u^4-165u^6$ and $q_1=-75u^2-75u^4+165u^6$.

\begin{table}[t]
\centering
\small
\renewcommand{\arraystretch}{1.5}
\begin{tabular}{|l|c|c|}
\hline
field & $c_0+\frac12c_1$ & $\delta\mathcal R/(\gamma\fw^4\mathcal R)$\\
\hline
graviton $h^x{}_y$ & $\frac{1455}{2}$ & $-\frac{970}{27}\pi^2\simeq-354.6$\\
\hline
internal deformation & $\frac{555}{2}$ & $-\frac{370}{27}\pi^2\simeq-135.3$\\
\hline
scalar, background only & $-\frac{165}{2}$ & $+\frac{330}{81}\pi^2\simeq+40.2$\\
\hline
\end{tabular}
\caption{The first-order change of the reflection coefficient in $d=4$ for three fields, with $\fw=\omega/2\pi T$. The second column is the combination of the near-singularity coefficients that enters \eqref{eq:rule}. For the graviton, $c_0=663$ and $c_1=129$.}
\label{tab:fields}
\end{table}

For $h^x{}_y$ and the internal deformation the correction lowers $|\mathcal R|$ on the real axis, while for the scalar that only feels the background it raises it. For the graviton, the combination $\frac{1455}{2}$ is the sum of $-\frac{165}{2}$ from the change of the background and $810$ from the direct coupling of $h^x{}_y$ to $\W$. In this frame,\footnote{The split between ``background'' and ``direct coupling'' is not invariant: a field redefinition $g\to g+\gamma\,(\text{Ricci terms})$ can move contributions between the two; only the sum is physical.} the suppression of the oscillation for $T_{xy}$ therefore comes from the direct coupling of the graviton to the Weyl tensor. 

Other operators need more of the $\alpha'^3$ action than $\W$. For the R-current and for the chiral primaries ${\rm Tr}\,X^\ell$, the dual fields involve the four-form potential \cite{Kim:1985ez}, and the terms of the $\alpha'^3$ action with $\nabla F_5$ are not suppressed near the singularity. An effective action of this kind was used for the conductivity in \cite{Hassanain:2011fn}. For the dilaton, which is dual to ${\rm Tr}\,F^2$, one needs the coupling $e^{-3\phi_{\rm dil}/2}\W$ together with the terms with derivatives of the dilaton. Once the corrected equation of such a field is known near the singularity, the computation of appendix~\ref{app:keyhole} applies, with Bessel functions of the appropriate order.

\section{Spectral density and quasinormal modes}\label{sec:tests}

The reflection coefficient enters two observables, the oscillating term of the spectral density at real frequency and the high quasinormal overtones. In this section, we work out the consequences of \eqref{eq:main-result} for both, and test them against numerical solutions of the full first-order equation. From the same numerics we extract the next term in the expansion at large frequency.

\subsection{The oscillation at real frequency}\label{sec:beyond}

\begin{figure}[t]
\centering
\includegraphics[width=0.7\textwidth]{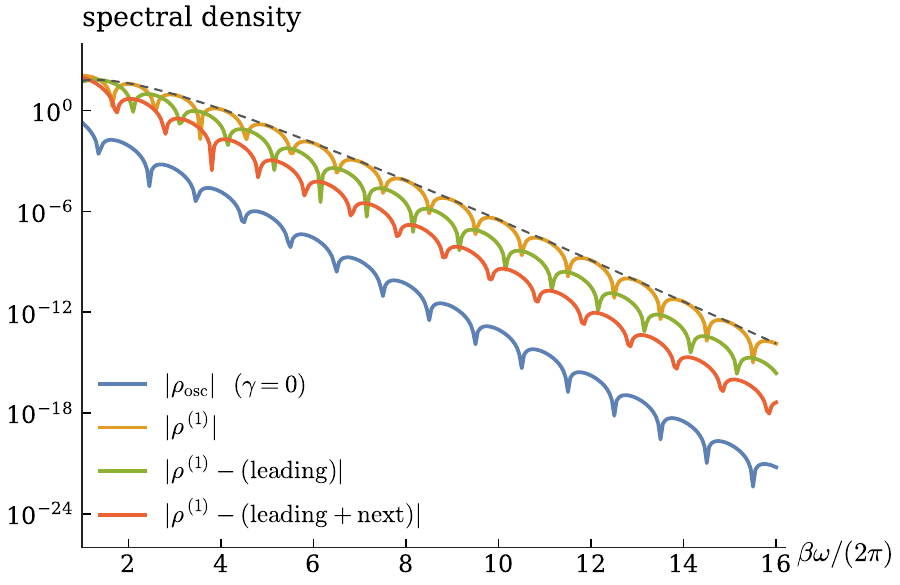}
\caption{Logarithmic plot of the first-order change $|\rho^{(1)}|$ of the spectral density of $T_{xy}$ at fixed temperature and of the classical oscillation $|\rho_{\rm osc}|$, in units of the vacuum density. The green and red curves are what remains of $\rho^{(1)}$ after subtracting the prediction \eqref{eq:pred-w}, and then also the next term of \eqref{eq:next}. The dashed line is $\frac{3880\pi^2}{27}\fw^4e^{-\pi\fw}$, and the dips are the zeros of the oscillation.}
\label{fig:realw}
\end{figure}

We have checked \eqref{eq:main-result} against a direct numerical solution of the first-order equation that follows from \eqref{eq:lag}, without any approximation near $r=0$. The method is described in appendix~\ref{app:numerics}. At fixed temperature we write the spectral density as $\rho=\rho^{(0)}+\gamma\rho^{(1)}+O(\gamma^2)$, and we normalize both terms by the vacuum spectral density $\omega^{2\nu}$. Since $\delta\mathcal R/\mathcal R$ is real at leading order on the real axis, \eqref{eq:delta} and \eqref{eq:dlnR} predict
\beq\label{eq:pred-w}
\frac{\rho^{(1)}(\fw)}{\omega^{2\nu}}=-\frac{970\pi^2}{27}\,\fw^4\,\rho_{\rm osc}(\fw)\,\big[1+O(\fw^{-4/3})\big].
\eeq
Figure~\ref{fig:realw} shows $\rho^{(1)}/\omega^{2\nu}$, computed numerically for $1\le\fw\le16$, together with the classical oscillation $\rho_{\rm osc}$, on a logarithmic scale. Following \cite{Afkhami-Jeddi:2025wra}, we also show what remains after we subtract the prediction \eqref{eq:pred-w}, and after we also subtract the next term of \eqref{eq:next} below, which at this order is $\frac{3880\pi^2}{27}\fw^{8/3}e^{-\pi\fw}\Re(a\,e^{\ic\pi\fw})$, with the coefficient $a$ taken from the quasinormal modes. Each subtraction lowers the remainder by a factor of order $\fw^{4/3}$, and at $\fw=16$ the two subtractions together remove more than three orders of magnitude.

A second check uses the extrema $\fw_m$ of $e^{\pi\fw}\rho_{\rm osc}(\fw)$, which lie close to $\fw_m\simeq m$. There $-\del_\gamma\ln|\rho_{\rm osc}|=\frac{970\pi^2}{27}\fw_m^4[1+O(\fw^{-4/3})]$. This quantity is insensitive to a change of the phase of the oscillation at leading order, so it measures the change of the amplitude. The ratio of the two sides grows from $0.712$ at $\fw\simeq1.9$ to $0.967$ at $\fw\simeq10.0$, and fits in powers of $\fw^{-4/3}$ give 1.0000 ± 0.0002 for its limit, where the uncertainty is the spread of the fits (table~\ref{tab:summary}). The same numerics show that the spectral density computed from the first-order equation has no power-law terms at order $\gamma$, so that within this effective description the correction to $\rho_{\rm osc}$ is the whole correction to $\rho$ at large frequency.

The first correction to \eqref{eq:dlnR} is of relative order $\fw^{-4/3}$. It comes from the terms of order $u^4$ in $q_0$ and $q_1$, and from the term of order $r^4$ in $f$ near $r=0$, which acts together with the terms of order $u^6$. The terms of order $u^4$ alone follow from \eqref{eq:rule} with $\mu=8/3$, and give $-805\,e^{\ic\pi/3}\gamma\fw^{8/3}$. The term from $f$ requires the matching at second order, and we extract the total from the quasinormal modes of \S~\ref{sec:qnm} instead, where it can be measured precisely. We write the result as
\beq\label{eq:next}
\frac{\delta\mathcal R}{\mathcal R}=-\frac{970\pi^2}{27}\,\gamma\,\fw^4\ls1+a\,\fw^{-4/3}+O\big(\fw^{-8/3}\big)\rs,\qquad a=(1.4079\pm0.0003)\,e^{-2\ic\pi/3},
\eeq
where the uncertainty is the spread of the fits described in \S~\ref{sec:qnm}. The second term is equal to $(499.2\pm0.1)\,e^{\ic\pi/3}\gamma\fw^{8/3}$. Its real part, $-0.704\,\fw^{-4/3}$ relative to the leading term, also describes the extrema at real frequency, whose ratio to the leading prediction approaches $1-0.704\,\fw^{-4/3}$ with a remainder that decreases roughly like $\fw^{-8/3}$. Its imaginary part shifts the phase of the oscillation by $432\,\gamma\fw^{8/3}$. There is no term linear in $\fw$, in agreement with the argument for the WKB region. Each of the two terms in \eqref{eq:next} is a negative number times a power of $\ic\fw$, namely $-354.6\,\gamma(\ic\fw)^4$ and $-499.2\,\gamma(\ic\fw)^{8/3}$.

\subsection{Quasinormal modes}\label{sec:qnm}

The quasinormal frequencies are the poles of $G_R(\omega)$ in the lower half plane \cite{Starinets:2002br,Nunez:2003eq,Kovtun:2005ev}. We label them by the overtone number $n=1,2,\dots$ in the order of increasing distance from the real axis. At large overtone number they are controlled by the same complex time $t_\ast$ as the bounce \cite{Festuccia:2005pi,Amado:2008hw}, and in classical gravity also by the coefficient $\mathcal R=-2$ \cite{Natario:2004jd,Hartnoll:2026vhu}. In this subsection we show that they are controlled by the full coefficient $\mathcal R(\omega)$, including its correction near $r=0$, and we use this to find how the string correction moves them. The argument has three steps. First we write the sum over repeated bounces in a closed form, which is exact. Then we show that the result of \S~\ref{sec:wkb} for a single bounce remains valid at the complex frequencies of the poles. This is not obvious, since the Stokes lines of figure~\ref{fig:tortoise} move when $\omega$ becomes complex. Finally we vary the positions of the poles at first order in $\gamma$ and compare with numerical results.

\subsubsection{The sum over bounces}\label{sec:bounces}

A wave can also bounce off the singularity several times, and in the spectral density each further bounce is suppressed by another exponential factor \cite{Afkhami-Jeddi:2025wra}. Several bounces mean several trips between the boundary and the singularity, and each trip passes around $r=0$ once in the complex $r$ plane. In the two-sided geometry, a wave that has bounced once reaches the left boundary \cite{Fidkowski:2003nf} and is reflected there, and a second bounce brings it back to the right boundary. Figure~\ref{fig:penrose} shows the first bounce.

The sum over all bounces can be written in closed form. The reason is that the wave equation is of second order, so that any three of its solutions are linearly dependent. Besides $\phi_{\rm in}$ and $\phi_{\rm steep}$ we use the mirror image of $\phi_{\rm steep}$, which we call $\bar\phi_{\rm steep}$. It is the solution that is regular at the zero of $f$ in the upper half plane, $\bar r_c=e^{2\ic\pi/d}$, which is $r=\ic$ for $d=4$, and it is continued to the real axis along the mirror image of the path of $\phi_{\rm steep}$, so that it passes above the horizon. For real $\omega$ it is the complex conjugate of $\phi_{\rm steep}$ on the real axis. Near the boundary $\phi_{\rm steep}$ is the ingoing wave, and $\bar\phi_{\rm steep}$ is therefore the outgoing one. With a suitable normalization of $\phi_{\rm in}$ we have
\beq\label{eq:three}
\phi_{\rm in}=\phi_{\rm steep}+\kappa(\omega)\,\bar\phi_{\rm steep} \ , \qquad  \qquad \kappa(\omega)\simeq\ic\mathcal R\,e^{\ic\omega t_\ast} \ .
\eeq
This is the exact form of \eqref{eq:phi-in}. There the second solution was $\phi_{\rm out}$, which near the boundary is the same outgoing wave up to exponentially small terms, and we found $\kappa\simeq\ic\mathcal R\,e^{\ic\omega t_\ast}$ at large real frequency. We use $\bar\phi_{\rm steep}$ instead because $\phi_{\rm out}$ has a bounce of its own, the one of the advanced correlator, while $\bar\phi_{\rm steep}$ is a single wave near the boundary in the same way as $\phi_{\rm steep}$. We now read \eqref{eq:three} as an exact relation, which defines $\kappa(\omega)$ for every $\omega$. Near the boundary each solution has a source $\mathcal A$ and a response $\mathcal B$ (\S~\ref{sec:setup}), and by itself it would give the correlator $\mathcal B/\mathcal A$. We write $G_{\rm steep}$ and $\bar G_{\rm steep}$ for this ratio in the cases of $\phi_{\rm steep}$ and $\bar\phi_{\rm steep}$. Since $\mathcal A$ and $\mathcal B$ are linear in the solution, \eqref{eq:three} gives
\beq\label{eq:M}
\mathcal A_{\rm in}=\mathcal A_{\rm steep}\,\big[1-\mathcal M(\omega)\big],\qquad \mathcal M(\omega)\equiv-\kappa(\omega)\,\frac{\bar{\mathcal A}_{\rm steep}}{\mathcal A_{\rm steep}} ,
\eeq
and therefore
\beq\label{eq:series}
\begin{split}
G_R=\frac{\mathcal B_{\rm in}}{\mathcal A_{\rm in}}&=G_{\rm steep}+\big(G_{\rm steep}-\bar G_{\rm steep}\big)\,\frac{\mathcal M}{1-\mathcal M}\\
&=G_{\rm steep}+\big(G_{\rm steep}-\bar G_{\rm steep}\big)\,\big(\mathcal M+\mathcal M^2+\mathcal M^3+\dotsb\big) \ .
\end{split}
\eeq
The term with $\mathcal M^k$ is the contribution of $k$ bounces, and it is exactly the $k$-th power of the first one. Corrections in inverse powers of $\omega$ change the function $\mathcal M(\omega)$ and the prefactor, but they cannot change the form of the series. One can understand this as follows. The solution $\phi_{\rm steep}$ is not purely ingoing at the horizon. Adding $\kappa\,\bar\phi_{\rm steep}$ makes it ingoing, but the added wave changes the source at the boundary by the factor $1-\mathcal M$. Dividing by this factor restores the source, and expanding $1/(1-\mathcal M)$ corrects the source step by step, once for each further trip of the wave.

Each factor in \eqref{eq:series} has a simple meaning. As in \S~\ref{sec:rho}, at real frequency $G_{\rm steep}$ is $G_R^{\rm pert}$. In the same way $\bar G_{\rm steep}$ belongs to the advanced correlator, and for real $\omega$ it is the complex conjugate of $G_{\rm steep}$. Their difference is $\ic\rho^{\rm pert}$, where $\rho^{\rm pert}$ is the spectral density without the oscillation, which is $\omega^{2\nu}$ in $d=4$ for integer $\Delta$. At real frequency \eqref{eq:series} therefore gives the spectral density with all bounces included,
\beq\label{eq:rho-all}
\rho(\omega)=\rho^{\rm pert}(\omega)\ls1+2\Re\frac{\mathcal M}{1-\mathcal M}\rs  \ .
\eeq
The factor $\mathcal M$ is known at large frequency from \S~\ref{sec:realfreq}. We have $\kappa\simeq\ic\mathcal R\,e^{\ic\omega t_\ast}$, and in the normalization of \S~\ref{sec:wkb} the form of the Hankel functions of order $\nu$ at large argument gives $\bar{\mathcal A}_{\rm steep}/\mathcal A_{\rm steep}=\ic\,e^{-\ic\pi\nu}$, up to corrections in inverse powers of $\omega$, so that
\beq\label{eq:M-asym}
\mathcal M(\omega)=b\,\mathcal R(\omega)\,e^{\ic\omega t_\ast},\qquad b=e^{-\ic\pi\nu}\,\big[1+O(\omega^{-d})\big] \ .
\eeq
The factor $b$ comes from the region near the boundary and $\mathcal R(\omega)$ from the region near the singularity (appendix~\ref{app:d3}). The size of the correction to $b$ follows from the equation near the boundary. There the potential is $(\nu^2-\frac14)/r_\ast^2$ up to terms of relative order $r_\ast^{d}$, because the brane differs from pure AdS by terms of relative order $r^{-d}$. In the variable $s=-\omega r_\ast$ these terms are of relative order $(s/\omega)^d$, so they change the ratio of the two sources at relative order $\omega^{-d}$. The WKB region in between adds nothing at this order. The next term of the WKB phase is $\frac{1}{2\omega}\int V\,\diff r_\ast$, and $V\,\diff r_\ast=\big[\nu^2-\frac14+\frac{(d-1)^2}{4}\,r^{-d}\big]\diff r$ integrates to powers of $r$ with no constant term. These powers are the tails of the Bessel functions at the two ends. \SS{steps for deriving correction size} The first term of \eqref{eq:rho-all} is then \eqref{eq:rho}. At real frequency $|\mathcal M|\simeq2e^{-\beta\omega/2}$, which is why the first bounce was enough in \S~\ref{sec:rho}.

For the R-current of $\mathcal N=4$ SYM the factor $\mathcal M$ can be found exactly. In the variable $v=r^2$ the equation of the gauge field of \S~\ref{sec:otherfields} is $\big[(1-v^2)\,a'\big]'+\fw^2v\,a/(1-v^2)=0$, and $v=0$ is not a singular point of this equation. Nothing happens at the singularity, and between the point $v=-1$ and the horizon $\phi_{\rm steep}$ and $\bar\phi_{\rm steep}$ are one and the same function. They differ only in the side on which they are continued past the horizon and past the point $v=-1$. Continuing past the horizon gives $-\kappa=e^{-\beta\omega/2}$, and continuing past $v=-1$ gives $\bar{\mathcal A}_{\rm steep}/\mathcal A_{\rm steep}=e^{\ic\beta\omega/2}$,\footnote{Let $g$ be the solution that behaves as $(1+v)^{\fw/2}$ at $v=-1$. It is analytic for $-1<v<1$, where it is the sum of an ingoing and an outgoing part, which near the horizon are proportional to $(1-v)^{\mp\ic\fw/2}$. Continued to $v>1$ below the horizon the two parts are multiplied by $e^{\pm\pi\fw/2}$, and above it by $e^{\mp\pi\fw/2}$. The combination $\phi_{\rm steep}-e^{-\pi\fw}\bar\phi_{\rm steep}$ is therefore purely ingoing, and $\kappa=-e^{-\pi\fw}$. The sources can be compared on the other side of the boundary point, at $v<-1$, since the logarithm in the expansion near the boundary changes only the response. There the two continuations of $g$ are $e^{\mp\ic\pi\fw/2}$ times the same function, so that $\bar{\mathcal A}_{\rm steep}/\mathcal A_{\rm steep}=e^{\ic\pi\fw}$. With $\beta\omega=2\pi\fw$ this gives \eqref{eq:M-current}.} so that
\beq\label{eq:M-current}
\mathcal M_{\rm current}(\omega)=e^{\ic\omega t_\ast}
\eeq
with no corrections, in agreement with $b\,\mathcal R_{\rm current}=1$. With $\rho^{\rm pert}\propto\fw^2$, \eqref{eq:rho-all} then gives $\rho\propto\fw^2\sinh(\pi\fw)/\big(\cosh(\pi\fw)-\cos(\pi\fw)\big)$, which is the known spectral function of the R-current at zero momentum \cite{Myers:2007we,Afkhami-Jeddi:2025wra}. For other fields $r=0$ is a singular point, and passing it on the two sides is what replaces one by $b\,\mathcal R(\omega)$.

The poles of $G_R$ are the zeros of $\mathcal A_{\rm in}$. They come in pairs, $\omega_n$ and $-\bar\omega_n$, and we consider those with $\Re\omega_n>0$. Near them $\mathcal A_{\rm steep}$ does not vanish at large frequency (\S~\ref{sec:complex}), so by \eqref{eq:M} they are the solutions of
\beq\label{eq:pole}
\mathcal M(\omega_n)=1 .
\eeq
This condition is exact as well. It says that after one round trip between the boundary and the singularity the wave comes back with the same amplitude and phase.

\subsubsection{Complex frequencies}\label{sec:complex}

At real frequency $|\mathcal M|\ll1$, and \eqref{eq:pole} has no solution. To find the poles we need $\mathcal M(\omega)$ at complex $\omega$. The coefficients $\kappa$, $\mathcal A_{\rm steep}$ and $\bar{\mathcal A}_{\rm steep}$ relate solutions of the radial equation to each other, and they are analytic functions of $\omega$. Their form at large $|\omega|$, however, can be different in different directions of the complex $\omega$ plane. We now find the range of directions in which \eqref{eq:M-asym} holds.

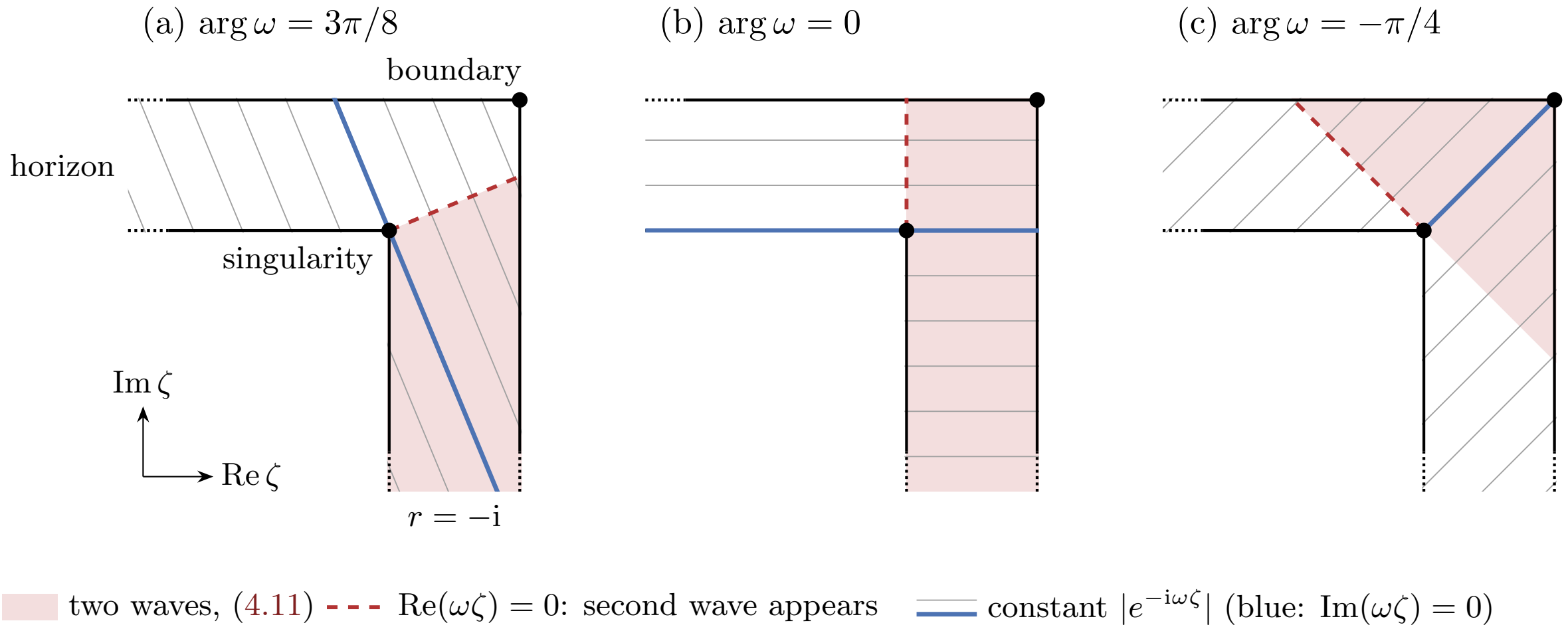
\begin{figure}[t]
\centering
\begin{tikzpicture}[font=\small]
    \def\zL{2.6}   
    \def\za{1.3}   
    \newcommand{\zetapanel}[1]{%
      \begin{scope}
        \clip (-\zL,-0.02) -- (-0.02,-0.02) -- (-0.02,-\zL) -- (\za+0.02,-\zL) -- (\za+0.02,\za+0.02) -- (-\zL,\za+0.02) -- cycle;
        \fill[mred!16,rotate=-#1] (0,-9) rectangle (9,9);
        \foreach \c in {-4.5,-4.05,...,4.5}{\draw[mgray,line width=0.35pt,rotate=-#1] (-9,\c) -- (9,\c);}
      \end{scope}
      \draw[line width=0.8pt] (-\zL+0.4,0) -- (0,0) -- (0,-\zL+0.4);
      \draw[line width=0.8pt] (\za,-\zL+0.4) -- (\za,\za) -- (-\zL+0.4,\za);
      \draw[line width=0.8pt,densely dotted] (-\zL,0) -- (-\zL+0.4,0) (-\zL,\za) -- (-\zL+0.4,\za) (0,-\zL) -- (0,-\zL+0.4) (\za,-\zL) -- (\za,-\zL+0.4);
      \begin{scope}
        \clip (-\zL,-0.02) -- (-0.02,-0.02) -- (-0.02,-\zL) -- (\za+0.02,-\zL) -- (\za+0.02,\za+0.02) -- (-\zL,\za+0.02) -- cycle;
        \draw[mblue,line width=1.3pt,rotate=-#1] (-9,0) -- (9,0);
        \draw[mred,line width=1.1pt,dashed] (0,0) -- ++(90-#1:9);
      \end{scope}
      \fill (0,0) circle (2.2pt);
      \fill (\za,\za) circle (2.2pt);
    }
    \begin{scope}[xshift=0cm]
      \zetapanel{67.5}
      \node[anchor=west] at (-\zL,\za+0.75) {(a) $\arg\omega=3\pi/8$};
      \node[anchor=north east,inner sep=2pt] at (-0.08,-0.08) {\footnotesize singularity};
      \node[anchor=south east,inner sep=2pt] at (\za+0.1,\za+0.06) {\footnotesize boundary};
      \node[anchor=east,inner sep=2pt] at (-\zL-0.05,0.5*\za) {\footnotesize horizon};
      \node[anchor=north,inner sep=2pt] at (0.5*\za,-\zL-0.05) {\footnotesize $r=-\ic$};
      \draw[-{Stealth[length=1.6mm]}] (-2.45,-2.45) -- (-1.75,-2.45) node[right,inner sep=2pt] {\footnotesize $\Re\zeta$};
      \draw[-{Stealth[length=1.6mm]}] (-2.45,-2.45) -- (-2.45,-1.75) node[above,inner sep=2pt] {\footnotesize $\Im\zeta$};
    \end{scope}
    \begin{scope}[xshift=5.15cm]
      \zetapanel{0}
      \node[anchor=west] at (-\zL,\za+0.75) {(b) $\arg\omega=0$};
    \end{scope}
    \begin{scope}[xshift=10.3cm]
      \zetapanel{-45}
      \node[anchor=west] at (-\zL,\za+0.75) {(c) $\arg\omega=-\pi/4$};
    \end{scope}
    \begin{scope}[yshift=-3.75cm]
      \fill[mred!16] (-3.85,-0.13) rectangle (-3.3,0.13);
      \node[anchor=west,inner sep=2pt] at (-3.27,0) {\footnotesize two waves, \eqref{eq:in-two}};
      \draw[mred,line width=1.1pt,dashed] (-0.62,0) -- (-0.02,0);
      \node[anchor=west,inner sep=2pt] at (0.01,0) {\footnotesize $\Re(\omega\zeta)=0$: second wave appears};
      \draw[mgray,line width=0.35pt] (5.25,0.07) -- (5.85,0.07);
      \draw[mblue,line width=1.3pt] (5.25,-0.07) -- (5.85,-0.07);
      \node[anchor=west,inner sep=2pt] at (5.88,0) {\footnotesize constant $|e^{-\ic\omega\zeta}|$ (blue: $\Im(\omega\zeta)=0$)};
    \end{scope}
\end{tikzpicture}
\caption{The fourth quadrant of figure~\ref{fig:tortoise} in the coordinate $\zeta$ for $d=4$, for three directions of $\omega$. The singularity and the boundary are the two corners, and the two strips lead to the horizon and to $r=-\ic$. In the shaded sector $\phi_{\rm in}$ has the two waves of \eqref{eq:in-two}. The boundary lies in it in (b) and (c), but not in (a).}
\label{fig:zeta}
\end{figure}

The frequency enters the two waves $e^{\mp\ic\omega\zeta}$ only through the product $\omega\zeta$, so it is simplest to use $\zeta$ itself as the coordinate. Figure~\ref{fig:zeta} shows the image of the fourth quadrant of figure~\ref{fig:tortoise} in the $\zeta$ plane. By \eqref{eq:S}, the singularity is the corner at $\zeta=0$ and the boundary is the corner at $\zeta=t_\ast/2$. The horizon and the point $r=-\ic$, where $\zeta$ diverges logarithmically, are at the far ends of two strips of width $\beta/4$. In this coordinate the wave equation is \eqref{eq:schr} with $r_\ast$ replaced by $\zeta$, and the potential can be neglected except within a distance of order $1/|\omega|$ from the two corners. Everywhere else the solutions are combinations of the plane waves $e^{\mp\ic\omega\zeta}$. For other values of $d$ the wedge $-2\pi/d\le\arg r\le0$ takes the place of the quadrant. The picture is the same, except that the interior angles at the two corners are $2\pi(d-1)/d$ and $2\pi/d$, and the direction from the singularity to the boundary is $\arg t_\ast=\pi/d$.

For $\omega=|\omega|e^{\ic\theta}$, the modulus $|e^{-\ic\omega\zeta}|=e^{\Im(\omega\zeta)}$ of the ingoing wave is constant along straight lines in the direction $\arg\zeta=-\theta$, and it grows fastest in the direction $\arg\zeta=\frac\pi2-\theta$. At real frequency these are the horizontal and the vertical direction (figure~\ref{fig:zeta}b). On horizontal lines $\Im\zeta$ is constant, as on the blue Stokes lines of figure~\ref{fig:tortoise}, and on vertical lines $\Re\zeta$ is constant, as on its red Stokes lines and its gray lines. For complex frequency the whole pattern is rotated by the angle $-\theta$. This rotation is the only effect of a complex frequency.

Far along the strip that leads to the horizon, the solution $\phi_{\rm in}$ is the single wave $e^{-\ic\omega\zeta}$. This is true also for $\Im\omega<0$, where this wave is the larger of the two in the strip and cannot be selected by its size. What defines $\phi_{\rm in}$ is its behavior when $r$ goes once around the horizon in the positive sense. This shifts $\zeta$ by $\ic\beta/2$, and $\phi_{\rm in}$ is the solution that is multiplied by $e^{\beta\omega/2}$, as $e^{-\ic\omega\zeta}$ is. Near the singularity this wave continues to the Hankel function $H^{(1)}_0(x)$ with $x\simeq-\omega\zeta$, as in \S~\ref{sec:wkb}. A solution that is a single wave on one side of a point where the WKB approximation fails is in general not a single wave on the other side. For the Hankel function, at large $|x|$,
\beq\label{eq:stokes}
H^{(1)}_0(x)\simeq\sqrt{\frac{2}{\pi x}}\;e^{-\ic\pi/4}\times
\begin{cases}
e^{\ic x}, & -\frac\pi2<\arg x<\frac{3\pi}{2},\\[3pt]
e^{\ic x}+\ic\mathcal R\,e^{-\ic x}, & -\frac{3\pi}{2}<\arg x<-\frac\pi2,
\end{cases}
\qquad\mathcal R=-2 .
\eeq
The second line is \eqref{eq:monodromy} in another form, since $H^{(1)}_0=\big(H^{(1)}_0+2H^{(2)}_0\big)-2H^{(2)}_0$, and in this sector the combination in brackets is the single wave $e^{\ic x}$, because it is the decaying function $K_0$ from which \eqref{eq:monodromy} started. The second wave appears across the ray $\arg x=-\frac\pi2$. On this ray the first wave is as large as it can be compared with the second, so the second one can appear there without a visible jump. This is the Stokes phenomenon. For real $\omega$ the ray is the red Stokes line at $\arg r=-\pi/6$ in figure~\ref{fig:tortoise}. \SS{For real $\omega$, this ray is the red line $\arg r=-\pi/6$ of figure~\ref{fig:tortoise}; for complex $\omega$ it rotates to $\arg\zeta=\frac\pi2-\theta$, the dashed ray in figure~\ref{fig:zeta}.} At leading order, the coefficient $\ic\mathcal R$ is a property of Bessel's equation, and it does not depend on the frequency.

In terms of $\zeta$, the ray is $\arg\zeta=\frac\pi2-\theta$, the direction from the singularity in which the ingoing wave grows fastest (dashed in figure~\ref{fig:zeta}), and the second sector is the half plane behind it, $-\frac\pi2-\theta<\arg\zeta<\frac\pi2-\theta$. There
\beq\label{eq:in-two}
\phi_{\rm in}\;\propto\;e^{-\ic\omega\zeta}+\ic\mathcal R\,e^{\ic\omega\zeta} .
\eeq
The strip of the horizon lies in the first sector when $\theta>-\frac\pi2$, and the boundary, which is in the direction $\arg\zeta=\frac\pi d$, lies in the second sector when $\theta<\frac\pi2-\frac\pi d$. For
\beq\label{eq:sector}
-\frac\pi2<\arg\omega<\frac\pi2-\frac\pi d
\eeq
the solution that is ingoing at the horizon therefore arrives at the boundary in the form \eqref{eq:in-two}. With $\zeta=\frac{t_\ast}{2}+r_\ast$, this is the ingoing wave $e^{-\ic\omega r_\ast}$ plus $\ic\mathcal R\,e^{\ic\omega t_\ast}$ times the outgoing wave $e^{\ic\omega r_\ast}$, as in \eqref{eq:phi-in}. On the real axis near the boundary the two waves are matched to the Hankel functions of order $\nu$ exactly as at real frequency, so that the source of $\phi_{\rm in}$ is proportional to $1-b\,\mathcal R\,e^{\ic\omega t_\ast}$. This is \eqref{eq:M} with \eqref{eq:M-asym}, up to terms that are exponentially small.\footnote{The terms that we drop are of relative order $e^{-\beta\omega}$ in this range, and they are no longer small at its lower end. Here we also used that $\mathcal A_{\rm steep}$ does not vanish. The wave equation is invariant under $r\to e^{2\ic\pi/d}r$ together with $\omega\to e^{2\ic\pi/d}\omega$, and this map takes $r_c$ to the horizon. Hence $\phi_{\rm steep}(r;\omega)\propto\phi_{\rm in}(e^{2\ic\pi/d}r;e^{2\ic\pi/d}\omega)$, and since the map only multiplies the two solutions near the boundary by constants, also $\mathcal A_{\rm steep}(\omega)\propto\mathcal A_{\rm in}(e^{2\ic\pi/d}\omega)$. The zeros of $\mathcal A_{\rm steep}$ are therefore the quasinormal frequencies rotated by $e^{-2\ic\pi/d}$, which lie along $\arg\omega=-3\pi/d$. For $d\le6$ this ray is outside the range \eqref{eq:sector}. For $d>6$ it is inside, and the range then ends at $-3\pi/d$ instead of $-\frac\pi2$. The ray $\arg\omega=-\pi/d$ of the quasinormal modes is inside in every $d$. \SS{Is it really obvious to see?}} The result of \S~\ref{sec:realfreq} for a single bounce thus holds, with the same $\mathcal R$, in the whole range \eqref{eq:sector}. This range contains the positive real axis and the ray $\arg\omega=-\pi/d$.

What changes with the direction of $\omega$ is the size of the bounce factor,
\beq\label{eq:size}
\big|e^{\ic\omega t_\ast}\big|=\exp\ls-|\omega|\,|t_\ast|\,\sin\lc\arg\omega+\frac\pi d\rc\rs .
\eeq
At the upper end of the range \eqref{eq:sector} the factor is as small as it can be. On the real axis it is $e^{-\beta\omega/2}$. On the ray $\arg\omega=-\pi/d$ it is equal to one. For this direction the straight line from the singularity to the boundary is itself a line of constant modulus (figure~\ref{fig:zeta}c). A wave then travels between the two without growing or decaying, and all terms of \eqref{eq:series} are of the same size. The black brane acts as a cavity \cite{Amado:2008hw}, and the solutions of \eqref{eq:pole} are its resonances. They lie at a fixed distance from this ray, since $|b\,\mathcal R|$ is two and not one, with spacing $2\pi/t_\ast$, and for the stress tensor of $\mathcal N=4$ SYM this gives $\fw_n\simeq n(1-\ic)$, up to a constant offset. The line that joins the two corners is the image of the ray $r=e^{-\ic\pi/d}\tilde r$ of \S~\ref{sec:otherfields}. On this ray $r^d$ is negative, and $f$ becomes $e^{-2\ic\pi/d}(\tilde r^2+\tilde r^{2-d})$, which is the function of a brane of negative mass, without a horizon. For $\arg\omega=-\pi/d$ the wave equation along this ray is real, with the real frequency $|\omega|$, which is another way to see that the waves neither grow nor decay there.

Above the range \eqref{eq:sector}, for $\arg\omega>\frac\pi2-\frac\pi d$, the boundary lies in front of the dashed ray, where $\phi_{\rm in}$ is still a single wave (figure~\ref{fig:zeta}a). The ingoing solution then arrives at the boundary without a second wave, and $G_R$ has no bounce term. The identity \eqref{eq:series} still holds for these frequencies, but its terms have a different meaning. It is now $\phi_{\rm steep}$ that arrives at the boundary with a second wave, so that $G_{\rm steep}$ contains an exponentially small term, and the terms with $\mathcal M$ remove it. By the symmetry $G_R(-\bar\omega)=\overline{G_R(\omega)}$, the same analysis applies on the other side of the imaginary axis, with $t_\ast$ replaced by its complex conjugate. The bounce terms are therefore absent in the wedge
\beq\label{eq:wedge}
\Big|\arg\omega-\frac\pi2\Big|<\frac\pi d ,
\eeq
and they are switched on at its edges, where they are as small as they can be.

The same statement can be derived in the boundary theory, where it takes a more general form. Suppose that the retarded function $G_R(t)$ at zero momentum, continued from $t>0$, is analytic in a sector $|\arg t|<\alpha$ and grows at most exponentially there. For $\Im\omega$ large enough we have $G_R(\omega)=\int_0^\infty\diff t\,e^{\ic\omega t}\,G_R(t)$, up to contact terms from $t=0$. By Cauchy's theorem, the contour can be rotated to any ray $\arg t=\varphi$ with $|\varphi|<\alpha$. The rotated integral converges for $-\varphi<\arg\omega<\pi-\varphi$, where it continues $G_R(\omega)$. For a given direction of $\omega$ we choose $\varphi=\frac\pi2-\arg\omega$, so that $e^{\ic\omega t}=e^{-|\omega||t|}$ on the contour. This is possible when $|\arg\omega-\frac\pi2|<\alpha$. Then $G_R(\omega)$ is the Laplace transform of a function that is analytic along the whole contour. Its expansion at large $|\omega|$ follows term by term from the expansion of $G_R(t)$ at small $t$, which is the thermal OPE~\cite{Iliesiu:2018fao}. Assuming that this series converges up to the nearest singularity of $G_R(t)$, as in~\cite{Afkhami-Jeddi:2025wra}, $G_R(\omega)$ is the Borel sum of the large-$|\omega|$ expansion along the same ray. Exponentially small terms arise only when the contour meets a singularity of $G_R(t)$, so there are none. In the limit $\alpha\to0$ only the positive imaginary axis remains, and $G_R(t)$ needs to be analytic, with at most exponential growth, only on the half line $t>0$, as seen in \cite{Ratcliffe:2026fux}. For the black brane, the singularities closest to the positive real axis are $t_\ast$ and its complex conjugate, at $\arg t=\pm\pi/d$, so that $\alpha=\pi/d$ and we recover \eqref{eq:wedge} (see also \cite{Arnaudo:2026der,Grassi:2026ekz}). These are also the directions beyond which the sum over quasinormal modes, $\sum_ne^{-\ic\omega_nt}$ with $\omega_n\simeq2\pi n/t_\ast$ and its mirror image, stops converging \cite{Arnaudo:2026axe, Arnaudo:2026tcy}. When $\arg\omega$ decreases below $\frac\pi2-\frac\pi d$, the rotated contour is caught by the singularity at $t_\ast$, and the contribution of this singularity is proportional to $e^{\ic\omega t_\ast}$.

The R-current correlator of $\mathcal N=4$ SYM shows both ranges in closed form. Up to a term linear in $\fw$, it is $\fw^2$ times the sum of two digamma functions, $\psi(z_1)+\psi(z_2)$ with $z_1=\frac12(1-\ic)\fw$ and $z_2=-\frac12(1+\ic)\fw$ \cite{Myers:2007we}. The reflection formula $\psi(z)=\psi(-z)-\frac1z-\pi\cot\pi z$, applied to the second term, gives $-\pi\cot\pi z_2=-\ic\pi-2\pi\ic\,\mathcal M/(1-\mathcal M)$ with $\mathcal M=e^{-2\pi\ic z_2}=e^{\ic\omega t_\ast}$, which is \eqref{eq:series} with \eqref{eq:M-current}. For $\frac\pi4<\arg\fw<\frac{3\pi}4$ both $z_1$ and $z_2$ have a positive real part, and the correlator is the Borel sum of its asymptotic series, with no exponentially small terms. For $-\frac{3\pi}4<\arg\fw<\frac\pi4$, a range that contains \eqref{eq:sector}, the real part of $z_2$ is negative. The asymptotic series then applies to $\psi(-z_2)$, and the terms with $\mathcal M$ come in addition.

\subsubsection{The shift of the overtones}\label{sec:shift}

Quasinormal modes are often associated with the decay of $G_R(t)$ at late times, but only the lowest few modes matter there. A mode with $n\gg1$ decays within a time of order $\beta/n$. In the time domain each mode contributes a term proportional to $e^{-\ic\omega_nt}$. Since $\omega_n\simeq2\pi n/t_\ast$ up to a constant, the high overtones form a geometric series in $e^{-2\pi\ic\,t/t_\ast}$, which diverges as $t\to t_\ast$. This is the singularity of $G_R(t)$ at $t=t_\ast$. \SS{adds up to the singularity is very vague; Since $\omega_n \approx 2 \pi n/t_\ast +$ const, $\sum e^{-\ic \omega_n t}$ is a geometric series in $e^{-2 \pi \ic n t/t_\ast}$, which diverges as $t \to t_\ast$.} The high overtones therefore probe the same large frequencies, and the same region near $r=0$, as the oscillation of the spectral density. That the high overtones are determined by the region near $r=0$ is known from the monodromy method \cite{Motl:2003cd,Natario:2004jd}, and their relation to the singularity has been studied in several recent works \cite{Dodelson:2023vrw, Grozdanov:2026ktq,Arnaudo:2026axe, Coviello:2026tol, Grozdanov:2026lnc,Hartnoll:2026vhu,Xiao:2026pir,Coviello:2026hdc,Shi:2026cfq,Chen:2026efa,Oh:2026qcm,Valach:2026xjk}. In \cite{Hartnoll:2026vhu} the overtone number is related to the proper time to the singularity, which tells how far down the spectrum one has to go to reach the string scale. For $\mathcal N=4$ SYM this happens at $n\sim\lambda^{3/8}$. Below this point the string corrections change $\mathcal R$ by a small amount, and the pole condition tells us how the overtones move. In appendix~\ref{app:d3} we use the same condition in the other direction, to read off the classical $\mathcal R$ from the computed overtones.

We can now say how the string correction moves the poles. In \eqref{eq:M-asym}, $\mathcal R(\omega)$ is not the amplitude of a reflected wave of real frequency. It is the coefficient with which the second wave appears in \eqref{eq:in-two} when the ingoing solution is continued past the singularity. It is a connection coefficient of the equation near $r=0$, and it is defined for every $\omega$ in the range \eqref{eq:sector}. With the correction of \S~\ref{sec:n4}, the equation near the singularity is \eqref{eq:near}. It depends on $\omega$ only through $x$ and $\epsilon=\gamma(\omega/3)^4$, and the term $\epsilon/x^4$ is negligible at large $|x|$ in every direction, so that the two sectors of \eqref{eq:stokes} stay as they are. The coefficient of the second wave becomes $\ic\mathcal R\,(1+\cK_4\gamma\,\omega^4)$ by \eqref{eq:dlnR}, now for complex $\omega$. At fixed temperature neither $t_\ast$ nor $b$ changes at this order (\S~\ref{sec:wkb-gamma}), so the relative change of $\mathcal M$ is $\delta\mathcal R/\mathcal R$. Varying the condition \eqref{eq:pole} at fixed $n$ then gives
\beq\label{eq:qnm-shift}
\delta\omega_n=-\frac{\delta\mathcal M}{\del_\omega\mathcal M}\bigg|_{\omega_n}=-\frac{\delta\mathcal R(\omega_n)/\mathcal R(\omega_n)}{\ic t_\ast+\del_\omega\ln\big[b\,\mathcal R(\omega)\big]_{\omega_n}}\simeq\frac{\ic}{t_\ast}\,\frac{\delta\mathcal R(\omega_n)}{\mathcal R(\omega_n)} .
\eeq
Here $\omega_n$ is the complex position of the $n$-th pole, and $\delta\omega_n$ is its displacement at fixed $n$ and fixed temperature. On the real axis the same $\delta\mathcal R/\mathcal R$ changes the amplitude of the oscillation, and at $\omega_n$ it moves the pole. In the last step we dropped the derivative of $\ln(b\mathcal R)$, which is smaller than $t_\ast$ by a factor of order $\omega^{-7/3}$, since $b$ is constant up to terms of order $\omega^{-4}$ and the classical $\mathcal R$ approaches $-2$ with corrections of relative order $\omega^{-4/3}$.

For the stress tensor of $\mathcal N=4$ SYM we insert \eqref{eq:dlnR}, with $\beta=\pi$, $t_\ast=\frac\pi2(1+\ic)$ and $\omega=2\fw$. This gives
\beq\label{eq:qnm-N4}
\delta\fw_n=-\frac{485\pi}{27}\,(1+\ic)\,\gamma\,\big(\fw_n^{(0)}\big)^4\big[1+O(n^{-4/3})\big]\simeq\frac{1940\pi}{27}\,\gamma\,n^4\,(1+\ic).
\eeq
In the last step we used $\fw_n^{(0)}\simeq n(1-\ic)$, so that $(\fw_n^{(0)})^4\simeq-4n^4$. For the internal deformation the coefficient $485$ is replaced by $185$.

\begin{figure}[t]
\centering
\includegraphics[width=0.62\textwidth]{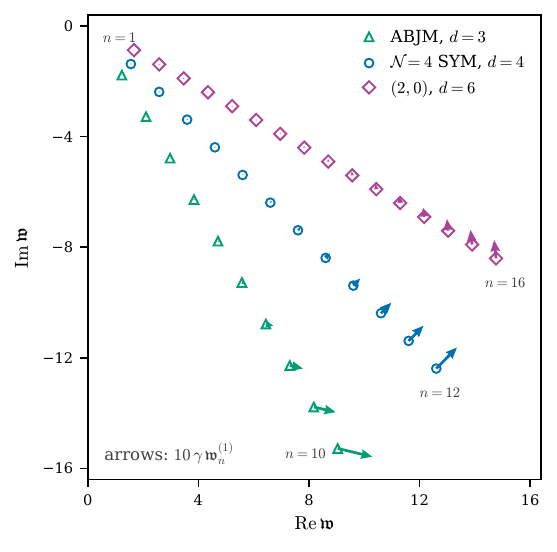}
\caption{Classical quasinormal frequencies of $T_{xy}$ at zero momentum for $\mathcal N=4$ SYM and for the truncated models of ABJM theory and of the $(2,0)$ theory (\S~\ref{sec:m-qnm}). Arrows are the first-order shifts $\gamma\,\fw_n^{(1)}$ at $\lambda=5\times10^4$, $kN=5\times10^6$ and $N=400$, enlarged ten times. At these couplings $|\delta\mathcal R/\mathcal R|<0.5$ for all modes shown. \SS{the extrapolated points are far outside the first-order regime. A first-order formula can't indicate the trend as higher order in $\alpha'$ is larger than the first, e.g., $|\delta\mathcal R/\mathcal R|\sim 23$ for $n=11$ point. In other words, open symbols are formal extrapolation points without physical meaning.}}
\label{fig:bending}
\end{figure}

The ratio $\delta\fw_n/\fw_n^{(0)}\simeq\frac{1940\pi}{27}\,\ic\,\gamma\,n^3$ is positive imaginary. The correction therefore moves each high overtone at a right angle to the ray, toward the real axis, and bends the tower by an amount that grows with $n$. At the same time $|\mathcal R|$ grows along the ray, as anticipated in \S~\ref{sec:wkb-gamma}. Figure~\ref{fig:bending} shows the classical overtones $\fw_n^{(0)}$ and, as arrows, their shifts $\gamma\,\fw_n^{(1)}$ at first order in $\gamma$. The couplings are chosen such that $|\delta\mathcal R/\mathcal R|<0.5$ for all modes shown. In this range a mode moves by $|\delta\mathcal R/\mathcal R|/2\pi$ times the spacing of the tower, that is, by less than a tenth of it, and the arrows are therefore enlarged ten times. We do not continue the first-order formula to stronger coupling, where higher orders in $\alpha'$ are not small. A bending of this kind was found numerically at finite coupling in \cite{Stricker:2013lma}, see also \cite{Waeber:2015oka,Grozdanov:2016vgg}. Here the growth like $n^4$ has a simple origin: higher overtones probe the singularity at higher frequency, where the wave is reflected closer to $r=0$ and the Weyl$^4$ term is stronger.

\begin{table}[t]
\centering
\small
\renewcommand{\arraystretch}{2.1}
\setlength{\tabcolsep}{5pt}
\begin{tabular}{|>{\raggedright\arraybackslash}m{2.55cm}|c|c|c|}
\hline
operator & $\fw_n^{(0)}$ & $\delta\fw_n$ & \shortstack{numerical\\difference}\\
\hline
planar $\mathcal N=4$ SYM, $T_{xy}$ & $\Big(n+\dfrac12+\dfrac{\ic\ln2}{2\pi}\Big)(1-\ic)$ & $\dfrac{485\,\pi\,\zeta(3)}{54}\,\dfrac{n^4}{\lambda^{3/2}}\,(1+\ic)$ & $5\times10^{-5}$\\
\hline
ABJM theory, $T_{xy}$ & $\Big(n+\dfrac14+\dfrac{\ic\ln2}{2\pi}\Big)\Big(\dfrac{\sqrt3}{2}-\dfrac{3\ic}{2}\Big)$ & $\dfrac{407\cdot3^{21/4}\sqrt\pi\,\Gamma(\frac74)}{8192\,\Gamma(\frac94)^3}\,\dfrac{n^{9/2}}{kN}\,e^{-\ic\pi/12}$ & $8\times10^{-6}$\\
\hline
$(2,0)$ theory, $T_{xy}$ & $\Big(n+1+\dfrac{\ic\ln2}{2\pi}\Big)\Big(\dfrac{\sqrt3}{2}-\dfrac{\ic}{2}\Big)$ & $\dfrac{11521\sqrt\pi\,\Gamma(\frac{13}{10})}{9216\,\Gamma(\frac95)^3}\Big(\dfrac35\Big)^{18/5}\dfrac{n^{18/5}}{N^2}\,e^{8\ic\pi/15}$ & $1\times10^{-4}$\\
\hline
\end{tabular}
\caption{The high overtones of $T_{xy}$ at zero momentum, with $n=1$ for the lowest mode. The second column is the classical overtone at large $n$, which follows from $\mathcal R=-2$ (appendix~\ref{app:d3}), and the third is its first-order shift (\S~\ref{sec:qnm} and \S~\ref{sec:m-qnm}). The last column is the relative difference between the coefficient of the shift and its numerical value.}
\label{tab:qnmsummary}
\end{table}

\begin{figure}[t]
\centering
\includegraphics[width=0.7\textwidth]{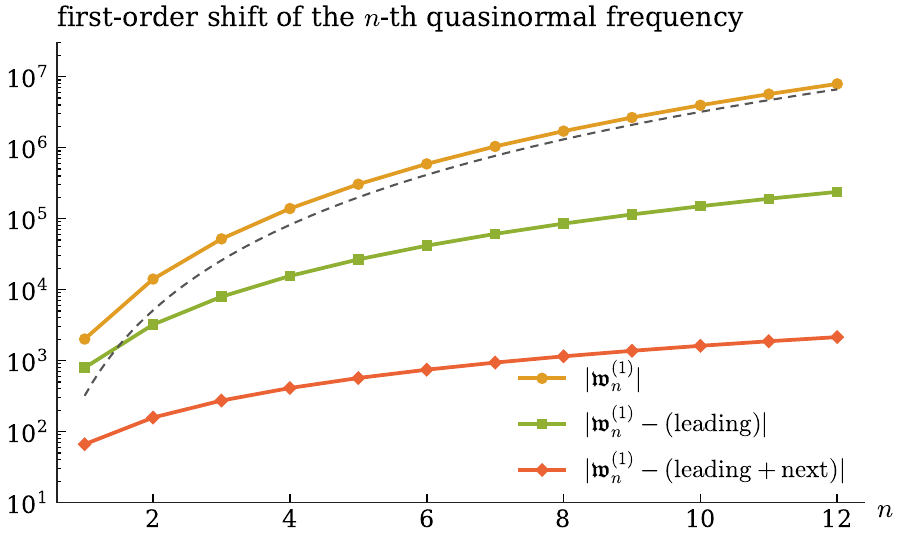}
\caption{Logarithmic plot of the first-order shifts $|\fw_n^{(1)}|$ of the quasinormal frequencies of $T_{xy}$ (orange), of what remains after subtracting the prediction \eqref{eq:qnm-N4} (green), and of what remains after also subtracting the next term, $a\,(\fw_n^{(0)})^{-4/3}$ times the prediction (red). The dashed line is the simpler form $\frac{1940\pi}{27}\sqrt2\,n^4$ of $|\fw_n^{(1)}|$.}
\label{fig:qnm}
\end{figure}

We computed the first-order shifts $\fw_n=\fw_n^{(0)}+\gamma\fw_n^{(1)}$ of the modes in the tensor channel from the full equation that follows from \eqref{eq:lag}, for $n=1,\dots,12$, using the method of appendix~\ref{app:numerics}. Table~\ref{tab:qnm} and figure~\ref{fig:qnm} compare them with \eqref{eq:qnm-N4}. The numerical errors of these shifts are below $10^{-13}$ in relative terms. The lowest modes agree with earlier work, and for example \cite{Waeber:2015oka} gives $\fw_2^{(1)}=(1.029+0.957\ic)\times10^4$. The ratio to the first form in \eqref{eq:qnm-N4} approaches one, and its distance from one decreases like $n^{-4/3}$, from $3.9\%$ at $n=10$ to $3.1\%$ at $n=12$. The simpler form $\frac{1940\pi}{27}\gamma n^4(1+\ic)$ converges only like $1/n$, and at $n=12$ its modulus is still $16\%$ smaller than the numerical value, mostly because of the offset of the classical overtones. Using the asymptotic form $\fw_n^{(0)}\simeq\big(n+\frac12+\frac{\ic\ln2}{2\pi}\big)(1-\ic)$ of appendix~\ref{app:d3} instead, we obtain
\beq\label{eq:qnm-offset}
\delta\fw_n\simeq\frac{1940\pi}{27}\,\gamma\Big(n+\frac12+\frac{\ic\ln2}{2\pi}\Big)^4(1+\ic),
\eeq
which at $n=12$ differs from the numerical value by about $3\%$, without any input from the numerical $\fw_n^{(0)}$.

\begin{table}[t]
\centering
\small
\renewcommand{\arraystretch}{1.2}
\begin{tabular}{|r|l|l|l|}
\hline
$n$ & \multicolumn{1}{c|}{$\fw_n^{(0)}$} & \multicolumn{1}{c|}{$\fw_n^{(1)}$} & \multicolumn{1}{c|}{ratio}\\
\hline
1 & $1.5597-1.3733\,\ic$ & $1548.5+1275.9\,\ic$ & $1.2662-0.4623\,\ic$\\
2 & $2.5848-2.3818\,\ic$ & $10293+9566\,\ic$ & $1.1307-0.2292\,\ic$\\
3 & $3.5940-3.3848\,\ic$ & $37128+36125\,\ic$ & $1.0829-0.1455\,\ic$\\
4 & $4.5986-4.3862\,\ic$ & $98276+97650\,\ic$ & $1.0592-0.1038\,\ic$\\
5 & $5.6013-5.3871\,\ic$ & $(2.1532+2.1627\,\ic)\times10^{5}$ & $1.0453-0.0794\,\ic$\\
6 & $6.6031-6.3876\,\ic$ & $(4.1522+4.1954\,\ic)\times10^{5}$ & $1.0363-0.0635\,\ic$\\
7 & $7.6044-7.3880\,\ic$ & $(7.3034+7.4044\,\ic)\times10^{5}$ & $1.0300-0.0524\,\ic$\\
8 & $8.6053-8.3883\,\ic$ & $(1.1984+1.2174\,\ic)\times10^{6}$ & $1.0254-0.0444\,\ic$\\
9 & $9.6060-9.3885\,\ic$ & $(1.8626+1.8942\,\ic)\times10^{6}$ & $1.0219-0.0382\,\ic$\\
10 & $10.6065-10.3886\,\ic$ & $(2.7715+2.8201\,\ic)\times10^{6}$ & $1.0192-0.0335\,\ic$\\
11 & $11.6069-11.3887\,\ic$ & $(3.9789+4.0498\,\ic)\times10^{6}$ & $1.0170-0.0296\,\ic$\\
12 & $12.6073-12.3888\,\ic$ & $(5.5444+5.6434\,\ic)\times10^{6}$ & $1.0152-0.0265\,\ic$\\
\hline
\end{tabular}
\caption{Quasinormal frequencies of planar $\mathcal N=4$ SYM in the tensor channel, to first order in $\gamma$, written as $\fw_n=\fw_n^{(0)}+\gamma\,\fw_n^{(1)}$ with $\fw=\omega/2\pi T$. The last column is $\fw_n^{(1)}$ divided by the prediction $-\frac{485\pi}{27}(1+\ic)(\fw_n^{(0)})^4$. The values are rounded.}
\label{tab:qnm}
\end{table}

The data are precise enough to measure the next term in \eqref{eq:next}. By \eqref{eq:qnm-shift}, the ratio in table~\ref{tab:qnm} is the ratio of the full $\delta\mathcal R/\mathcal R$ to its leading term, evaluated at $\fw_n^{(0)}$, up to corrections of relative order $\fw^{-7/3}$. We fit it with $1+a\,\fw^{-4/3}$ plus terms of order $\fw^{-7/3}$ and $\fw^{-8/3}$ with free coefficients, using the modes with $n=6,\dots,12$, and repeat the fit with other ranges of $n$ and other choices of the higher terms. All fits give $|a|=1.4079\pm0.0003$ and a phase within $0.001\,\pi$ of $-2\pi/3$, which is the coefficient quoted in \eqref{eq:next}. If the constant term is also left free, the fits give one for it, with a spread of $5 \times 10^{-5}$, so that the leading coefficient is tested at that level (table~\ref{tab:qnmsummary}). With the term $a\,\fw^{-4/3}$ included, the remainder relative to the leading prediction is $4\times10^{-4}$ at $n=10$ (red points in figure~\ref{fig:qnm}).

The formula \eqref{eq:qnm-N4} holds at first order in $\gamma$, which requires $|\delta\mathcal R/\mathcal R|\ll1$ at $\fw_n$. On the quasinormal ray $|\fw_n|\simeq\sqrt2\,n$, so that $|\delta\mathcal R/\mathcal R|\simeq1418\,\gamma n^4$, and in $\mathcal N=4$ SYM this condition reads $n\ll0.26\,\lambda^{3/8}$. The formula therefore describes an intermediate range of overtones, $1\ll n\ll0.26\,\lambda^{3/8}$, and the limit $n\to\infty$ at fixed $\lambda$ lies outside it. At $n=10$ and $\lambda=2\times10^4$, for example, the first-order term is already $0.75$, and at $\lambda=100$ the first-order shift is $60\%$ of $|\fw_2|$ \cite{Waeber:2015oka}. It was shown in \cite{Buchel:2026ajv} that treating the equations truncated at order $\alpha'^3$ beyond first order in $\gamma$ leads to unstable and acausal modes. Our statements are of first order in $\gamma$, where this problem does not arise.

\subsection{Higher orders in \texorpdfstring{$\alpha'$}{alpha'}}\label{sec:higher}

In terms of $\chi\equiv\fw^{4/3}\lambda^{-1/2}$, which up to a constant is $\alpha'$ times the curvature at $r_{\rm refl}$, the leading correction reads $\delta\mathcal R/\mathcal R=-53.28\,\chi^3$. It becomes of order one at $\chi\simeq0.27$, that is, at $\fw_s\simeq0.37\,\lambda^{3/8}$, where the reflection region reaches the string scale. At higher orders each term of the effective action contributes near the singularity a power of $\chi$, and in the limit $\fw\to\infty$ at fixed $\chi$ we can write
\beq\label{eq:Phi}
\ln\frac{\mathcal R_\gamma}{\mathcal R}=\mathcal F(\chi)+O\big(\fw^{-4/3}\big),\qquad \mathcal F(\chi)=-53.28\,\chi^3+e_5\,\zeta(5)\,\chi^5+e_6\,\zeta(3)^2\,\chi^6+\dotsb
\eeq
The powers of $\chi$ follow from the terms of the type IIB action listed in \S~\ref{sec:valid}. The coefficients $e_5,e_6,\dots$ would require the $D^4R^4$ term and the higher terms on the black brane, which are not known completely.

None of these powers is linear in $\fw$, so at any finite order a shift of $t_\ast$ could come only from the WKB region. Only the sum over all orders can produce a term linear in $\fw$, or one that grows like $\fw\ln\fw$ (\S~\ref{sec:discussion}). \SS{Add any finite order or true order by order. Because a re-summation can generate a term like $\fw$ or $\fw \log \fw$ as hinted in footnote 4.} At a given order the WKB phase is $\frac d2\,\fw\int H\,\diff r/f$ as in \S~\ref{sec:wkb-gamma}, where $H$ now contains the corrections up to that order. \SS{Also add one more assumption: $\fw$-dependence as powers of $\fw$ as explained before.} Suppose that the physical solution is again the one obtained by order reduction, and that the part of $H$ that does not depend on $\fw$ is again a polynomial in $u^2$. Suppose also that $\fw$ enters $H$ only through non-negative powers, with coefficients of the same kind, as in \S~\ref{sec:wkb-gamma}. At first order the second property follows from the argument of \S~\ref{sec:wkb-gamma}. At higher orders the dilaton and the size of the $S^5$ act back on the metric, and the property requires that their profiles are polynomials in $u^2$ as well, as they are at order $\gamma$ \cite{Gubser:1998nz,Pawelczyk:1998pb}. Regularity of the horizon at fixed $T$ then requires $H=1$ at $u=1$, and \eqref{eq:tstar-sym} gives the same $t_\ast$. If these conditions hold, each order only adds stronger singularities at $t_\ast$, as in \eqref{eq:time-domain}, and the singularity of the exact correlator is decided by $\mathcal F(\chi)$ at $\chi\gtrsim1$.

\section{Generalizations}\label{sec:gen}

In this section we apply the calculation of \S~\ref{sec:n4} to the stress tensor of two more theories. The first is ABJM theory, the $U(N)_k\times U(N)_{-k}$ Chern-Simons-matter theory \cite{Aharony:2008ug}, which at large $N$ and for $k\ll N^{1/5}$ is dual to M-theory on AdS$_4\times S^7/\mathbb Z_k$. The second is the six-dimensional $(2,0)$ theory of type $A_{N-1}$ \cite{Witten:1995zh,Strominger:1995ac}, which at large $N$ is dual to M-theory on AdS$_7\times S^4$ \cite{Maldacena:1997re}. Unlike $\mathcal N=4$ SYM, the $(2,0)$ theory has no 't~Hooft coupling, and $N$ alone controls the corrections to supergravity. We take both theories on flat space at finite temperature, where at large $N$ the thermal state is described by the planar black brane at every temperature \cite{Witten:1998zw,Klebanov:1996un}. The leading coefficient at large frequency follows from the $R^4$ term of M-theory, and we test it in a model that keeps only the Weyl$^4$ term. In \S~\ref{sec:kasner} we extend the reflection coefficient to Kasner singularities and to the black brane in other dimensions.

\subsection{Other dimensions: ABJM and 6D \texorpdfstring{$(2,0)$}{(2,0)}}\label{sec:m}

In M-theory the first correction to eleven-dimensional supergravity is the $R^4$ term, at order $\ell_P^6$, and there are no terms with four or six derivatives. In the reflection region the $R^4$ term is of order $(\ell_P/\ell_{\rm curv})^6$.

There is one difference with AdS$_5\times S^5$. The products AdS$_4\times S^7$ and AdS$_7\times S^4$ are not conformally flat, because the two radii differ by a factor of two. The eleven-dimensional Weyl tensor therefore has a part of order $1/L^2$ that is built from the metric, and the $R^4$ term comes together with terms that involve the four-form flux, which is of order $1/L$. Not all of these terms are known, and at $r\sim r_h$ they are as important as the Weyl$^4$ term of the $(d+1)$-dimensional black brane. We now show that they nevertheless change neither the leading coefficient of $\delta\mathcal R/\mathcal R$ nor, as we show at the end of this subsection, the complex time $t_\ast$.

The argument for the leading coefficient uses a scaling property of the region near the singularity. For $r\ll r_h$ the black brane \eqref{eq:metric} becomes
\beq\label{eq:kasner-brane}
\diff s^2\simeq-\diff\tau^2+\tau^{-2+4/d}\,\diff t^2+\tau^{4/d}\,\diff\mathbf x^2,\qquad \tau=\frac2d\,r^{d/2},
\eeq
up to constant rescalings of $t$ and $\mathbf x$. The above metric's only scale is the proper time $\tau$ to the singularity, and its curvature is of order $\tau^{-2}\propto r^{-d}$. The cosmological constant, the square of the flux and the curvature of the sphere are of order $L^{-2}$, and they are negligible in comparison. When $\tau$ is multiplied by a constant $c$, and $t$ and $\mathbf x$ are rescaled by suitable powers of $c$, the metric \eqref{eq:kasner-brane} is multiplied by $c^2$. Under this scaling $x$ is invariant, and a term of the action with $2n$ derivatives is multiplied by $c^{-2(n-1)}$ relative to the Einstein term. In the equation near the singularity such a term can therefore only appear as $\tau^{-2(n-1)}$ times an operator that depends on $x$ alone. For the $R^4$ term this is the factor $\gamma\,\tau^{-6}\propto\gamma\,r^{-3d}$ of \eqref{eq:near}, which leads to the power $\omega^{\mu}$ with $\mu=3d/(d-1)$ in \eqref{eq:rule}.

In a term of the eleven-dimensional action in which $2j$ of the eight derivatives are replaced by factors of $1/L$, through the flux, the Ricci tensor or the curvature of the sphere, the scaling gives $\tau^{-6+2j}$ instead. In the reflection region such a term is smaller by $r^{jd}$, and it changes $\mathcal R$ by a power $\omega^{(3-j)d/(d-1)}$. The leading power thus comes only from the part of the action in which all eight derivatives act on the metric of the brane, evaluated on \eqref{eq:kasner-brane} times flat directions. This background is Ricci flat and has no flux,\footnote{A term of the action that vanishes on such backgrounds contains the Ricci tensor or the flux, and it could still contribute to the equation of the fluctuation. In a term with the Ricci tensor, a field redefinition replaces this tensor by its value on the leading equations of motion, as in \S~\ref{sec:valid}. This value is of order $1/L^2$, so the term is then suppressed by $r^d$ as above. A term with the flux is suppressed in the same way, since the flux is of order $1/L$ and its fluctuations do not mix with $h^x{}_y$. \SS{Why can't the terms of M-theory action that vanish on Ricci flat backgrounds contribute?}} and on such backgrounds the eight-derivative action is known completely \cite{Green:1997as,Tseytlin:2000sf}. As in ten dimensions (\S~\ref{sec:valid}), it is $t_8t_8R^4$ plus a term with two $\epsilon$ tensors. The second term vanishes here, and by \eqref{eq:t8} the first is $768\,\W$ of the $(d+1)$-dimensional metric. The coefficients $c_0$ and $c_1$ near the singularity, and with them the leading coefficient of $\delta\mathcal R/\mathcal R$, are therefore those of M-theory.

We work with the action
\beq\label{eq:action-d}
I=\frac{1}{16\pi G_N}\int \diff^{d+1}x\,\sqrt{-g}\,\Big[R+d(d-1)+\gamma\,\W\Big],
\eeq
which we call the truncated model. Away from the singularity it differs from M-theory by the terms just described, which change the equation at $r\sim r_h$ and with it the subleading terms in $\delta\mathcal R/\mathcal R$. The backgrounds below, the full wave equations and the quasinormal modes at finite overtone number are results for the truncated model.

The coefficient $\gamma$ is fixed by reducing the $R^4$ term on a circle and comparing with the one-loop $R^4$ term of type IIA string theory \cite{Green:1997as,Tseytlin:2000sf}. In the normalization of \eqref{eq:action-d} the reduction gives $\gamma=\frac{\pi^2}{24}(\ell_P/L)^6$, with $16\pi G_{11}=(2\pi)^8\ell_P^9$. Using $L_{\rm AdS_4}=\frac12(32\pi^2kN)^{1/6}\ell_P$ \cite{Aharony:2008ug} and $L_{\rm AdS_7}=2(\pi N)^{1/3}\ell_P$ \cite{Maldacena:1997re}, we find
\beq\label{eq:gamma-m}
\gamma_{\rm ABJM}=\frac{1}{12\,kN},\qquad \gamma_{(2,0)}=\frac{1}{1536\,N^2}.
\eeq
We can check the first value in the type IIA description of ABJM theory. There the term at tree level gives $\gamma=\frac{\zeta(3)}{16\sqrt2\,\pi^3}\lambda^{-3/2}$ with $\lambda=N/k$. The term at one loop multiplies this by $\pi^2g_s^2/3\zeta(3)$, and with $g_s^2=2^{5/2}\pi\lambda^{1/2}/k^2$ the product is equal to $1/(12kN)$. The description in terms of M-theory requires $k\ll N^{1/5}$.

We solved the field equations of \eqref{eq:action-d} to first order in $\gamma$ for the planar black brane. For a metric of the form $-f_t\diff t^2+\diff r^2/f_r+r^2\diff\mathbf x^2$, the Weyl tensor has a single independent component, so that $\W$ is a fixed multiple of its fourth power. This reduces the problem to two ordinary differential equations for $f_t$ and $f_r$. In $d=4$ this procedure reproduces \eqref{eq:bg}. In $d=3$, with $f=r^2-1/r$, we find
\beq\label{eq:bg3}
\begin{aligned}
f_t&=f\ls1-\frac{17}{4}\gamma\big(r^{-3}+r^{-6}\big)+\frac{11}{4}\gamma\,r^{-9}\rs,\\
f_r&=f\ls1-\frac{17}{4}\gamma\big(r^{-3}+r^{-6}\big)+\frac{67}{4}\gamma\,r^{-9}\rs,
\end{aligned}
\qquad T=\frac{3}{4\pi}\lc1+\frac54\gamma\rc,
\eeq
and in $d=6$, with $f=r^2-r^{-4}$,
\beq\label{eq:bg6}
\begin{aligned}
f_t&=f\ls1-\frac{9782}{5}\gamma\big(r^{-6}+r^{-12}\big)+\frac{5402}{5}\gamma\,r^{-18}\rs,\\
f_r&=f\ls1-\frac{9782}{5}\gamma\big(r^{-6}+r^{-12}\big)+7154\,\gamma\,r^{-18}\rs,
\end{aligned}
\qquad T=\frac{3}{2\pi}\lc1+\frac{1022}{5}\gamma\rc.
\eeq
In every $d$ the corrections are powers $r^{-d}$, $r^{-2d}$ and $r^{-3d}$, and the last one dominates near the singularity.

For the graviton $h^x{}_y=e^{-\ic\omega t}\phi$, we computed the second variation of $\W$ by deforming the transverse metric as $r^2(e^{\phi}\diff x^2+e^{-\phi}\diff y^2)$, which leaves $\sqrt{-g}$ unchanged. With this choice the Einstein-Hilbert part of the action is the action of a massless scalar on the corrected background. The resulting quadratic actions are given in appendix~\ref{app:general}. After the same reduction to a second-order equation as in $d=4$, we find for ABJM theory, with $u=1/r$,
\beq\label{eq:SL3}
\del_u\ls\frac{1-u^3}{u^2}\,\big(1+\gamma q_1\big)\,\del_u\phi\rs+\frac{9\fw^2}{4u^2(1-u^3)}\,\big(1+\gamma q_0\big)\,\phi=0,
\eeq
\beq\label{eq:q3}
q_0=\frac52+\frac{17}{4}u^3-\frac{403}{4}u^6+\frac{501}{4}u^9,\qquad q_1=-\frac{17}{4}u^3+\frac{67}{4}u^6+\frac{75}{4}u^9 ,
\eeq
and for the $(2,0)$ theory, with $u=1/r^2$,
\beq\label{eq:SL6}
\del_u\ls\frac{1-u^3}{u^2}\,\big(1+\gamma q_1\big)\,\del_u\phi\rs+\frac{9\fw^2}{4u^3(1-u^3)}\,\big(1+\gamma q_0\big)\,\phi=0,
\eeq
\beq\label{eq:q6}
q_0=\frac{2044}{5}+\frac{9782}{5}u^3-\frac{34234}{5}u^6+7086\,u^9,\qquad q_1=-\frac{9782}{5}u^3+\frac{16114}{5}u^6+1338\,u^9 .
\eeq
The same procedure in $d=4$ gives \eqref{eq:q}, and the checks of \S~\ref{sec:corrected} also hold here. The constant term in $q_0$ is twice the relative shift of $T$, and $q_0=q_1$ at the horizon $u=1$, where both are equal to $125/4$ in $d=3$ and to $13022/5$ in $d=6$. The corrections are polynomials in $u^3$, which for $d=3$ is $r^{-3}$ and for $d=6$ is $r^{-6}$, and the analogue of \eqref{eq:mellin} holds for each of these powers. By the argument of \S~\ref{sec:wkb-gamma}, $t_\ast$ therefore does not change at fixed temperature in either truncated model.

The same is true in M-theory. The argument of \S~\ref{sec:wkb-gamma} used only two properties of the corrected equation, namely that $H=1+\frac\gamma2(q_0-q_1)$ is a polynomial in $r^{-d}$ and that the horizon is regular. Both remain true when the terms left out of the truncated model are included. These terms are local and covariant in eleven dimensions. The flux is a multiple of the volume form of the brane or of the sphere, and its fluctuations cannot mix with $h^x{}_y$ at zero momentum, since they transform differently under the spatial rotations. The size of the sphere acts back on the metric only at second order, as in \S~\ref{sec:valid}. At first order the additional terms therefore act like terms of the $(d+1)$-dimensional action that are built from the metric alone, and the argument of \S~\ref{sec:wkb-gamma} applies to them. They add polynomials in $r^{-d}$ to $q_0-q_1$, of lower degree than the Weyl$^4$ term because they contain fewer Weyl tensors of the brane, and \eqref{eq:tstar-sym} gives $t_\ast=\frac\beta2\big(\cot\frac\pi d+\ic\big)$ in terms of the corrected temperature. These terms do change the relation between the temperature and the horizon radius. They also change the subleading terms of $\delta\mathcal R/\mathcal R$, and with them the low overtones.

\subsection{Reflection coefficients and quasinormal modes}\label{sec:m-qnm}

Near the singularity we have $q_0\simeq c_0u^9$ and $q_1\simeq c_1u^9$, which in both cases is $r^{-3d}$, with $(c_0,c_1)=\big(\frac{501}{4},\frac{75}{4}\big)$ for $d=3$ and $(c_0,c_1)=(7086,1338)$ for $d=6$. The near-singularity equation is \eqref{eq:near}, with $x^{-4}$ replaced by $x^{-\mu}$ where $\mu=3d/(d-1)$, and \eqref{eq:rule} applies. Using $\omega=\frac d2\fw$ in units $r_h=1$, we find
\begin{align}
\text{ABJM:}\qquad&\frac{\delta\mathcal R}{\mathcal R}=-65.40\,\gamma\,(\ic\fw)^{9/2}=-\frac{5.450}{kN}\,e^{\ic\pi/4}\,\fw^{9/2},\label{eq:dlnR3}\\
(2,0):\qquad&\frac{\delta\mathcal R}{\mathcal R}=-3776.4\,\gamma\,(\ic\fw)^{18/5}=-\frac{2.459}{N^2}\,e^{-\ic\pi/5}\,\fw^{18/5}.\label{eq:dlnR6}
\end{align}
The closed forms of the two coefficients are given in table~\ref{tab:summary}. They are the leading coefficients of M-theory, for $1\ll\fw\ll\fw_s$, with $\fw_s\sim(kN)^{2/9}$ for ABJM theory and $\fw_s\sim N^{5/9}$ for the $(2,0)$ theory (table~\ref{tab:scales}). On the real axis both corrections lower $|\mathcal R|$, as in $d=4$, and they also shift the phase of the oscillation. In $d=3$ the spectral density also contains power-law terms from the thermal OPE, which are much larger than the oscillating term, and the quasinormal modes provide a better test.

\begin{table}[t]
\centering
\small
\renewcommand{\arraystretch}{1.2}
\begin{tabular}{|r|l|l|l|}
\hline
$n$ & \multicolumn{1}{c|}{$\fw_n^{(0)}$} & \multicolumn{1}{c|}{$\fw_n^{(1)}$} & \multicolumn{1}{c|}{ratio}\\
\hline
1 & $1.2329-1.7759\,\ic$ & $874.21-223.40\,\ic$ & $1.4565-0.5534\,\ic$\\
2 & $2.1075-3.2776\,\ic$ & $9732.2-2279.3\,\ic$ & $1.1977-0.2223\,\ic$\\
3 & $2.9762-4.7784\,\ic$ & $47048-10709\,\ic$ & $1.1160-0.1261\,\ic$\\
4 & $3.8435-6.2787\,\ic$ & $(1.5154-0.3445\,\ic)\times10^{5}$ & $1.0784-0.0836\,\ic$\\
6 & $5.5767-9.2790\,\ic$ & $(8.2997-1.9195\,\ic)\times10^{5}$ & $1.0444-0.0465\,\ic$\\
8 & $7.3092-12.2792\,\ic$ & $(2.8489-0.6715\,\ic)\times10^{6}$ & $1.0295-0.0305\,\ic$\\
10 & $9.0415-15.2793\,\ic$ & $(7.4987-1.7953\,\ic)\times10^{6}$ & $1.0214-0.0220\,\ic$\\
12 & $10.7738-18.2793\,\ic$ & $(1.6629-0.4032\,\ic)\times10^{7}$ & $1.0164-0.0168\,\ic$\\
14 & $12.5059-21.2793\,\ic$ & $(3.2714-0.8012\,\ic)\times10^{7}$ & $1.0131-0.0133\,\ic$\\
\hline
\end{tabular}
\caption{Quasinormal frequencies of \eqref{eq:SL3}, the truncated model of ABJM theory, in the tensor channel and to first order in $\gamma$, written as $\fw_n=\fw_n^{(0)}+\gamma\fw_n^{(1)}$. The last column is $\fw_n^{(1)}$ divided by the prediction from \eqref{eq:dlnR3}, evaluated at $\fw_n^{(0)}$. The values are rounded.}
\label{tab:qnm3}
\end{table}

\begin{figure}[t]
\centering
\includegraphics[width=0.7\textwidth]{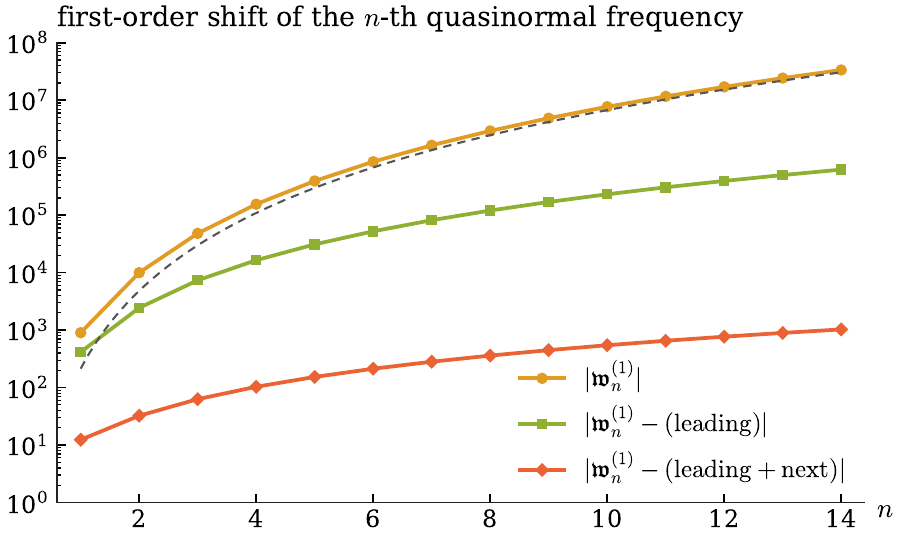}
\caption{The same as figure~\ref{fig:qnm} for the truncated model of ABJM theory: the first-order shifts (orange), what remains after subtracting the prediction from \eqref{eq:dlnR3} (green), and after also subtracting the next term, $\tilde a\,(\fw_n^{(0)})^{-3/2}$ times the prediction (red). The dashed line is the simpler form $213.6\,n^{9/2}$ of $|\fw_n^{(1)}|$, from \eqref{eq:qnm3}.}
\label{fig:qnm3}
\end{figure}

\begin{table}[t]
\centering
\small
\renewcommand{\arraystretch}{1.2}
\begin{tabular}{|r|l|l|l|}
\hline
$n$ & \multicolumn{1}{c|}{$\fw_n^{(0)}$} & \multicolumn{1}{c|}{$\fw_n^{(1)}$} & \multicolumn{1}{c|}{ratio}\\
\hline
1 & $1.6692-0.8708\,\ic$ & $263.1+6779.4\,\ic$ & $1.1065-0.3390\,\ic$\\
2 & $2.5834-1.3861\,\ic$ & $-1076+31254\,\ic$ & $1.0650-0.1965\,\ic$\\
3 & $3.4703-1.8922\,\ic$ & $-5643+89084\,\ic$ & $1.0455-0.1360\,\ic$\\
4 & $4.3480-2.3954\,\ic$ & $(-0.1554+1.9930\,\ic)\times10^{5}$ & $1.0345-0.1029\,\ic$\\
6 & $6.0925-3.3986\,\ic$ & $(-0.6130+6.6816\,\ic)\times10^{5}$ & $1.0228-0.0680\,\ic$\\
8 & $7.8310-4.4002\,\ic$ & $(-0.1612+1.6474\,\ic)\times10^{6}$ & $1.0167-0.0500\,\ic$\\
10 & $9.5670-5.4012\,\ic$ & $(-0.3423+3.3864\,\ic)\times10^{6}$ & $1.0131-0.0392\,\ic$\\
12 & $11.3017-6.4018\,\ic$ & $(-0.6352+6.1701\,\ic)\times10^{6}$ & $1.0107-0.0321\,\ic$\\
14 & $13.0356-7.4022\,\ic$ & $(-0.1074+1.0317\,\ic)\times10^{7}$ & $1.0090-0.0270\,\ic$\\
16 & $14.7690-8.4026\,\ic$ & $(-0.1697+1.6175\,\ic)\times10^{7}$ & $1.0077-0.0232\,\ic$\\
18 & $16.5022-9.4028\,\ic$ & $(-0.2543+2.4123\,\ic)\times10^{7}$ & $1.0067-0.0203\,\ic$\\
20 & $18.2351-10.4030\,\ic$ & $(-0.3657+3.4566\,\ic)\times10^{7}$ & $1.0060-0.0180\,\ic$\\
\hline
\end{tabular}
\caption{Quasinormal frequencies of \eqref{eq:SL6}, the truncated model of the $(2,0)$ theory, in the tensor channel and to first order in $\gamma$, written as $\fw_n=\fw_n^{(0)}+\gamma\fw_n^{(1)}$. The last column is $\fw_n^{(1)}$ divided by the prediction from \eqref{eq:dlnR6}, evaluated at $\fw_n^{(0)}$. The values are rounded.}
\label{tab:qnm6}
\end{table}

The bounce phase is now $\omega t_\ast=\pi\fw\,(\cot\frac\pi d+\ic)$, so \eqref{eq:qnm-shift} becomes $\delta\fw_n=\ic\,(\delta\mathcal R/\mathcal R)/\pi(\cot\frac\pi d+\ic)$, with $\delta\mathcal R/\mathcal R$ evaluated at $\fw_n$. The high overtones sit close to $\fw_n^{(0)}\simeq2n\sin\frac\pi d\,e^{-\ic\pi/d}$, and we find
\begin{align}
\text{ABJM:}\qquad&\delta\fw_n\simeq\frac{17.80}{kN}\,n^{9/2}\,e^{-\ic\pi/12},\label{eq:qnm3}\\
(2,0):\qquad&\delta\fw_n\simeq\frac{0.391}{N^2}\,n^{18/5}\,e^{8\ic\pi/15},\label{eq:qnm6}
\end{align}
up to corrections of relative order $1/n$ that come from the offset in $\fw_n^{(0)}$. As in $d=4$, the ratio $\delta\fw_n/\fw_n^{(0)}$ has a positive imaginary part, with phase $e^{\ic\pi(2d-5)/2(d-1)}$. In both theories the ray of high overtones thus rotates counter-clockwise, and $|\mathcal R|$ grows along it (figure~\ref{fig:bending}). In $d=3$ the modes move mostly parallel to the real axis, and their imaginary part even becomes slightly more negative. As in \S~\ref{sec:qnm}, the first-order term must be small at $\fw_n$.

At $\gamma=0$ the high overtones of the two models are those of the AdS$_4$ and AdS$_7$ black branes, and in appendix~\ref{app:d3} we use them to confirm $\mathcal R=-2$ in $d=3$ and $d=6$. We tested \eqref{eq:dlnR3} by computing the first-order shifts of the quasinormal modes of the truncated model \eqref{eq:SL3} for $n=1,\dots,14$, with the method described in appendix~\ref{app:numerics}. Table~\ref{tab:qnm3} and figure~\ref{fig:qnm3} compare them with the prediction $\ic\,(\delta\mathcal R/\mathcal R)/\pi(\cot\frac\pi3+\ic)$, evaluated at $\fw_n^{(0)}$. The ratio approaches one, and its distance from one decreases like $|\fw_n|^{-3/2}$, as expected from the first correction in $d=3$. We fit the ratio with $1+\tilde a\,\fw^{-3/2}$ plus terms of order $\fw^{-5/2}$ and $\fw^{-3}$ with free coefficients, for different ranges of $n$. All fits give $|\tilde a|=2.2918\pm0.0001$ and $\arg\tilde a=-(0.7499\pm0.0002)\,\pi$, where the uncertainties are the spread of the fits, and if the constant term is also left free, they give one for it to within $8\times10^{-6}$ (table~\ref{tab:qnmsummary}). The red points in figure~\ref{fig:qnm3} use $\tilde a$ from the fits to the modes with $n=6,\dots,14$, and the numerical errors of the shifts are below $10^{-28}$. The next term in $d=3$ is therefore $-149.9\,\gamma\,(\ic\fw)^3$, which again is a negative number times a power of $\ic\fw$, as in \eqref{eq:next}. This tests the formula \eqref{eq:rule} in general $d$, including the phase $e^{\ic\pi\mu/2}$ for a value of $\mu$ that is not an integer. The subleading coefficient, unlike the leading one, is a property of the truncated model.

We did the same test for the truncated model \eqref{eq:SL6} of the $(2,0)$ theory, for $n=1,\dots,20$, and table~\ref{tab:qnm6} shows the result. The ratio to the prediction from \eqref{eq:dlnR6} is $1.0131-0.0392\,\ic$ at $n=10$ and $1.0060-0.0180\,\ic$ at $n=20$, and its distance from one decreases like $|\fw_n|^{-6/5}$. Fits with $1+\tilde a_6\,\fw^{-6/5}$ and higher terms give $|\tilde a_6|=0.7287\pm0.0002$ and $\arg\tilde a_6=-(0.6000\pm0.0002)\,\pi$, so that the next term in $d=6$ is $-2752\,\gamma\,(\ic\fw)^{12/5}$. With the constant term left free, the fits give one for it to within $1\times10^{-5}$ (table~\ref{tab:qnmsummary}).

\subsection{Remarks on other singularities and dimensions}\label{sec:kasner}

The analysis of \S~\ref{sec:realfreq} uses only the form of the metric near $r=0$, and it extends to more general singularities. Near a spacelike singularity, many black hole interiors take the Kasner form \cite{Kasner:1921zz,Belinsky:1970ew}
\beq\label{eq:kasner}
\diff s^2=-\diff\tau^2+a_t(\tau)^2\diff t^2+\sum_{i=1}^{d-1}a_i(\tau)^2(\diff x^i)^2,\qquad a_t\propto\tau^{p_t},\quad a_i\propto\tau^{p_i},
\eeq
as the proper time $\tau$ goes to zero. In holography such interiors arise, for example, when the black brane is deformed by a scalar operator \cite{Frenkel:2020ysx}, and their imprint on thermal correlators and quasinormal modes was studied in \cite{Hartnoll:2026vhu,Xiao:2026pir,Liu:2026nid,Ceplak:2026ard,Oh:2026dky}. Here $t$ and $x^i$ are spatial coordinates, since we are inside the horizon. With scalar fields that behave as $\varphi_I\simeq\bar p_I\ln\tau$, normalized so that the action is $\sqrt{-g}\,[R-\sum_I(\del\varphi_I)^2]$, the Einstein equations require \cite{Belinskii:1973sud}
\beq\label{eq:kasner-cond}
p_t+\sum_ip_i=1,\qquad p_t^2+\sum_ip_i^2+|\bar p|^2=1 .
\eeq
The AdS$_{d+1}$ black brane \eqref{eq:metric} has $\tau\propto r^{d/2}$, $p_t=-\frac{d-2}{d}$, $p_i=\frac2d$ and $\bar p=0$.

Consider a scalar $\Psi$ with Lagrangian $-\frac12\sqrt{-g}\,\big[(\del\Psi)^2+m^2\Psi^2+\xi R\,\Psi^2\big]$, and write it as $\Psi=\tau^{-1/2}\psi(\tau)\,e^{-\ic\omega t+\ic\mathbf k\cdot\mathbf x}$. The wave equation becomes
\beq
\psi''+\ls\frac{\omega^2}{a_t^2}+\sum_i\frac{k_i^2}{a_i^2}+m^2+\frac{1-4\xi|\bar p|^2}{4\tau^2}\rs\psi=0 .
\eeq
As $\tau\to0$ at fixed $\mathbf k$ and $m$, the terms with the momentum and the mass drop out, provided that all $p_i<1$. In the variable $\eta=\int_0^\tau\omega\,d\tau'/a_t\propto\tau^{1-p_t}$ the equation becomes Bessel's equation for $\psi=\sqrt{\tau}\,Z_{\nu_s}(\eta)$, of order $\nu_s=\sqrt{\xi}\,|\bar p|/(1-p_t)$. For a minimally coupled field, or without scalars, $\nu_s=0$ as in \S~\ref{sec:realfreq}. Assuming, as for the black brane, that the solution decaying along a ray with $-2\pi<\arg\eta<-\pi$ is continued counter-clockwise to positive $\eta$, we find $\mathcal R_{\rm Kasner}=-2\cos\pi\nu_s$ in place of $\mathcal R=-2$, in the same basis as in § 2.2. For $\xi<0$, $\nu_s$ is imaginary and $|\mathcal R_{\rm Kasner}|=2\cosh\pi|\nu_s|>2$. In a general interior, whether this assumption holds, and how this factor relates to the coefficient seen from the boundary, depend on the global Stokes geometry of the equation.

The WKB approximation fails at $\eta\sim1$, which is at $\tau_{\rm refl}\sim(\beta\omega)^{-1/(1-p_t)}$, and the curvature there is of order $\tau_{\rm refl}^{-2}$. Classical gravity thus fails at $\beta\omega_{\rm s}\sim(L/\ell_s)^{1-p_t}$. The exponent is bounded, since the Cauchy-Schwarz inequality applied to the $p_i$ in \eqref{eq:kasner-cond} gives $-\frac{d-2}{d}\le p_t<1$, that is, $0<1-p_t\le\frac{2(d-1)}{d}$, with equality only for the isotropic case $p_i=2/d$, $\bar p=0$, which is the black brane. Among Kasner singularities, the black brane is therefore the one that reaches the string scale last, at $\beta\omega_{\rm s}\sim(L/\ell_s)^{2(d-1)/d}$. The condition \eqref{eq:light} for light operators becomes $\Delta\ll(\beta\omega)^{1/(1-p_t)}$.

For a charged black brane the singularity is timelike. Near it $f\simeq Q^2/r^{2(d-2)}$, and the same steps give Bessel's equation of order $\nu_s=\frac{d-2}{2(2d-3)}$, which is $\frac15$ in $d=4$, with reflection at $r_{\rm refl}\sim(Q^2/\omega)^{1/(2d-3)}$ \cite{Chakravarty:2026fdm}.

The calculation of \S~\ref{sec:corrected} and \S~\ref{sec:m} can also be done for the black brane in general $d$, and appendix~\ref{app:general} gives the result. In units $r_h=1$ it reads $\delta\mathcal R/\mathcal R=\cK_d\,\gamma\,\omega^{\mu}$ with $\mu=3d/(d-1)$, where $\cK_d$ is a negative number times $\ic^{\mu}$ for $3\le d\le6$ (table~\ref{tab:Kd}). On the quasinormal ray $\arg\omega=-\pi/d$ this gives $\Re(\delta\mathcal R/\mathcal R)>0$, so that the reflection grows along the ray and the tower of high overtones rotates counter-clockwise in each of these dimensions.

\section{Discussion}\label{sec:discussion}

We have studied how the reflection coefficient of the bounce changes at large but finite coupling. At zero momentum, the Weyl$^4$ term of type IIB string theory gives the correction \eqref{eq:main} for the stress tensor of planar $\mathcal N=4$ SYM. This correction is fixed outside the region where the curvature reaches the string scale, so it does not depend on what replaces the singularity. It lowers the oscillation of the spectral density on the real axis, and it bends the high quasinormal overtones toward the real axis by an amount proportional to $n^4$. The same method gives the leading coefficients for ABJM theory and the $(2,0)$ theory.

The main open problem is the fate of the singularity at $t_\ast$. It is decided at $\beta\omega\sim\lambda^{3/8}$, where all orders in $\alpha'$ contribute. In the notation of \S~\ref{sec:higher}, one needs the function $\mathcal F(\chi)$ at $\chi\gtrsim1$, which requires the worldsheet theory near the singularity. The two-dimensional black hole of \cite{Buric:2026sit}, where the singularity is present at every finite order and disappears only at finite string length, suggests one possibility, namely a phase that grows like $\omega\ln\omega$.\footnote{We found a solution of this problem in the formal limit of large $d$, which we do not report here. There the region near the horizon becomes the two-dimensional black hole \cite{Witten:1991yr,Soda:1993xc,Emparan:2013xia}, and the result reproduces the reflection amplitude of the $SL(2,\mathbb R)/U(1)$ coset \cite{Buric:2026sit}.} Such a phase would remove the singularity at $t_\ast$, since the bounce time would then depend on the frequency. \SS{Explain why such a phase would remove a singularity: a phase $e^{i a\fw \ln \fw}$ makes the effective bounce-time $\omega$ dependent ($t_\ast +a \ln \fw + ...$. If $a$ has imaginary part then it is instead damping. )} A sharper version of the question uses an operator smeared with a Gaussian over a distance of order $\beta$. Such an operator selects a fixed range of momenta, whose effect on the bounce disappears at large frequency, so that the classical correlator is singular at $t_\ast$. One would like to know whether this singularity survives at finite $\lambda$ in the planar limit (appendix~\ref{app:smearing}).

There are also more concrete problems. The coefficient $499.2\,e^{\ic\pi/3}$ in \eqref{eq:next} should follow from matching at second order near the singularity. At higher orders in $\alpha'$ it remains to establish the conditions of \S~\ref{sec:higher}, under which no finite order moves $t_\ast$. The R-current, the chiral primaries and the dilaton need parts of the $\alpha'^3$ action beyond $\W$ (\S~\ref{sec:fields}), and would show whether the suppression on the real axis is generic. At nonzero momentum, the first-order equation for the tensor channel is known \cite{Stricker:2013lma,Waeber:2015oka,Grozdanov:2016vgg}, so the correction can be followed away from zero momentum. There one also expects the string that moves along the bouncing geodesic to be excited by tidal forces, as for the bulk-cone singularities \cite{Dodelson:2020lal}, an effect that we have not considered here. For a charged black brane the singularity is timelike, and the bounce sits at a different point in complex time \cite{Chakravarty:2026fdm,AliAhmad:2026wem}. Generic perturbations destroy the inner horizon and produce a spacelike singularity, and it would be interesting to understand how the reflection coefficient and its string corrections interpolate between the two cases.

\section*{Acknowledgements}
We thank Matthew Dodelson, Diksha Jain and especially Yoav Zigdon for related discussions. We used Claude and Google Antigravity for coding assistance and for improving our calculations. JC is presently supported by J.~Cotler's Alfred P.~Sloan Research Fellowship, and was earlier supported by the Natural Sciences and Engineering Research Council of Canada (NSERC) and the Canada Research Chair program, reference number CRC-2022-00421.

\appendix

\section{Integrals near the singularity}\label{app:keyhole}

In this appendix we derive \eqref{eq:dR-action} and \eqref{eq:rule}. We use the variable $x=\omega r^{d-1}/(d-1)$ and write $\mu=3d/(d-1)$.

\subsection*{Wave equation and the contour}

Near the singularity we have $q_0\simeq c_0r^{-3d}$ and $q_1\simeq c_1r^{-3d}$, and in terms of $x$ we can write $r^{-3d}=\Omega\,x^{-\mu}$ with $\Omega=\big(\omega/(d-1)\big)^\mu$. The corrected equation \eqref{eq:SL}, or its analogue in other dimensions, then becomes $M_0\phi+\gamma M_1\phi=0$, where
\beq
M_0\phi=\del_x\big(x\,\del_x\phi\big)+x\,\phi,\qquad M_1\phi=\Omega\ls\del_x\big(c_1x^{1-\mu}\,\del_x\phi\big)+c_0\,x^{1-\mu}\phi\rs.
\eeq
The equation $M_0\phi=0$ is Bessel's equation of order zero.

Along the path of figure~\ref{fig:tortoise}, the variable $x$ moves on its Riemann surface. On the positive real $r$ axis it is real and positive. On the part of the path that comes from the zero of $f$ in the lower half plane, its phase lies between $-2\pi$ and $-\pi$, and it is $-3\pi/2$ in $d=4$. The solution $\phi_{\rm steep}$ decays in this whole sector. Let $C$ be the path in the $x$ plane that comes in from infinity along the ray $\arg x=-3\pi/2$, goes around $x=0$ on an arc of fixed radius $\varepsilon$, along which $\arg x$ increases from $-3\pi/2$ to $0$, and goes out along the positive real axis. Since $\arg x$ changes by more than $\pi$ along the arc, $C$ is a path on the logarithmic cover of the punctured $x$ plane, and the powers $x^{1-\mu}$ below are defined by continuity along it. On the first ray we write $x=y\,e^{-2\ic\pi}$ with $\arg y=\pi/2$, so that $-\ic y=|x|$ is positive. The zeroth-order solution $\phi_0$ decays there, and it is proportional to $K_0(-\ic y)=\frac{\ic\pi}{2}H^{(1)}_0(y)$. On the positive real axis
\beq
\phi_0=A_{\rm in}\,h_{\rm in}+A_{\rm out}\,h_{\rm out},\qquad h_{\rm in}=H^{(1)}_0(x),\quad h_{\rm out}=H^{(2)}_0(x),\qquad A_{\rm in}=1,\quad A_{\rm out}=2 ,
\eeq
by \eqref{eq:monodromy}. Here $h_{\rm in}$ continues to the ingoing wave and $h_{\rm out}$ to the outgoing one, and \eqref{eq:psi-future} gives $\mathcal R=-A_{\rm out}/A_{\rm in}$.

\subsection*{First-order change of the coefficients}

We write $\phi=\phi_0+\gamma\phi_1+O(\gamma^2)$, with $\phi_1\to0$ along the first ray, so that $M_0\phi_1=-M_1\phi_0$. We continue $h_{\rm in}$ and $h_{\rm out}$ from the real axis back along $C$, and use them as a basis of solutions of $M_0\phi=0$ everywhere on $C$. The combination $x\,(h_{\rm in}\del_xh_{\rm out}-h_{\rm out}\del_xh_{\rm in})$ is constant, and equal to $-4\ic/\pi$ by the Wronskian of the Hankel functions. Variation of parameters then gives the first-order changes of the two coefficients on the real axis,
\beq
\delta A_{\rm in}=\frac{\ic\pi}{4}\,\gamma\int_Ch_{\rm out}\,M_1\phi_0\,\diff x,\qquad\delta A_{\rm out}=-\frac{\ic\pi}{4}\,\gamma\int_Ch_{\rm in}\,M_1\phi_0\,\diff x .
\eeq
On the first ray one of the two Hankel functions grows exponentially while $\phi_0$ decays, so both integrands grow at most like a power of $x$ and the integrals converge. Using $\mathcal R=-A_{\rm out}/A_{\rm in}$ and $\phi_0=h_{\rm in}+2h_{\rm out}$ along $C$, and integrating by parts with no boundary terms at either end, we find
\beq\label{eq:dlnR-int}
\frac{\delta\mathcal R}{\mathcal R}=\frac{\delta A_{\rm out}}{2}-\delta A_{\rm in}=-\frac{\ic\pi}{8}\,\gamma\int_C\phi_0\,M_1\phi_0\,\diff x=-\frac{\ic\pi}{8}\,\gamma\,\Omega\,\big(c_0\,J_\mu-c_1\,J'_\mu\big),
\eeq
where
\beq
J_\mu=\int_Cx^{1-\mu}\,\phi_0^2\,\diff x,\qquad J'_\mu=\int_Cx^{1-\mu}\,(\del_x\phi_0)^2\,\diff x .
\eeq
The second expression is \eqref{eq:dR-action}: the relative change $\delta\mathcal R/\mathcal R$ is given by the first-order action, evaluated on the zeroth-order solution along $C$. The integrals along $C$ converge at large $x$ on the real axis for $\Re\mu>1$. They do not depend on the radius $\varepsilon$ of the arc, since the integrands are analytic in the region between two such arcs.

\subsection*{The integrals}

For any solution of Bessel's equation of order zero we have
\beq
\big(x^a\phi^2\big)'=a\,x^{a-1}\phi^2+2x^a\phi\phi',\qquad \big(x^a\phi'^2\big)'=(a-2)\,x^{a-1}\phi'^2-2x^a\phi\phi'.
\eeq
Total derivatives integrate to zero along $C$. Adding the two relations with $a=2-\mu$ gives
\beq\label{eq:JJp}
J'_\mu=-\lc1-\frac2\mu\rc J_\mu .
\eeq
A third relation of the same kind, for $(x^a\phi\phi')'$, gives $J_{\mu+2}=-4(\mu-1)\mu^{-3}J_\mu$.

To find $J_\mu$ itself, we take $1<\Re\mu<2$. In this range the integrand is integrable at $x=0$, and the arc can be shrunk to zero. On the first ray $\phi_0=h_{\rm in}+2h_{\rm out}$ becomes $-H^{(1)}_0(y)$, and we rotate the ray in the $y$ plane to the positive real axis, where $[H^{(1)}_0(y)]^2$ still decays fast enough. This gives
\beq
J_\mu=-e^{2\ic\pi\mu}\int_0^\infty y^{1-\mu}\big[H^{(1)}_0(y)\big]^2\,\diff y+\int_0^\infty x^{1-\mu}\big[H^{(1)}_0(x)+2H^{(2)}_0(x)\big]^2\,\diff x .
\eeq
For $\Re\mu\ge2$ the two integrals diverge separately at the origin and have no limit as $\varepsilon\to0$. Only their combination along $C$, with the arc kept, is finite, and it is the analytic continuation in $\mu$ of the expression above. The integrals involve the Mellin transforms
\beq
\begin{aligned}
\int_0^\infty y^{s-1}\big[H^{(1)}_0(y)\big]^2\,\diff y&=-e^{\ic\pi s/2}K_s,\qquad \int_0^\infty y^{s-1}\big[H^{(2)}_0(y)\big]^2\,\diff y=-e^{-\ic\pi s/2}K_s,\\
\int_0^\infty y^{s-1}H^{(1)}_0(y)H^{(2)}_0(y)\,\diff y&=\frac{K_s}{\cos(\pi s/2)},
\end{aligned}
\eeq
with $s=2-\mu$ and $K_s=\Gamma(\frac s2)^3/\pi^{3/2}\Gamma(\frac{s+1}{2})$. The first two follow by rotating the path to the imaginary axis, where the Hankel functions become $K_0$ \cite{Gradshteyn:1943cpj}, and the third follows from Nicholson's integral for $J_0^2+Y_0^2$. Combining them and continuing in $\mu$ we find
\beq\label{eq:Jmu}
J_\mu=-4\ic\sqrt\pi\;\frac{\Gamma\big(\frac{\mu-1}{2}\big)}{\Gamma\big(\frac\mu2\big)^3}\;e^{\ic\pi\mu/2},
\eeq
which also satisfies the relation between $J_{\mu+2}$ and $J_\mu$ given above. Inserting \eqref{eq:JJp} into \eqref{eq:dlnR-int} gives $\delta\mathcal R/\mathcal R=-\frac{\ic\pi}{8}\gamma\,\Omega\,\big[c_0+(1-\frac2\mu)c_1\big]J_\mu$. With \eqref{eq:Jmu}, the two factors of $\ic$ combine as $-\frac{\ic\pi}{8}\,(-4\ic\sqrt\pi)=-\frac{\pi^{3/2}}{2}$, and $e^{\ic\pi\mu/2}\,\Omega=\big(\ic\omega/(d-1)\big)^\mu$, which gives \eqref{eq:rule}.

\subsection*{Checks}

For $\mu=4$ the result is $J_4=-2\ic\pi$ and $J'_4=\ic\pi$. We evaluated $J_\mu$ by direct numerical integration along $C$ for $\mu=8/3$, $18/5$, $4$ and $9/2$, and found agreement with \eqref{eq:Jmu} to better than $10^{-20}$, for two different radii of the arc. We also integrated the first-order equation $M_0\phi_1=-M_1\phi_0$ numerically along $C$, with the coefficients $(c_0,c_1)$ of the graviton in $d=3$, $4$ and $6$ and of the internal deformation in $d=4$, and read off $A_{\rm in}$ and $A_{\rm out}$ on the real axis. The result agrees with \eqref{eq:rule} to a relative accuracy of $10^{-6}$ or better (table~\ref{tab:summary}). The quasinormal modes of \S~\ref{sec:m-qnm}, for which $\mu=9/2$ and $\mu=18/5$, provide an independent test.

\section{Classical reflection coefficient from the overtones}\label{app:d3}

In this appendix we check that $\mathcal R=-2$ also holds for the AdS$_4$ and AdS$_7$ black branes, the classical duals of ABJM theory and of the $(2,0)$ theory at finite temperature. In $d=4$ the value can be tested at real frequency, where $\rho_{\rm osc}$ has no power-law terms. Our data for figure~\ref{fig:realw} give $\rho_{\rm osc}/(-4e^{-\beta\omega/2}\cos\frac{\beta\omega}{2})=1.00787$ at $\fw=16$, and the deviation from one decreases like $\fw^{-4/3}$. In $d=3$ the same test is harder, because the spectral density at real frequency also contains power laws from the thermal OPE, which are much larger than the bounce. Along the ray of the quasinormal frequencies the bounce is of order one, so we use the high overtones instead, and we do the same in $d=6$.

\subsection*{The argument near the singularity}

For $d=3$ we have $f=r^2-1/r$ and $\beta=4\pi/3$, and \eqref{eq:tstar-int} gives $t_\ast=\frac\beta2\big(\frac{1}{\sqrt3}+\ic\big)$. Near the singularity $\zeta\simeq-r^2/2$, so that $x=\omega r^2/2$. The zeros of $f$ are the cube roots of one, and the one in the lower half plane, $r_c=e^{-2\ic\pi/3}$, takes the place of $r=-\ic$. On the ray from $r=0$ to $r_c$ the phase of $\zeta$ is $e^{-\ic\pi/3}$, so $e^{-\ic\omega\zeta}$ decays toward $r_c$, and the solution that vanishes at $r_c$ is the one that decays along the ray. Near $r=0$ the ray has $\arg x=-4\pi/3$. In $d=4$ the starting ray had $\arg x=-3\pi/2$. Both lie in the sector $-2\pi<\arg x<-\pi$, in which only one solution of Bessel's equation decays, so near $r=0$ we find the same Bessel function as in $d=4$. Continuing it to positive $x$ gives \eqref{eq:monodromy} again, and therefore $\mathcal R=-2$. In $d=6$, with $f=r^2-r^{-4}$ and $r_c=e^{-\ic\pi/3}$, the phase of $\zeta$ on the ray is $e^{-2\ic\pi/3}$, and near $r=0$ the ray has $\arg x=-5\pi/3$, which lies in the same sector.

This argument only uses the region near the singularity. The other part of the argument, which relates the solution regular at $r_c$ to $\phi_{\rm in}$, is the one of \S~\ref{sec:complex}. It applies in every $d$, since the wedge between the real axis and the ray through $r_c$ contains no singular point of the equation. We also test the result numerically.

\subsection*{The high overtones}

The repeated bounces add up to a geometric series, as in \S~\ref{sec:qnm}. In the normalization of \eqref{eq:GR-trans}, each bounce brings a factor $e^{-\ic\pi\nu}\mathcal R\,e^{\ic\omega t_\ast}$, and the high overtones satisfy
\beq\label{eq:qnm-cond}
e^{-\ic\pi\nu}\,\mathcal R\,e^{\ic\omega_nt_\ast}=1
\eeq
up to corrections that vanish at large $n$. For $T_{xy}$ in $d=3$ we have $\nu=\frac32$, and $\mathcal R=-2$ gives
\beq\label{eq:qnm-d3}
\fw_n\simeq\Big(n+\frac14+\frac{\ic\ln2}{2\pi}\Big)\Big(\frac{\sqrt3}{2}-\frac32\,\ic\Big).
\eeq
The term $\ln2$ is $\ln|\mathcal R|$, and the offset $\frac14$ comes from the phase of $\mathcal R$ together with $e^{-\ic\pi\nu}$. In $d=4$ the same steps give $\fw_n\simeq\big(n+\frac12+\frac{\ic\ln2}{2\pi}\big)(1-\ic)$. Both agree with the monodromy calculation for large AdS black holes in \cite{Natario:2004jd}, after taking into account that it uses the time dependence $e^{\ic\omega t}$. In $d=6$, where $\nu=3$, the same steps give $\fw_n\simeq\big(n+1+\frac{\ic\ln2}{2\pi}\big)\big(\frac{\sqrt3}{2}-\frac\ic2\big)$, with $n=1$ for the lowest mode. To test \eqref{eq:qnm-cond} directly, we define
\beq\label{eq:Rn}
\mathcal R_n=e^{\ic\pi\nu}\,e^{-\ic\omega_nt_\ast},
\eeq
which tends to $\mathcal R$ at large $n$.

\subsection*{Numerical test}

We computed the classical overtones of $h^x{}_y$ on the AdS$_4$ black brane for $n\le60$, with the series method that we describe for the truncated model in appendix~\ref{app:numerics}, at $\gamma=0$. The ingoing condition at the horizon and normalizability at the boundary pick out the poles of $G_R$ in the prescription of \cite{Son:2002sd}. We used between 80 and 160 digits, and at $n=60$ two calculations with different settings agree to $10^{-44}$. As a control we did the same for $T_{xy}$ in $d=4$, for $n\le50$, and for $d=6$ we use the overtones of the truncated model of \S~\ref{sec:m-qnm} at $\gamma=0$, for $n\le20$.

\begin{figure}[t]
\centering
\includegraphics[width=0.6\textwidth]{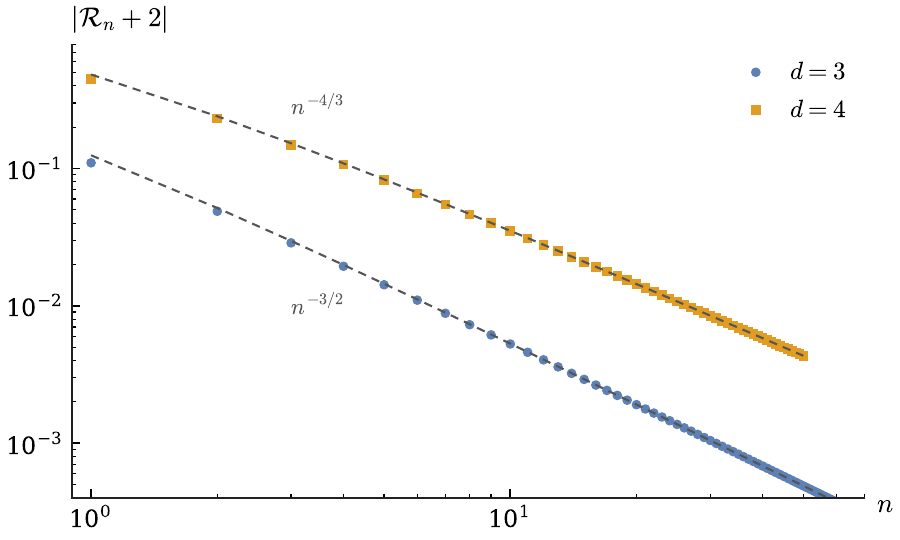}
\caption{Distance of $\mathcal R_n=e^{\ic\pi\nu}e^{-\ic\omega_nt_\ast}$ from $-2$, computed from the classical overtones of $T_{xy}$ for $d=3$ (blue) and $d=4$ (orange). The dashed lines show the closed form $|c^{\rm cl}_d(\ic\fw_n)^{-\bar\mu}|$ of \eqref{eq:Rcl}, which has no free parameter and falls off like $n^{-3/2}$ and $n^{-4/3}$.}
\label{fig:rclass}
\end{figure}

Table~\ref{tab:rclass} lists $\mathcal R_n$ for a few values of $n$, and figure~\ref{fig:rclass} shows its distance from $-2$. The distance decreases like $n^{-3/2}$ in $d=3$, like $n^{-4/3}$ in $d=4$ and like $n^{-6/5}$ in $d=6$, as expected from the first correction near the singularity, which is of relative order $r^d\sim\omega^{-d/(d-1)}$. We fitted $\mathcal R_n$ to a constant plus these powers of $|\fw_n|$ and a few higher ones, with several choices of powers and of the range of $n$. The mean of the fits differs from $-2$ by $6\times10^{-7}$ in $d=3$, by $4\times10^{-6}$ in $d=4$, and by $5\times10^{-5}$ in $d=6$, where we have only twenty modes. The coefficient of the first correction is a positive number times $(\ic\fw_n)^{-d/(d-1)}$, to within half a degree in the phase, and we derive it below.

\begin{table}[t]
\centering
\small
\renewcommand{\arraystretch}{1.2}
\begin{tabular}{|r|l|l|l|}
\hline
$n$ & \multicolumn{1}{c|}{$\mathcal R_n$, $d=3$} & \multicolumn{1}{c|}{$\mathcal R_n$, $d=4$} & \multicolumn{1}{c|}{$\mathcal R_n$, $d=6$}\\
\hline
1 & $-1.918508-0.073903\,\ic$ & $-1.756424-0.374895\,\ic$ & $-1.214972-1.127369\,\ic$\\
2 & $-1.965674-0.034707\,\ic$ & $-1.881620-0.198490\,\ic$ & $-1.607311-0.752456\,\ic$\\
5 & $-1.990074-0.010203\,\ic$ & $-1.959022-0.071306\,\ic$ & $-1.860429-0.348393\,\ic$\\
10 & $-1.996309-0.003764\,\ic$ & $-1.982631-0.030343\,\ic$ & $-1.938118-0.172398\,\ic$\\
20 & $-1.998660-0.001356\,\ic$ & $-1.992851-0.012469\,\ic$ & $-1.972731-0.080317\,\ic$\\
30 & $-1.999264-0.000742\,\ic$ & $-1.995782-0.007346\,\ic$ & --\\
40 & $-1.999520-0.000483\,\ic$ & $-1.997107-0.005034\,\ic$ & --\\
50 & $-1.999656-0.000346\,\ic$ & $-1.997843-0.003751\,\ic$ & --\\
60 & $-1.999738-0.000264\,\ic$ & -- & --\\
\hline
$\infty$ & $-2.000000$ & $-1.999997$ & $-1.99995$\\
\hline
\end{tabular}
\caption{The reflection coefficient read off from the classical overtones of $T_{xy}$ with \eqref{eq:Rn}, for the AdS$_4$ black brane ($d=3$), the AdS$_5$ black brane ($d=4$) and the AdS$_7$ black brane ($d=6$). The last row is the mean of the extrapolations to $n\to\infty$ described in the text. Its imaginary part is below $2\times10^{-6}$ in $d=3$ and $d=4$, and below $2\times10^{-5}$ in $d=6$.}
\label{tab:rclass}
\end{table}

\subsection*{The first correction}

The first correction to $\mathcal R=-2$ can be found in closed form. In terms of $\eta=-\omega\zeta$, the equation \eqref{eq:area} is exactly $\del_\eta(x\,\del_\eta\phi)+x\,\phi=0$, where $x=\omega r^{d-1}/(d-1)$ is now a function of $\eta$. From $f=r^2-r^{2-d}$ we find, near the singularity,
\beq
x=\eta\ls1-\frac{1}{\bar\mu+1}\lc\frac{(d-1)\,\eta}{\omega}\rc^{\bar\mu}+\dotsb\rs,\qquad \bar\mu=\frac{d}{d-1}.
\eeq
This is the first-order equation of appendix~\ref{app:keyhole} in the variable $\eta$, with $\mu=-\bar\mu$ and $\gamma c_0=\gamma c_1=-1/(\bar\mu+1)$. For this value of $\mu$ the integrals of appendix~\ref{app:keyhole} do not converge at large $x$, because the correction grows away from the singularity. The terms that grow are powers of the radius at which the two regions are matched. They belong to the expansion of the WKB solution at small $r$, as the powers of $r_m$ in \eqref{eq:mellin} belonged to the region near the singularity. What remains is the continuation of \eqref{eq:rule} in $\mu$, which we check against the overtones below. \SS{Not sure. For $\mu <0$, the perturbations $\gamma M_1 \propto x^{1-\mu}$ grows at large $x$ and also integral in 3.11 is derived for Re$\mu >1$.} It gives
\beq\label{eq:Rcl}
\mathcal R=-2+c^{\rm cl}_d\,(\ic\fw)^{-\bar\mu}+O\big(\fw^{-2\bar\mu}\big),\qquad c^{\rm cl}_d=-\frac{2\pi^{3/2}}{\bar\mu}\,\frac{\Gamma\big(-\frac{\bar\mu+1}{2}\big)}{\Gamma\big(-\frac{\bar\mu}{2}\big)^3}\lc\frac{2(d-1)}{d}\rc^{\bar\mu},
\eeq
which is positive for $d\ge3$, since $\Gamma\big(-\frac{\bar\mu+1}{2}\big)>0$ and $\Gamma\big(-\frac{\bar\mu}{2}\big)<0$ for $1<\bar\mu\le\frac32$. Its values are $c^{\rm cl}_3=0.3968$, $c^{\rm cl}_4=1.2831$ and $c^{\rm cl}_6=3.2938$. At $n=60$ in $d=3$ and at $n=50$ in $d=4$, the deviation of $\mathcal R_n$ from $-2$ agrees with $c^{\rm cl}_d(\ic\fw_n)^{-\bar\mu}$ to $6\times10^{-4}$ and $1.4\times10^{-3}$, respectively. In $d=6$ the agreement at $n=20$ is $2\times10^{-2}$, which is the order of the next correction there. At real frequency in $d=4$, \eqref{eq:Rcl} gives $1+\frac14c^{\rm cl}_4\fw^{-4/3}=1.00796$ for the ratio quoted at the beginning of this appendix at $\fw=16$, while the data give $1.00787$.

\section{General dimensions and the internal deformation}\label{app:general}

In this appendix we collect the first-order equations behind \S~\ref{sec:fields} and \S~\ref{sec:gen}, namely the black brane in general $d$, the internal deformation, and the quadratic actions of the truncated models.

\subsection*{General dimension}

The calculation of \S~\ref{sec:corrected} and \S~\ref{sec:m} can be done for general $d$. The boundary directions other than $x$ and $y$ are equivalent, and they enter the curvature only through traces. The quartic contractions in $\W$ are therefore polynomials of degree at most eight in the number $n=d-3$ of these directions, which we obtained from $n=0,\dots,8$. With
\beq\label{eq:sigma-d}
\sigma_d=\frac{(d-2)\big(4d^4-35d^3+113d^2-142d+36\big)}{24\,(d-1)},
\eeq
the invariant on the black brane is $\W=3d(d-1)^2\sigma_d\,r^{-4d}$, which is $\frac92r^{-12}$, $180\,r^{-16}$, $2070\,r^{-20}$ and $13140\,r^{-24}$ for $d=3,4,5,6$. The background at first order in $\gamma$ has the form
\beq
f_t=f\big[1+k_0\gamma\,(r^{-d}+r^{-2d})+k_a\gamma\,r^{-3d}\big],\qquad f_r=f\big[1+k_0\gamma\,(r^{-d}+r^{-2d})+k_b\gamma\,r^{-3d}\big],
\eeq
with
\beq
k_0=-(11d+1)\,\sigma_d,\qquad k_a=(5d+7)\,\sigma_d,\qquad k_b=(37d+23)\,\sigma_d,
\eeq
and the temperature is $T=\frac{d}{4\pi}\big[1-(d-13)\,\sigma_d\,\gamma\big]$. For $d=3,4,6$ this is \eqref{eq:bg3}, \eqref{eq:bg} and \eqref{eq:bg6}, and in $d=5$ it gives $(k_0,k_a,k_b)=(-483,276,1794)$. Near $r=0$ only $k_a$ and $k_b$ matter. The equation for $h^x{}_y$ has the form \eqref{eq:SL}, with $q_0\simeq c_0\,r^{-3d}$ and $q_1\simeq c_1\,r^{-3d}$ near $r=0$, where
\beq\label{eq:c-general}
\begin{aligned}
c_0&=\frac{4d^7-48d^6+261d^5-446d^4-491d^3+1696d^2-760d+1224}{8\,(d-1)},\\
c_1&=-\frac{8d^7-140d^6+857d^5-2130d^4+1341d^3+1136d^2+872d-504}{8\,(d-1)},
\end{aligned}
\eeq
and the combination that enters \eqref{eq:rule} is
\beq
c_0+\lc1-\frac2\mu\rc c_1=\frac{2d^7-8d^6+95d^5-366d^4+357d^3+992d^2-1720d-504}{12\,d}.
\eeq
We checked these expressions against calculations with all directions written out, for $d=3,\dots,7$. Then \eqref{eq:rule} gives $\delta\mathcal R/\mathcal R=\cK_d\gamma\,\omega^{3d/(d-1)}$ in units $r_h=1$, with the $\cK_d$ of table~\ref{tab:Kd} for $3\le d\le6$. By \eqref{eq:qnm-shift}, $\delta\omega_n/\omega_n^{(0)}$ then has phase $\frac{\pi(2d-5)}{2(d-1)}$, which is $\frac\pi4$, $\frac\pi2$, $\frac{5\pi}8$ and $\frac{7\pi}{10}$ for $d=3,4,5,6$.

\begin{table}[t]
\centering
\renewcommand{\arraystretch}{1.5}
\begin{tabular}{|l|c|c|c|c|}
\hline
field & $d$ & $(c_0,\,c_1)$ & $c_0+\big(1-\frac2\mu\big)c_1$ & $\cK_d$\\
\hline
graviton $h^x{}_y$ & 3 & $\big(\frac{501}{4},\frac{75}{4}\big)$ & $\frac{407}{3}$ & $-7.459\,(1+\ic)$\\
\cline{2-5}
& 4 & $(663,\,129)$ & $\frac{1455}{2}$ & $-\frac{485}{216}\pi^2\simeq-22.16$\\
\cline{2-5}
& 5 & $(2432,\,492)$ & $\frac{13308}{5}$ & $-38.79+16.07\,\ic$\\
\cline{2-5}
& 6 & $(7086,\,1338)$ & $\frac{23042}{3}$ & $-58.53+42.53\,\ic$\\
\hline
internal deformation & 3 & $\big(\frac{153}{4},-\frac{57}{4}\big)$ & $\frac{91}{3}$ & $-1.668\,(1+\ic)$\\
\cline{2-5}
& 4 & $(387,\,-219)$ & $\frac{555}{2}$ & $-\frac{185}{216}\pi^2\simeq-8.453$\\
\hline
\end{tabular}
\caption{Coefficients near the singularity, and the resulting $\cK_d$ in $\delta\mathcal R/\mathcal R=\cK_d\gamma\,\omega^{3d/(d-1)}$, in units $r_h=1$, with $\mu=3d/(d-1)$. Only the combination in the fourth column enters \eqref{eq:rule}. For the internal deformation we computed only $d=3$ and $d=4$.}
\label{tab:Kd}
\end{table}

\subsection*{The internal deformation}

The entries for the internal deformation in tables~\ref{tab:fields} and~\ref{tab:Kd} refer to the transverse traceless tensor harmonic of \S~\ref{sec:fields}. Near a point of $S^5$ we write the deformed internal metric as $e^{\Phi}\diff y_1^2+e^{-\Phi}\diff y_2^2+\diff y_3^2+\diff y_4^2+\diff y_5^2$, with $\Phi=e^{-\ic\omega t}\phi(r)$, and compute the ten-dimensional $\W$ on the black brane near the singularity, where $f\simeq-r^{2-d}$, times these five flat directions. A general traceless deformation $e_{ab}\,\Phi\,\diff y^a\diff y^b$ gives the same result, normalized by $e_{ab}e^{ab}$, since the curvature of $S^5$ and the position dependence of the harmonic are negligible near the singularity. The Riemann tensor is nonzero along seven directions, so the last term of \eqref{eq:t8}, which needs eight, vanishes. In $d=4$ the leading terms of the second variation of $\gamma\W$ at small $r$ are
\beq
2\mathcal L_{\W}\simeq\gamma\Big[\frac{57}{4}\,r^{-9}\phi''^2-\frac{3}{4}\big(38\,\omega^2r^{-5}+303\,r^{-11}\big)\phi'^2+\frac{3}{4}\,\omega^2\big(19\,\omega^2r^{-1}-52\,r^{-7}\big)\phi^2\Big],
\eeq
in the normalization of \eqref{eq:lag}, where the graviton has $8r^{-9}\phi''^2+(52r^{-11}-16\omega^2r^{-5})\phi'^2+(8\omega^4r^{-1}-540\omega^2r^{-7})\phi^2$. To these one adds the action of a minimally coupled scalar on the background \eqref{eq:bg}. Removing $\phi''$ with the zeroth-order equation, the terms from $\W$ give $(c_0,c_1)=(552,-384)$, against $(828,-36)$ for the graviton, and the background adds $(-165,165)$ to both.

The three directions $y_3,y_4,y_5$ enter $\W$ through the trace terms of the ten-dimensional Weyl tensor. Without them the terms from $\W$ give $(\frac{2544}{5},-\frac{1488}{5})$, which differs from $(552,-384)$ by a shift of the form described in \S~\ref{sec:fields}, so that $c_0+\frac12c_1=360$ in both cases and the reflection coefficient is the same. For the graviton in $d=4$ these directions change the coefficient of $\phi''^2$ from $8r^{-9}$ to $\frac{37}{4}r^{-9}$, but not $c_0$ and $c_1$. In $d=3$, the internal deformation of $S^7$ gives $(c_0,c_1)=(48,-24)$ from $\W$, with or without the five spectator directions. With the deformed metric, $F_5=4\,({\rm vol}_{M_5}+{\rm vol}_{S^5})$ is still closed and self-dual, since the deformation preserves the volume of $S^5$, but $\nabla F_5$ is now of first order in $\del\Phi$. In an orthonormal frame near the reflection region, $F_5$ is of order one, $\nabla F_5$ is of order $r^{-2}\Phi$, and the Weyl tensor is of order $r^{-4}$. Since $F_5$ is odd under worldsheet parity, it enters the $\alpha'^3$ action in pairs, so every term with $F_5$ is smaller than the terms of $\W$ by at least $r^4\sim\omega^{-4/3}$, which leaves the leading coefficient unchanged.

\subsection*{The quadratic actions of the truncated models}

For the graviton $h^x{}_y=e^{-\ic\omega t}\phi(r)$ in the truncated models of \S~\ref{sec:m}, the second variation of \eqref{eq:action-d} around the backgrounds \eqref{eq:bg3} and \eqref{eq:bg6} gives a radial action of the same form as \eqref{eq:lag}, namely $2\mathcal L=P_0\,\phi^2+P_1\,\phi'^2+P_2\,\phi''^2$. In $d=3$, with $f=r^2-1/r$, we find
\beq
\begin{aligned}
P_2&=\frac32\,\gamma\,r^{-4}f^2,\\
P_1&=-r^2\sqrt{f_tf_r}+\gamma\big[3r^{-4}f\,(3-7r^{-3})-3r^{-4}\omega^2\big],\\
P_0&=\frac{r^2\omega^2}{\sqrt{f_tf_r}}+\frac{\gamma}{f^2}\Big[\frac32\,r^{-4}\omega^4+\Big(-45r^{-2}+156r^{-5}-\frac{195}{2}r^{-8}\Big)\omega^2\Big],
\end{aligned}
\eeq
and in $d=6$, with $f=r^2-r^{-4}$,
\beq
\begin{aligned}
P_2&=\frac{1992}{25}\,\gamma\,r^{-7}f^2,\\
P_1&=-r^5\sqrt{f_tf_r}+\gamma\Big[\frac{48}{25}\,r^{-7}f\,(498+742r^{-6})-\frac{3984}{25}\,r^{-7}\omega^2\Big],\\
P_0&=\frac{r^5\omega^2}{\sqrt{f_tf_r}}+\frac{\gamma}{f^2}\Big[\frac{1992}{25}\,r^{-7}\omega^4+\frac{24}{25}\big(126r^{-5}+9220r^{-11}-6358r^{-17}\big)\omega^2\Big].
\end{aligned}
\eeq
As in $d=4$, the terms with the highest powers of $\omega$ and of derivatives combine into $P_2\,(\phi''+\omega^2\phi/f^2)^2$, which vanishes on the leading WKB solution, so the terms of order $\gamma\omega^4$ cancel in the dispersion relation. Removing $\phi''$ from the terms of order $\gamma$ with the zeroth-order equation, at fixed temperature, gives \eqref{eq:SL3} and \eqref{eq:SL6} with \eqref{eq:q3} and \eqref{eq:q6}, and \eqref{eq:q} in the case of \eqref{eq:lag}.

\section{Numerical methods}\label{app:numerics}

The numerical checks in \S~\ref{sec:tests} and \S~\ref{sec:gen} use the exact first-order equations that follow from the quadratic actions, with no approximation near $r=0$.

\subsection*{The first-order equation in \texorpdfstring{$d=4$}{d=4}}

We use the variable $u=1/r^2\in(0,1]$, and write $\phi=\phi_0+\gamma\phi_1$ at fixed $\fw=\omega/2\pi T$, that is, at fixed temperature. The Euler-Lagrange equation of \eqref{eq:lag} contains up to four derivatives. At first order in $\gamma$ we remove $\phi_0''$, $\phi_0'''$ and $\phi_0''''$ from the correction terms as in \S~\ref{sec:corrected}, which gives
\beq\label{eq:first-order}
L_u\,\phi_1=6\fw^2\,(1-u^2)\,\big(89u^4-30u^2-5\big)\,\phi_0-6u^2(1-u^2)^2\,\big(129u^4+94u^2-25\big)\,\del_u\phi_0 ,
\eeq
with $L_u=u(1-u^2)^2\,\del_u^2-(1+u^2)(1-u^2)\,\del_u+\fw^2$, where $L_u\phi_0=0$ is the equation at $\gamma=0$. Both coefficients on the right-hand side vanish at the horizon $u=1$, so the source is suppressed there by a power of $1-u$, and $\phi_1$ has the same ingoing behavior $(1-u)^{-\ic\fw/2}$ as $\phi_0$, with no logarithm.

We start from a series solution at the horizon and continue it to the boundary with Taylor steps, at a precision of 40 to 80 digits. Near the boundary $\phi\simeq\mathcal A+\dotsb+\mathcal B\,u^2+\dotsb$, and $G_R\propto\mathcal B/\mathcal A$. The results agree with an independent calculation by Chebyshev collocation in $u$.

\paragraph{Quasinormal modes:} The quasinormal frequencies are the zeros of $\mathcal A(\fw)$. Writing $\mathcal A=\mathcal A_0+\gamma\mathcal A_1$, the first-order shift is $\fw^{(1)}_n=-\mathcal A_1/\del_\fw\mathcal A_0$, evaluated at $\fw=\fw_n^{(0)}$. We used 60 digits, and for $n=9$ and $n=12$ a calculation with 80 digits agrees in all sixteen digits that we store.

\paragraph{Real frequency:} At real $\fw$ the spectral density is proportional to $\Im(\mathcal B/\mathcal A)$, whose value in the vacuum is $\pi\omega^4/32$ at $T=1/\pi$, so that $\rho_{\rm osc}=32\Im(\mathcal B/\mathcal A)/\pi\omega^4-1$. Since the oscillating part is as small as $10^{-21}$ at $\fw\simeq16$, we used 50 to 70 digits, and a grid with spacing $0.05$ for figure~\ref{fig:realw}. At $\fw=16$ both $\rho_{\rm osc}$ and $\del_\gamma\rho_{\rm osc}$ are of order $e^{-\pi\fw}$, consistent with the absence of power-law terms in both.

We also tested the two statements behind \eqref{eq:GR-trans}. In the variable $u$, $\phi_{\rm steep}$ is the solution that vanishes at $u=-1$, and the path of figure~\ref{fig:tortoise} runs through the upper half of the $u$ plane and ends on the real axis between the boundary and the horizon. The spectral density computed from $\phi_{\rm steep}$ alone agrees with the vacuum one to $27$ digits for $1\le\fw\le6$, so the whole oscillating term comes from the second term in \eqref{eq:phi-in}. Decomposing $\phi_{\rm steep}$ into the solutions that are ingoing and outgoing at the horizon, the coefficient of the outgoing one is $2\ic\,e^{\ic\omega t_\ast}$ times $1.007-0.126\,\ic$ at $\fw=10$. The modulus of this factor is $1.015$, equal to the ratio of $\rho_{\rm osc}$ to \eqref{eq:delta-T} at this frequency, and its phase is of order $1/\fw$, which comes from the normalization at the horizon.

\paragraph{The truncated models:} For \eqref{eq:SL3} we use a different method, which works because the coefficients are polynomials in $u$. After multiplying out, the equation has regular singular points at $u=0$ and at the three cube roots of one, so that series around $u=1$ and around $u=0$ both converge at $u=\frac12$. We expand the ingoing solution in powers of $1-u$, and the two boundary solutions, with exponents $0$ and $3$ and no logarithms, in powers of $u$, each to $500$ terms, and match them at $u=\frac12$. The quasinormal frequencies are the zeros of the coefficient of the solution with exponent $0$. We find them at $\gamma=\pm10^{-22}$ with $60$ digits and take the symmetric difference. A second calculation with $80$ digits, $700$ terms and $\gamma=\pm10^{-30}$, matched at $u=0.45$, agrees to $10^{-28}$ or better in $\fw_n^{(1)}$ for all $n\le14$.

For \eqref{eq:SL6} we use the same method in the variable $u=1/r^2$. The boundary exponents are again $0$ and $3$, but in $d=6$ the solution with exponent $0$ contains a logarithm. We therefore impose that the ingoing solution is proportional to the solution with exponent $3$, which is a power series. For $n\le20$ two calculations with different settings agree to better than $10^{-25}$ in $\fw_n^{(1)}$. At $\gamma=0$ the spacing of the high overtones approaches $\frac{\sqrt3}{2}-\frac32\ic$ in $d=3$ and $\frac{\sqrt3}{2}-\frac\ic2$ in $d=6$, as it should.

\section{Smeared correlators at complex time}\label{app:smearing}

Here we make precise the question raised in \S~\ref{sec:discussion}. At a fixed ratio of momentum to frequency, the complex time of the bounce depends on this ratio, and in position space the singularity depends on the separation $\mathbf x$ \cite{Valach:2026xjk}. If $\mathcal O$ is smeared with a function of compact support, its edge can produce singularities near $t_\ast$ unrelated to the bounce at zero momentum. A Gaussian avoids this, and we take
\beq
\mathcal O_g(t)=\int \diff^{d-1}x\,g(\mathbf x)\,\mathcal O(t,\mathbf x),\qquad g(\mathbf x)=\frac{e^{-|\mathbf x|^2/2r_g^2}}{(2\pi r_g^2)^{(d-1)/2}},
\eeq
with $r_g\sim\beta$, and define $C_g(t)=\langle[\mathcal O_g(t),\mathcal O_g(0)]\rangle_\beta$. Its retarded function is
\beq
G_{R,g}(\omega)=\int\frac{\diff^{d-1}k}{(2\pi)^{d-1}}\,e^{-|\mathbf k|^2r_g^2}\,G_R(\omega,\mathbf k),
\eeq
which at large $\omega$ is dominated by $|\mathbf k|\lesssim1/r_g$. At fixed $\mathbf k$ the momentum adds the term $-|\mathbf k|^2/r^2$ to the bracket in the wave equation \eqref{eq:wave}. Compared with $\omega^2/f$, this term is of relative order $|\mathbf k|^2/\omega^2r^d$ near the singularity, which in the reflection region is $|\mathbf k|^2\omega^{-(d-2)/(d-1)}$ in units $r_h=1$, and vanishes at large $\omega$. In classical gravity $C_g$, continued to complex time, is therefore singular at $t_\ast$ with exponent $2\nu+1$.

To detect such a singularity from data at real frequency, we define, for $z=t+\ic\tau_E$ with $t>0$ and $0<\tau_E<\beta$, and for a fixed angle $0<\vartheta<\pi/2$,
\beq
W_\sigma^{(n)}(z;\vartheta)=\int_{-\infty}^\infty\frac{\diff\omega}{2\pi}\,(-\ic\omega)^n\,G_{R,g}(\omega)\,e^{-\ic\omega z-\frac12e^{\ic\vartheta}\sigma^2\omega^2}=\ic\int_0^\infty \diff t'\,C_g(t')\,\del_z^nK_\sigma(z-t'),
\eeq
where $K_\sigma(y)=(2\pi e^{\ic\vartheta}\sigma^2)^{-1/2}\exp(-y^2/2e^{\ic\vartheta}\sigma^2)$, and we set $\vartheta=\arg z$. If $C_g$ is analytic in the region swept between the real axis and $z$, then $W_\sigma^{(n)}(z;\arg z)\to\ic\,\del_z^nC_g(z)$ as $\sigma\to0$. If instead the lowest singularity in this region is at $z_\ast=|z_\ast|e^{\ic\vartheta_\ast}$, with $\ic C_g(t)\simeq A_0\,[-\ic(z_\ast-t)]^{-s}$ near $t=z_\ast$ and $s=2\nu+1$, then for integer $n>\max(0,-s)$ we find
\beq
W_\sigma^{(n)}(z_\ast;\vartheta_\ast)\simeq\frac{(-\ic)^nA_0\,2^{\frac{s+n}{2}-1}\,\Gamma\big(\frac{s+n}{2}\big)}{\Gamma(s)}\,e^{-\frac \ic2(s+n)\vartheta_\ast}\,\sigma^{-(s+n)}\qquad(\sigma\to0).
\eeq
The question is whether, in the planar limit and at finite $\lambda$, $W_\sigma^{(n)}(t_\ast;\arg t_\ast)$ has a finite limit as $\sigma\to0$, or grows like $\sigma^{-(2\nu+1+n)}$ as in classical gravity. In practice this transform is badly conditioned. For real $t'$ the kernel grows to $\exp(|z|\tau_E^2/2t\sigma^2)$ before oscillations cancel it, and on the real $\omega$ axis the integrand grows by the same factor, which is $e^{0.18\,\beta^2/\sigma^2}$ at $z=t_\ast$ in $d=4$. A contour slightly below the real $\omega$ axis, above the quasinormal poles, reduces this cost.

\bibliographystyle{JHEP}
\bibliography{citation_merged.bib}

\end{document}